\documentclass[aps,reprint,superscriptaddress,nofootinbib,longbibliography,notitlepage,floatfix]{revtex4-2}

\usepackage{amsmath,amssymb,amsthm,mathtools}
\usepackage{graphicx}
\usepackage{xcolor}
\usepackage{float}
\usepackage{tabularx}
\usepackage{amstext}
\usepackage{amsfonts}
\usepackage{amsbsy}
\usepackage{mathrsfs}
\usepackage{xfrac}
\usepackage{longtable}
\usepackage{booktabs}
\usepackage{url}
\usepackage{dsfont}
\usepackage{dcolumn}
\usepackage{bm}
\usepackage{esint}
\usepackage{multirow}
\usepackage{extarrows}
\usepackage[super]{nth}
\usepackage{tikz-cd}
\usepackage{scalerel}
\usepackage{tikz}
\usepackage[colorlinks,citecolor=blue]{hyperref}

\usetikzlibrary{svg.path,arrows.meta,positioning,calc,shapes.geometric}

\definecolor{orcidlogocol}{HTML}{A6CE39}
\tikzset{
	orcidlogo/.pic={
		\fill[orcidlogocol]
		svg{M256,128c0,70.7-57.3,128-128,128C57.3,256,0,198.7,0,128C0,57.3,57.3,0,128,0C198.7,0,256,57.3,256,128z};
		\fill[white]
		svg{M86.3,186.2H70.9V79.1h15.4v48.4V186.2z}
		svg{M108.9,79.1h41.6c39.6,0,57,28.3,57,53.6c0,27.5-21.5,53.6-56.8,53.6h-41.8V79.1z M124.3,172.4h24.5c34.9,0,42.9-26.5,42.9-39.7c0-21.5-13.7-39.7-43.7-39.7h-23.7V172.4z}
		svg{M88.7,56.8c0,5.5-4.5,10.1-10.1,10.1c-5.6,0-10.1-4.6-10.1-10.1c0-5.6,4.5-10.1,10.1-10.1C84.2,46.7,88.7,51.3,88.7,56.8z};
	}
}

\newcommand\orcidicon[1]{%
	\href{https://orcid.org/#1}{%
		\mbox{%
			\scalerel*{%
				\begin{tikzpicture}[yscale=-1,transform shape]
					\pic{orcidlogo};
				\end{tikzpicture}
			}{|}
		}
	}
}

\hypersetup{
	colorlinks=true,
	linkcolor=blue,
	citecolor=blue,
	filecolor=magenta,
	urlcolor=magenta
}

\allowdisplaybreaks[3]

\theoremstyle{plain}
\newtheorem{theorem}{Theorem}
\newtheorem{proposition}{Proposition}
\newtheorem{lemma}{Lemma}

\theoremstyle{definition}
\newtheorem{definition}{Definition}

\theoremstyle{remark}

\newcommand{\F}{\mathbb{F}}
\newcommand{\Z}{\mathbb{Z}}
\newcommand{\R}{\mathbb{R}}

\newcommand{\BHP}{\mathrm{BHP}}
\newcommand{\cK}{\mathcal{K}}
\newcommand{\cC}{\mathcal{C}}
\newcommand{\cS}{\mathcal{S}}
\newcommand{\cL}{\mathcal{L}}
\newcommand{\cE}{\mathcal{E}}
\newcommand{\cR}{\mathcal{R}}

\newcommand{\cB}{\mathcal{B}}

\newcommand{\cH}{\mathcal{H}}
\newcommand{\Tr}{\operatorname{Tr}}

\newcommand{\im}{\operatorname{im}}

\newcommand{\supp}{\operatorname{supp}}

\newcommand{\wt}{\operatorname{wt}}
\newcommand{\id}{\operatorname{id}}

\newcommand{\poly}{\operatorname{poly}}

\newcommand{\syn}{\operatorname{syn}}

\newcommand{\TP}{\mathrm{TP}}

\newcommand{\XC}{\cC^{\mathrm{XC}}}

\newcommand{\BHPcode}[3]{\cB_{#1,#2}^{(#3)}}
\newcommand{\BHPcomplex}[2]{T^{(#1,#2)}}

\newcommand{\dHP}[1]{\partial_{#1}^{\mathrm{HP}}}
\newcommand{\dXC}[1]{\partial_{#1}^{\mathrm{XC}}}

\newcommand{\spI}{\mathrm{I}}
\newcommand{\spII}{\mathrm{II}}

\newcommand{\mS}{\mathscr S}
\newcommand{\mD}{\mathscr D}

\newcommand{\Tloc}{T^{\mathrm{loc}}}
\newcommand{\Tlocq}[1]{T_{#1}^{\mathrm{loc}}}
\newcommand{\Rloc}[1]{\widetilde R_{#1}}

\newcommand{\Nchk}{N_{\mathrm{chk}}}

\definecolor{prxblue}{RGB}{46,48,146}
\definecolor{forkblue}{RGB}{27,94,154}
\definecolor{tpamber}{RGB}{184,96,12}
\definecolor{winbg}{RGB}{236,243,252}

\begin{document}
	
	\title{Thermally stable fracton orders in bootstrapped homological product codes}
	
	\author{Meng-Yuan Li\orcidicon{0000-0001-8418-6372}}
	\email{my-li@mail.tsinghua.edu.cn}
	\affiliation{Chen-Ning Yang Institute for Advanced Study, Tsinghua University, Beijing 100084, China}
	\affiliation{Beijing Key Laboratory of Cold Atom Quantum Computation, Tsinghua University, 100084, Beijing, China}
	
	\date{\today}

		\begin{abstract}
		Topological codes offer a promising route to protecting quantum information by encoding it in topologically ordered phases, yet pure topological order restricts the number of logical qubits to a constant on a fixed manifold. Fracton topological order lifts this constraint through a subextensively growing ground-state degeneracy, but whether fracton order can coexist with thermal stability remains an open question. In this Letter, we construct a family of thermally stable fracton stabilizer codes through the \emph{bootstrapped homological product} (BHP), which enriches the homological product code construction with the bootstrap product. In particular, we present a five-dimensional model dubbed the \emph{quintuple code}. On a five-torus $\mathbb{T}^5$ of linear size $L$, it has parameters $[[9L^5,18L-9,L^2]]$, hosts spatially extended excitations with restricted mobility and deformability, and achieves a linear energy barrier $\Delta=\Theta(L)$. More generally, we establish thermal stability for a broad class of BHP codes, including the quintuple code and its generalizations to arbitrarily high dimensions, thereby providing a general platform for exploring thermally stable fracton orders.
	\end{abstract}
	
	\maketitle
	
	Topological quantum codes serve as a central nexus linking topologically ordered phases and quantum error correction, attracting considerable interest from various communities~\cite{Kitaev2003,Dennis2002,Wen2003,Castelnovo2007a,Castelnovo2008,Bravyi2011,Bombin2013,Brown2016,Kong2020,Bluvstein2024,GQA2025}. By encoding logical states in topologically degenerate ground states of local Hamiltonians, topological codes protect quantum information against local perturbations. Remarkably, in four spatial dimensions, the $(2,2)$-type toric code exhibits thermal stability at nonzero temperature, enabling self-correction of quantum information~\cite{Dennis2002,Alicki2010,Breuckmann2016,JochymOConnor2021,Berthusen2024}. Nevertheless, pure topological order restricts the number of logical qubits $k=\log_2\mathrm{GSD}$, where $\mathrm{GSD}$ denotes the ground-state degeneracy, to a constant determined by the manifold topology.
	
	Fracton topological order overcomes this limitation by intertwining topology with geometry~\cite{Chamon2005,Haah2011,Vijay2015,Vijay2016,Shirley2018,Pai2018,Pai2019,Nandkishore2019,Li2020,Pretko2020}, yielding excitations with restricted mobility and deformability alongside a subextensively growing topological degeneracy. Such restrictions can also enhance thermal protection, as exemplified by the logarithmic energy barrier and partial thermal stability of Haah's cubic code up to a temperature-dependent optimal system size~\cite{Haah2011,Bravyi2013a}. Whether a growing number of topologically protected logical qubits can coexist with thermal stability in a translation-invariant topological code beyond such a size cutoff, however, remains an open question~\cite{Prem2017,Weinstein2018,Li2019,Muehlhauser2020,Shen2022,Stengele2026}.
	
	In this Letter, we answer this question affirmatively by constructing a family of thermally stable fracton stabilizer codes in $D\geq5$ spatial dimensions. The dimension restriction here is consistent with previous explorations in 4D~\cite{Li2020,Shen2022}. Our construction, termed the \emph{bootstrapped homological product} (BHP), combines the quantum bootstrap product (QBP)~\cite{Li2026} with the homological product (HP)~\cite{Tillich2009,Bravyi2013,Zeng2019a}. Using 1D repetition code as inputs, we obtain a representative model, the 5D \emph{quintuple code}.
	
\begin{figure}[t]
		\centering
		\includegraphics[width=\linewidth]{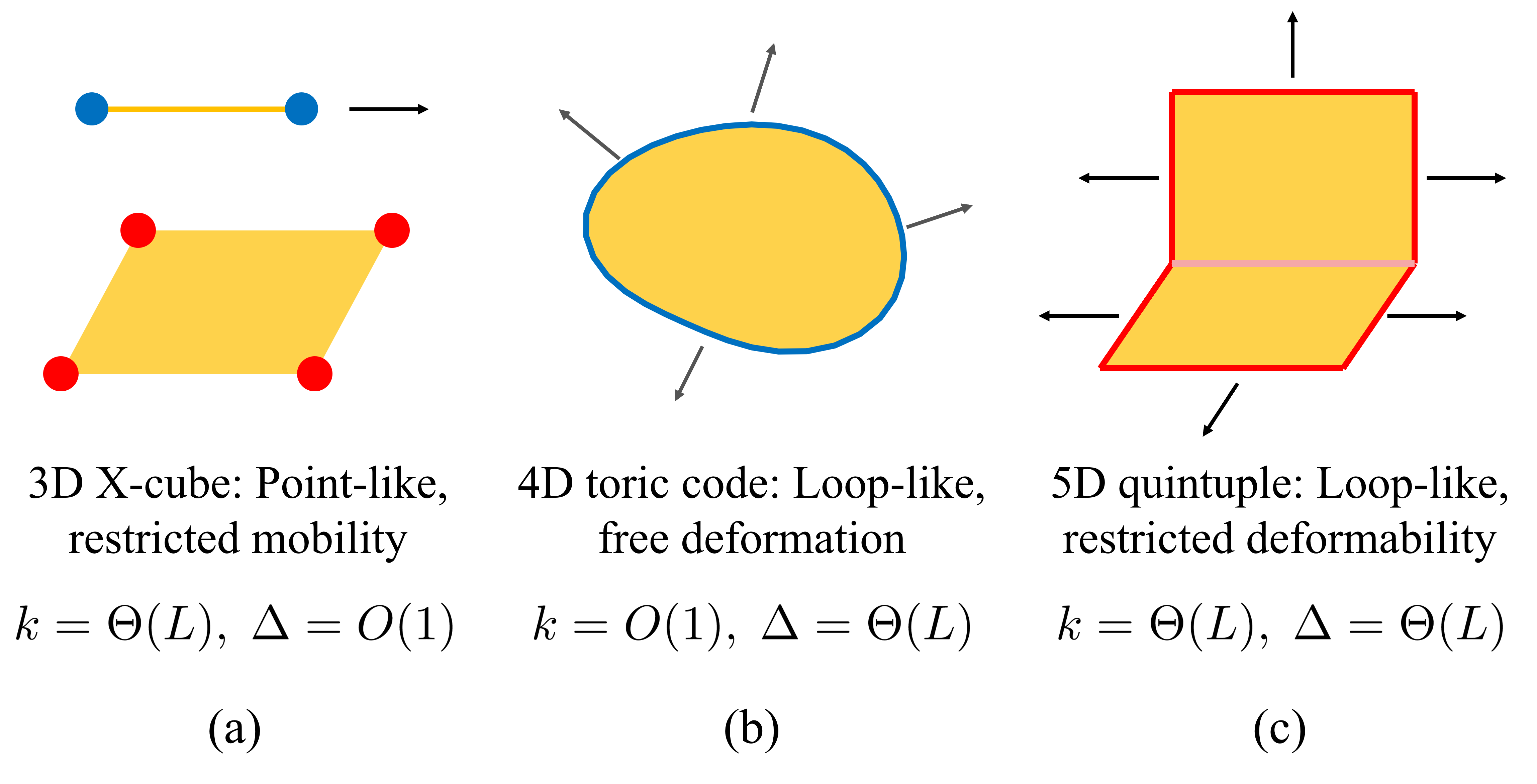}
		\caption{Elementary excitations, logical qubits $k$, and energy barrier $\Delta$ across three stabilizer codes. The supports of the generation operators are colored yellow, and the mobility of excitations is schematically indicated by arrows. (a)~The 3D X-cube code hosts pointlike fractons (red) and lineons (blue), with $k=6L-3$ but $\Delta=O(1)$. (b)~The 4D $(2,2)$-type toric code hosts freely deformable loops, with $\Delta=\Theta(L)$ but $k=6$. (c)~The 5D quintuple code hosts restricted-mobility loops: bending a segment outside its mobile subsystem leaves an energetic crease (light blue)~\cite{Li2020}. The quintuple code combines $k=18L-9$ with $\Delta=\Theta(L)$.}
		\label{fig:excitations}
	\end{figure}

	Physically, the quintuple code departs sharply from lower-dimensional fracton codes such as the X-cube and $[1,2,3,4]$ tetra-digit codes~\cite{Vijay2016,Li2020,Hu2025}: local stabilizer redundancies of both Pauli types give rise to exclusively spatially extended excitations with restricted mobility and deformability~\cite{Li2020,Li2021} [Fig.~\ref{fig:excitations}]. Like the 4D $(2,2)$-type toric code, it achieves a quadratic distance $d=L^2$ and a linear energy barrier $\Delta=\Theta(L)$, while encoding $k=18L-9$ logical qubits. Furthermore, we present a 6D \emph{sextuple code} exhibiting similar fracton physics with $k=54L^2-54L+13$.
	
	More generally, we establish thermal stability for a broad class of BHP codes combining $(3,2,0)$-QBP and HP, including both models and their higher-dimensional generalizations. At sufficiently low temperatures, the entire thermally initialized logical space is protected against local thermal fluctuations for a time exponentially long in $L$.
	
	\textit{Bootstrapped homological product.}---Starting from classical repetition codes, HP naturally generates toric codes in arbitrary dimensions, including the thermally stable 4D $(2,2)$-type toric code, but with only a constant number of logical qubits~\cite{Tillich2009,Bravyi2013,Zeng2019a}. In contrast, the QBP of three repetition codes yields the X-cube code~\cite{Li2026}, with a growing number of logical qubits but a constant energy barrier. This motivates introducing nonhomological bootstrapping into HP to combine their advantages.
	
	Over $\F_2$, classical linear codes and quantum CSS codes are represented by chain complexes $C_1\xrightarrow{\delta}C_0$ and $C_2\xrightarrow{\partial_2}C_1\xrightarrow{\partial_1}C_0$, respectively. In the former, $C_1,C_0$ are respectively linear spaces spanned by bits and parity checks; in the latter, $C_2,C_1,C_0$ are respectively linear spaces spanned by $Z$-stabilizers, qubits, and $X$-stabilizers. The boundary operator $\delta$ defines the action of parity checks by mapping a bit to the sum of checks involving it. Similarly, $\partial_2$ maps a $Z$-stabilizer to the sum of qubits involved in it, and $\partial_1$ maps a qubit to the sum of $X$-stabilizers involving it. Thus the chain complex property $\partial_1\partial_2=0$ naturally ensures the commutativity of all stabilizers, and $k=\dim_{\F_2}(\ker\partial_1/\im\partial_2)$ gives the number of encoded logical qubits.
	
	Given $p$ classical codes $\cC^{(j)}:=C_1^{(j)}\xrightarrow{\delta_j}C_0^{(j)}$, their HP forms the tensor-product complex $\cC^{\TP}=\bigotimes_{j=1}^p\cC^{(j)}$ with
	\begin{equation}
		C_q^{\TP}=\bigoplus_{\sum_j\epsilon_j=q}
		[\epsilon_1\cdots\epsilon_p],
		\qquad \partial^{\TP}=\sum_j\delta_j,
		\label{eq:tp}
	\end{equation}
	where $[\epsilon_1\cdots\epsilon_p]$ is shorthand for $\bigotimes_j C_{\epsilon_j}^{(j)}$ ($\epsilon_j=0,1$), and $\delta_j$ acts on factor $j$, vanishing on $C_0^{(j)}$. In this work, we usually consider classical 1D repetition codes $\cC^{\mathrm{1D}}$ of $L$ bits with periodic boundary conditions (PBC) as inputs. Any three consecutive groups form a chain complex defining a CSS code. For such inputs, placing qubits at degree $\kappa$ (equivalently, taking the $3$-term segment of $\cC^{\TP}$ centered at $C_{\kappa}^{\TP}$) yields the $p$-dimensional toric code of a type determined by $\kappa$.
	
	Instead of using the HP boundary map, a $(p,q,w)$-QBP ($p>q>w\geq0$) connects qubits in $C_q^{\TP}$ to $X$-stabilizers in $C_w^{\TP}$ via $\partial_1=\sum_{|S|=q-w}\prod_{j\in S}\delta_j$, where $S\subseteq\{1,\ldots,p\}$. The $Z$-stabilizers are obtained by solving a bootstrap equation derived from $\partial_1\partial_2=0$. The solutions give independent polynomial branches of $\partial_2$, forming a \emph{fork complex} $\cC^{(p,q,w)}$ of the form $(C^l_2\xrightarrow{\partial^l_2})^{\bigoplus_l}C_1\xrightarrow{\partial_1}C_0$, where $l$ indexes the branches~\cite{Li2026}.
	
	In particular, the $(3,2,0)$-QBP gives
	\begin{equation}
		\begin{aligned}
			\partial_1&=\delta_2\delta_3+
			\delta_1\delta_3+\delta_1\delta_2,\\
			\partial_2^{\spI}&=\delta_1+\delta_2,\qquad
			\partial_2^{\spII}=\delta_1+\delta_3,
		\end{aligned}
		\label{eq:qbp320}
	\end{equation}
	with $C_0=[000]$, $C_1=[011]\oplus[101]\oplus[110]$, and $C_2=[111]^{\spI}\oplus[111]^{\spII}$ from the two bootstrap branches. For $\cC^{\mathrm{1D}}$ inputs, this product complex $\cC^{\mathrm{XC}}$ precisely gives the dual-lattice X-cube code~\cite{Li2026,SM}. Product constructions equivalent to $(3,2,0)$-QBP have also been proposed in other contexts~\cite{Rakovszky2024,Tan2025}.
	
	BHP first bootstraps selected groups of classical codes into fork complexes and then takes their HP with additional classical codes. For $r$ groups of $p_i$ inputs and $m$ additional inputs, we denote the resulting code by
	\begin{equation}
		\begin{aligned}
			&\BHP^{\,\bigl[\bigotimes_{i=1}^r
				(p_i,q_i,w_i)\bigr]\otimes\TP^m}_{\kappa}
			\\
			&\ \ \ \ \ \ \bigl(
			\cC^{(1,1)},\dots,\cC^{(1,p_1)};
			\,\dots;\,
			{\cC'}^{(1)},\dots,{\cC'}^{(m)}
			\bigr).
		\end{aligned}
		\label{eq:bhp_notation}
	\end{equation}
	Here group $i$ undergoes a $(p_i,q_i,w_i)$-QBP, yielding the product complex $T=\bigotimes_{i=1}^r\cC^{(p_i,q_i,w_i)}\otimes\bigotimes_{j=1}^m{\cC'}^{(j)}$ of top degree $2r+m$. Assigning qubits to $T_\kappa$ places $Z$- and $X$-stabilizers at $T_{\kappa+1}$ and $T_{\kappa-1}$, respectively. Crucially, for $2\leq\kappa\leq2r+m-2$, the HP boundary maps provide local redundancies among both types of stabilizers through $T_{\kappa+2}$ and $T_{\kappa-2}$. For example, given a basis element $t\in T_{\kappa+2}$, the chain complex property $\partial_{\kappa+1}\partial_{\kappa+2}t=0$ implies that the product of $Z$-stabilizers corresponding to $\partial_{\kappa+2}t$ is trivial, yielding a $Z$-stabilizer redundancy. Analogously, $T_{\kappa-2}$ yields $X$-stabilizer redundancies via the dual (cochain) complex, where $\partial_{\kappa}^{\mathsf{T}}\partial_{\kappa-1}^{\mathsf{T}}=0$.
	
	BHP encompasses both HP and QBP as limiting cases while allowing all classical inputs to vary independently. For example,
	\begin{equation}
		\BHP^{\,(3,2,0)\otimes\TP^2}_{2}
		\!\bigl(\cC^{(1)},\cC^{(2)},\cC^{(3)},
		\cC^{(4)},\cC^{(5)}\bigr)
		\label{eq:quintuple_general}
	\end{equation}
	combines five independently chosen codes, the first three determining the bootstrap branches in Eq.~\eqref{eq:qbp320} and the remaining two extending the fork complex to length five.
	
	In this Letter, we focus on $(3,2,0)$-BHP codes, with all bootstrap products of type $(3,2,0)$. Choosing all $3r+m$ inputs to be $\cC^{\mathrm{1D}}$ yields
	\begin{equation}
		\BHPcomplex{r}{m}
		=(\cC^{\mathrm{XC}})^{\otimes r}
		\otimes(\cC^{\mathrm{1D}})^{\otimes m},
		\label{eq:bhp_shorthand}
	\end{equation}
	whose degree-$\kappa$ code we denote by $\BHPcode{r}{m}{\kappa}$.
	
	Since bits and checks of $\cC^{\mathrm{1D}}$ reside on links and vertices of a ring, respectively, each summand $[\epsilon_1\cdots\epsilon_D]$ corresponds naturally to an $a$-cell $\gamma_a^{(i_1\cdots i_a)}$ on $\mathbb{T}^D$ ($D=3r+m$), spanning the $a$ directions with $\epsilon_j=1$. Following Ref.~\cite{Li2020}, we label cells by their centers $r_j\in\Z_L+\epsilon_j/2$. For instance, $[11100]$ and $[00011]$ represent cubes $\gamma_3^{(123)}$ and plaquettes $\gamma_2^{(45)}$, respectively.
	
	\begin{figure}[t]
		\centering
		\includegraphics[width=\linewidth]{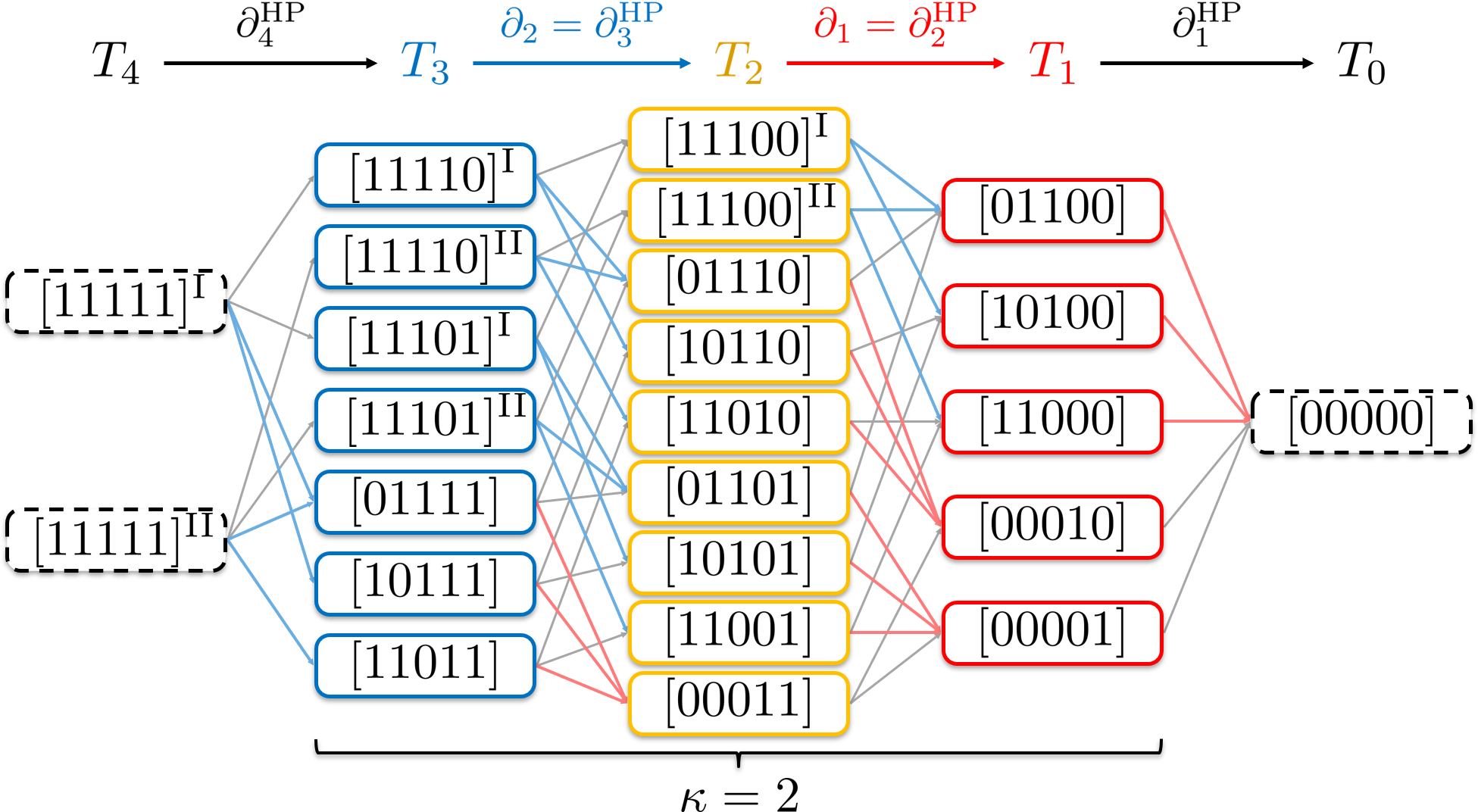}
		\caption{BHP construction of the quintuple code from five repetition codes. The first three form the X-cube complex through $(3,2,0)$-QBP with branches $\spI,\spII$. HP with the remaining two yields the product complex $\BHPcomplex{1}{2}$. The groups $T_3,T_2,T_1$ host $Z$-stabilizers (blue), qubits (orange), and $X$-stabilizers (red), respectively, while $T_4,T_0$ provide local redundancies. Binary strings specify the corresponding geometric cells, and the arrows between cells specify the involvement of stabilizers and local redundancies. Concretely, blue, red, and gray arrows respectively denote
		the two bootstrap branches of $\partial_2^{\mathrm{XC}}$,
		the map $\partial_1^{\mathrm{XC}}$, and the repetition-code boundary map $\delta$. For example, the arrows from cells $[01110]$ to $[01100]$ and $[00010]$, as part of the boundary map $\partial_1=\partial^{\mathrm{HP}}_2$, show that a Pauli $Z$ action on the qubit on a $\gamma_3^{(234)}$ cell flips $X$-stabilizers on the nearest cells of types $\gamma_2^{(23)}$ and $\gamma_1^{(4)}$.}
		\label{fig:fork_quintuple}
	\end{figure}
	
	\textit{The 5D quintuple code.}---Choosing all five inputs in
	Eq.~\eqref{eq:quintuple_general} to be $\cC^{\mathrm{1D}}$ yields
	the \emph{quintuple code} $\BHPcode{1}{2}{2}$ on $\mathbb{T}^5$
	associated with the product complex $T^{(1,2)}$
	[Fig.~\ref{fig:fork_quintuple}]. Equivalently, it is the HP of
	the X-cube and 2D toric-code complexes. The five axes thus split
	into three ``base'' directions
	$\{\hat{x}_1,\hat{x}_2,\hat{x}_3\}$ and two ``lateral''
	directions $\{\hat{x}_4,\hat{x}_5\}$.
	
\begin{figure}[t]
		\centering
		\includegraphics[width=\linewidth]
		{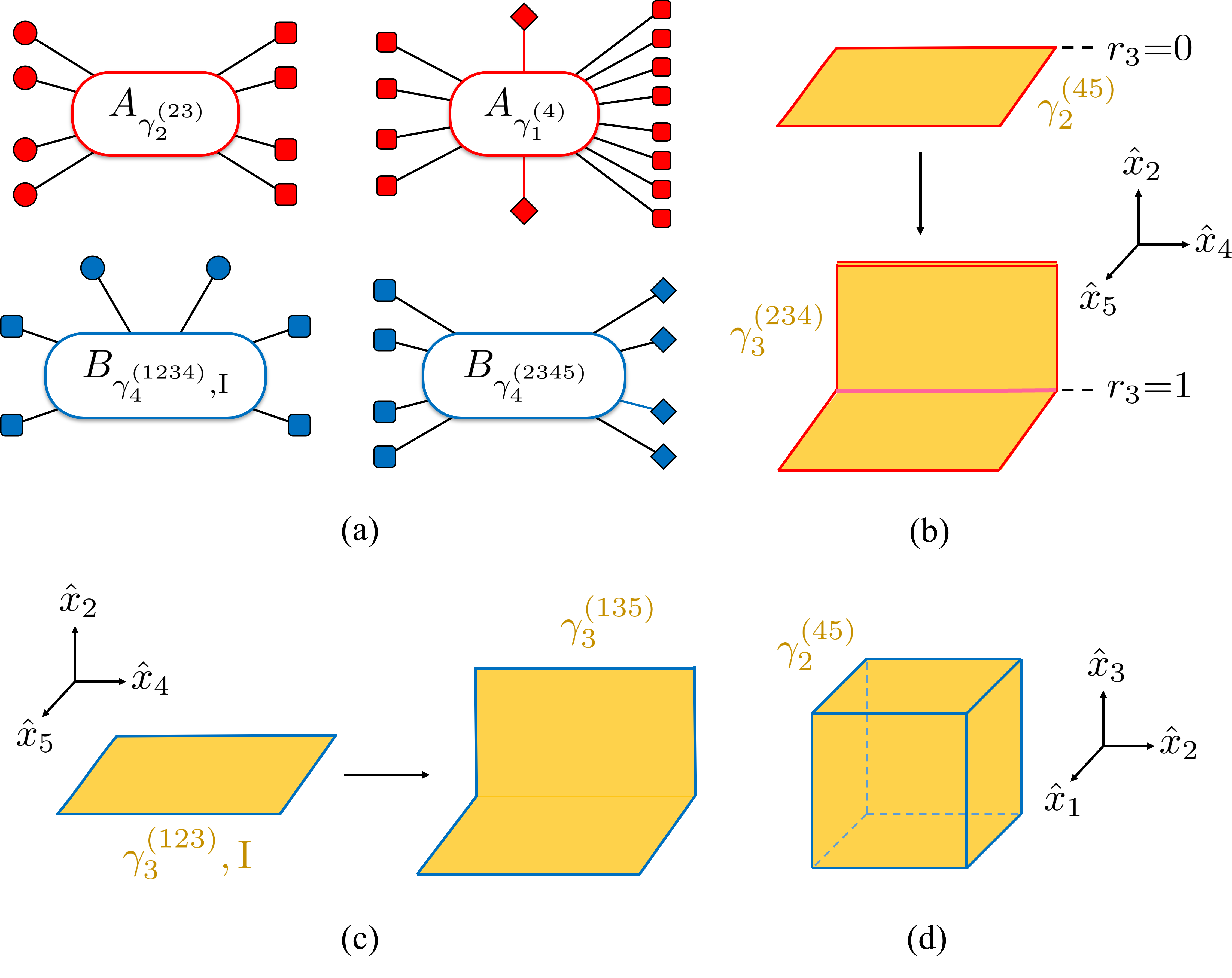}
		\caption{(a)~Representative stabilizers in
			Eqs.~\eqref{eq:A_typ} and~\eqref{eq:B_typ}.
			Circles, squares, and diamonds denote qubits on
			$\gamma_3^{(123)}$, $\gamma_3^{(bc4)}$ or
			$\gamma_3^{(bc5)}$, and $\gamma_2^{(45)}$,
			respectively.
			(b)~Bending a segment parallel to $\hat{x}_4$ of a
			$(1,2)$ loop (red) towards $\hat{x}_2$ by attaching a
			transverse membrane $W^Z(\mD_{24}(\gamma_3^{(234)}))$
			cancels the original segment at $r_3=0$ but leaves an
			energetic crease at $r_3=1$ (light red), forming a
			chairon-type complex excitation. The doubled red line
			indicates two parallel lines of excited
			$A_{\gamma_1^{(4)}}$ stabilizers.
			(c)~Free deformation of a flavor-$2$ $(1,3)$ loop
			(blue) within the
			$\langle\hat{x}_2,\hat{x}_4,\hat{x}_5\rangle$
			subsystem: attaching the compatible transverse membrane
			$W^X(\mD_{24}(\gamma_3^{(135)}))$ to
			$W^X(\mD_{45}(\gamma_3^{(123)},\spI))$ cancels their
			shared boundary excitations.
			(d)~Cubic-framework complex excitation generated by
			Pauli $X$ operators on $\gamma_2^{(45)}$ cells inside
			a cubic region in the
			$\langle\hat{x}_1,\hat{x}_2,\hat{x}_3\rangle$
			subsystem, flipping $B$-stabilizers along its twelve
			edges.}
		\label{fig:quintuple_stab_deform}
	\end{figure}

	Reading off $T^{(1,2)}_2$, we find that each unit cell hosts
	nine qubits:
	two species $\spI,\spII$ on $\gamma_3^{(123)}$, one on each of
	the six cubes $\gamma_3^{(bc4)},\gamma_3^{(bc5)}$
	($1\leq b<c\leq3$), and one on $\gamma_2^{(45)}$.
	The Hamiltonian reads
	\begin{equation}
		H=-\sum A-\sum B,
		\label{eq:ham}
	\end{equation}
	where the sums run over all $X$-stabilizer generators $A$
	and $Z$-stabilizer generators $B$, respectively, with
	different species on the same cell counted separately.
	There are five $X$-stabilizers and seven $Z$-stabilizers
	per unit cell, specified by $T_1^{(1,2)}$ and
	$T_3^{(1,2)}$, respectively. Representative examples are
	\begin{equation}
		\begin{aligned}
			A_{\gamma_2^{(23)}}
			&=\mathsf{X}_{123,\spI}\mathsf{X}_{123,\spII}
			\mathsf{X}_{234}\mathsf{X}_{235},\\
			A_{\gamma_1^{(4)}}
			&=\mathsf{X}_{45}
			\mathsf{X}_{234}\mathsf{X}_{134}\mathsf{X}_{124},
		\end{aligned}
		\label{eq:A_typ}
	\end{equation}
	and
	\begin{equation}
		\begin{aligned}
			B_{\gamma_4^{(1234)},\spI}
			&=\mathsf{Z}_{123,\spI}
			\mathsf{Z}_{234}\mathsf{Z}_{134},\\
			B_{\gamma_4^{(2345)}}
			&=\mathsf{Z}_{234}\mathsf{Z}_{235}\mathsf{Z}_{45}.
		\end{aligned}
		\label{eq:B_typ}
	\end{equation}
	Here, for a stabilizer centered at $\gamma$,
	$\mathsf{X}_{i_1\cdots i_a}$ denotes the product of $X$
	operators over all $\gamma_a^{(i_1\cdots i_a)}$ cells nearest
	to $\gamma$, and similarly for $\mathsf{Z}_{i_1\cdots i_a}$.
	An additional species index restricts the product to qubits of
	the given species
	[Fig.~\ref{fig:quintuple_stab_deform}(a)]. The complete
	stabilizer generators are given in Ref.~\cite{SM}.
	
	Unlike the X-cube or 3D toric codes, the quintuple code has local
	redundancies in both Pauli sectors: $T_0$ and $T_4$ yield one
	$X$-stabilizer identity per vertex and two $Z$-stabilizer
	identities per 5-cell, respectively. These forbid isolated
	stabilizer violations, giving rise to spatially extended
	excitations. Following
	Ref.~\cite{Li2020}, we use $(d_e,d_m)$ to denote an
	intrinsically $d_e$-dimensional excitation freely mobile and
	deformable within a $d_m$-dimensional subsystem.
	
	Consider a $Z$-membrane operator
	$W^Z(\mD_{45}(\gamma_2^{(45)}))
	=\prod_{\gamma\in\mD_{45}(\gamma_2^{(45)})}Z_\gamma$,
	where $\mD_{ij}(\gamma)$ denotes a rectangular membrane-like
	region extending along $\hat{x}_i$ and $\hat{x}_j$ composed
	of cells of type $\gamma$. Only $A_{\gamma_1^{(4)}}$ and
	$A_{\gamma_1^{(5)}}$ along its boundary are flipped, forming a
	closed loop freely deformable within the
	$\langle\hat{x}_4,\hat{x}_5\rangle$ plane by adding or removing
	plaquettes. Meanwhile, this loop cannot bend freely out of the
	plane: consider bending a straight segment along $\hat{x}_4$
	towards $\hat{x}_2$ by attaching a transverse membrane
	$W^Z(\mD_{24}(\gamma_3^{(234)}))$
	[Fig.~\ref{fig:quintuple_stab_deform}(b)].
	From Eq.~\eqref{eq:A_typ}, each $\gamma_3^{(234)}$ qubit
	touches four $A_{\gamma_1^{(4)}}$ stabilizers, arranged at the
	four edges of the cube parallel to $\hat{x}_4$.
	The transverse membrane therefore produces a \emph{double}
	line of excitations separated by one lattice spacing along
	$\hat{x}_3$: one cancels the original segment, while the other
	survives as an energetic crease. More generally, for an
	$R\times S$ rectangular loop on a sufficiently large lattice,
	any Pauli operator translating the loop by one lattice spacing
	along a base direction has weight at least $2RS$, in contrast
	to the perimeter-scale weight sufficient for in-plane
	translations~\cite{SM}. Therefore, such a loop is a
	$(1,2)$-type excitation.
	
	Furthermore, the double-line excitation generated by the
	transverse membrane implies that a \emph{dipole} of such
	$(1,2)$ loops gains additional mobility and deformability.
	Pairing two $W^Z(\mD_{45}(\gamma_2^{(45)}))$ membranes separated
	by one lattice spacing along $\hat{x}_3$ precisely matches the
	double-line boundary of the transverse membrane, allowing them
	to join without a crease. Compatible membranes exist on all six
	coordinate two-planes of
	$\langle\hat{x}_1,\hat{x}_2,\hat{x}_4,\hat{x}_5\rangle$,
	yielding a $(1,4)$ loop dipole restricted only along
	$\hat{x}_3$.
	
	The other Pauli sector hosts $(1,3)$ loops. The two species
	of qubits on $\gamma_3^{(123)}$ allow three flavors
	($f=1,2,3$) of $X$-membranes in the
	$\langle\hat{x}_4,\hat{x}_5\rangle$ plane, acting on both
	species, species $\spI$, and species $\spII$, respectively.
	Each generates a $(1,3)$ loop that bends freely into
	$\hat{x}_f$ via compatible transverse membranes
	[Fig.~\ref{fig:quintuple_stab_deform}(c)]. Meanwhile, joining
	membranes of different flavors instead leaves a crease carrying
	the third flavor.
	
	In contrast, acting with $X$ on $\gamma_2^{(45)}$ qubits over
	a cubic region extending along $\hat{x}_1$, $\hat{x}_2$, and
	$\hat{x}_3$ excites $B$-stabilizers along the edges of the
	region, forming a ``cubic framework'' energy distribution
	[Fig.~\ref{fig:quintuple_stab_deform}(d)].
	Such non-manifold-like excitations arising from deformability
	restrictions are termed \emph{complex
		excitations}~\cite{Li2020}. The bifurcating string excitation
	in Fig.~\ref{fig:quintuple_stab_deform}(b) similarly represents
	a chairon-type complex excitation.
	
	The quintuple code also inherits the subextensive degeneracy
	of the X-cube complex, whose Betti numbers are
	$(b_0,b_1,b_2)=(3L-2,6L-3,3L-1)$.
	Since the $\cC^\mathrm{1D}$ complex has $b_0=b_1=1$, the
	K\"unneth formula gives
	\begin{equation}
		k=\dim_{\F_2}H_2(T)=b_2+2b_1+b_0=18L-9.
		\label{eq:k_quintuple}
	\end{equation}
	Extending $W^Z(\mD_{45}(\gamma_2^{(45)}))$ over a
	noncontractible plane yields a minimum-weight logical
	operator, giving the code parameters
	$[[9L^5,18L-9,L^2]]$. Detailed proofs of the code distance
	and the linear energy barrier are provided in Ref.~\cite{SM}.
	
	Replacing the two $\cC^\mathrm{1D}$ factors by another $\XC$
	yields the 6D \emph{sextuple code} $\BHPcode{2}{0}{2}$,
	hosting $(1,2)$ loops and encoding $k=54L^2-54L+13$ logical
	qubits in $13L^6$ physical qubits~\cite{SM}.
	
	\textit{Thermal stability of BHP codes.}---We now establish thermal stability at sufficiently low temperatures for a broad class of $(3,2,0)$-BHP codes (specified below, including the quintuple and sextuple codes), building on Refs.~\cite{Alicki2010,Bravyi2013a,Bombin2013}. Whereas for conventional topological codes with constant GSD it generally suffices to prove the stability of a representative logical qubit, in fracton codes the subextensively growing GSD renders such single-qubit bounds insufficient. We therefore prove that the entire logical space retains its quantum information for a memory lifetime growing exponentially with $L$. That is to say, any thermally initialized logical state, possibly entangled with an external reference system, can be recovered with arbitrarily high fidelity after an exponentially long period of passive storage under local Davies dynamics. The key mechanism is that a logical error requires a macroscopically large \emph{connected} excitation cluster, irrespective of how many small clusters are present. Each local redundancy among stabilizers enforces a local parity constraint on violated stabilizers; two violated stabilizers are regarded as connected if they participate in a common local redundancy. For example, the excited link stabilizers bounding $W^Z(\mD_{45})$ are connected through vertex redundancies. Since distinct clusters share no local redundancy, each separately satisfies all local constraints. Notably, satisfying all local constraints does not by itself guarantee that an individual cluster is realizable (and hence removable) by a local Pauli operator.
	
	Inspired by Ref.~\cite{Bombin2013}, our argument relies on two geometric properties in both Pauli sectors:
	\begin{itemize}
		\item \emph{Box correctability.} Every sufficiently small connected cluster of $m$ violated stabilizers satisfying all local constraints can be removed independently by a Pauli operator supported in a surrounding box of linear size $O(m)$.
		
		\item \emph{Local logical triviality.} Every Pauli operator confined to a sufficiently small box and creating no excitations is a stabilizer.
	\end{itemize}
	
	Here ``sufficiently small'' means below a fixed fraction of $L$ in cluster size or box linear extent, respectively. For a contractible loop, the first property allows filling it with a membrane, while the second ensures that different local fillings cannot differ by a logical operator.
	
	To see why small clusters cannot cause a logical error, consider any syndrome $s$ whose clusters are all small and define a local correction $R_s:=\prod_{C\in s} R_C$, where each $R_C$ removes cluster $C$ and depends only on $C$. Now suppose a single-qubit Pauli flip $P$ changes $s$ to $s'$. In comparing the decoded states before and after the flip, corrections for all unchanged clusters cancel. Provided all clusters remain small, box correctability confines $P$ and the corrections of affected clusters to a single small box. Their combined action creates no excitations and hence, by local logical triviality,
	\begin{equation}
		R_{s'}^\dagger P R_s\in\cS,
		\label{eq:decoder_invariance}
	\end{equation}
	where $\cS$ is the stabilizer group, up to an overall phase.
	
	Thus no sequence of local fluctuations can alter the decoded logical state unless a cluster reaches size $\eta L$ for some constant $\eta>0$. In particular, any local path implementing a nontrivial logical operator must encounter at least $\eta L$ excitations, giving an energy barrier $\Delta=\Omega(L)$.
	
	To verify both geometric properties across the BHP hierarchy, we lift them to the infinite-lattice chain complex: there, local logical triviality and the existence of local corrections correspond to exactness of the finite-support complex at the qubit and check layers, respectively. Crucially, both local exactness and the algebraic
	structure controlling the spatial extent of corrections
	are preserved under both $(3,2,0)$-QBP and HP. Consequently, for $2\leq\kappa\leq 2r+m-2$, verifying
	both geometric properties reduces to checking two
	algebraic conditions on the classical inputs. Since $\mathcal C^{\mathrm{1D}}$ trivially satisfies these
	conditions, both geometric properties hold throughout the repetition-input hierarchy $\mathcal B_{r,m}^{(\kappa)}$ in the strictly interior window
	$2\leq\kappa\leq 2r+m-2$~\cite{SM}.
	
	It remains to show that macroscopic clusters are exponentially rare. Let $G$ denote the set of syndromes containing only clusters smaller than $\eta L$, $G^c$ its complement, and $\mu_\beta$ the thermal equilibrium Gibbs distribution over syndromes at inverse temperature $\beta$. Since each violated stabilizer costs energy at least $\varepsilon_->0$ ($\varepsilon_-=2$ for Eq.~\eqref{eq:ham}), a cluster of size $|C|$ costs energy at least $\varepsilon_- |C|$, while the number of connected clusters containing a given stabilizer grows at most as $\Lambda^{|C|}$. At sufficiently low temperatures, energy outweighs configurational entropy, and a Peierls argument gives~\cite{SM}
	\begin{equation}
		\mu_\beta(G^c)\leq\poly(L)e^{-a(\beta)L},
		\label{eq:large_cluster_probability}
	\end{equation}
	with $a(\beta)=\eta(\beta\varepsilon_--\log\Lambda)>0$ for $\beta\varepsilon_->\log\Lambda$.
	
	Finally, consider weak-coupling Davies dynamics with independent single-qubit Pauli couplings to thermal baths. To quantify how well logical information survives passive storage without active error correction during evolution, we define the effective logical channel $\Phi_t:=\cR\circ e^{t\cL_*}\circ\cE_\beta$: $\cE_\beta$ thermally initializes an arbitrary encoded state by applying $R_s$ with $s$ sampled from $\mu_\beta$, $e^{t\cL_*}$ evolves the system freely under the thermal bath for time $t$, and $\cR$ performs a single decoding recovery at readout.
	
	In the Davies master equation, thermal dissipation unravels into a stochastic process of single-qubit Pauli jumps whose transition rates depend only on the local energy change and are independent of the logical state. In equilibrium, the probability current entering $G^c$ equals that leaving it and is bounded by $\nu n\mu_\beta(G^c)$, where $n$ is the number of physical qubits and $\nu$ is an $L$-independent upper bound on the total jump rate per qubit. Since Eq.~\eqref{eq:decoder_invariance} guarantees exact recovery along every trajectory remaining in $G$, for any logical state $\rho$ to be encoded (possibly entangled with an arbitrary external reference system $R$), the trace distance after evolution and readout recovery satisfies~\cite{SM}
	\begin{equation}
		\frac{1}{2}\bigl\|(\Phi_t\otimes\id_R)(\rho)-\rho\bigr\|_1
		\leq(1+\nu nt)\mu_\beta(G^c).
		\label{eq:main_diamond}
	\end{equation}
	
	Fixing any constant error tolerance $\delta>0$ and defining the memory lifetime $\tau$ as the longest time for which the trace distance in Eq.~\eqref{eq:main_diamond} remains at most $\delta$, we combine Eqs.~\eqref{eq:large_cluster_probability} and~\eqref{eq:main_diamond} (with $n=\poly(L)$) to obtain a memory lifetime $\tau\geq e^{a(\beta)L}/\poly(L)$ growing exponentially with $L$. Crucially, because this bound is uniform over all $\rho$ and arbitrary $R$, all logical qubits and their entanglement with an external reference are protected simultaneously.
	
	\textit{Outlook.}---In this Letter, we propose bootstrapped homological product (BHP) as a general framework for generating quantum CSS codes and explicitly demonstrate thermally stable fracton orders in BHP codes. The freedom to vary classical inputs in BHP invites the search for thermally stable codes with improved code properties, such as code rate and code distance. Furthermore, it is also interesting to develop lifted versions of BHP to explore thermally stable fracton orders in lower spatial dimensions~\cite{Panteleev2020,Breuckmann2020}. Finally, entanglement renormalization~\cite{Vidal2007,Haah2014,Swingle2016a,Shirley2018,Dua2020,SanMiguel2021,Li2023} and effective field theories~\cite{Slagle2017a,Slagle2019,Wang2019a,Pretko2020,Wang2020a,Seiberg2020d,Yuan2020,Slagle2021,Ma2022a,Chen2023a,Ebisu2024a,Ebisu2024b,Gorantla2025a,You2025,Li2026a} of fracton orders with exclusively extended excitations may also be worth further exploration.
	
	\textit{Acknowledgements.}---We thank Chengshu Li and Hui Zhai for helpful discussions. This work is supported by the Shanghai Committee of Science and Technology (Grant No.~25LZ2600800), and M.-Y.~Li is supported by the Shuimu Tsinghua Scholar Program.

	\textit{AI Use Disclosure.}---Large language models assisted in the derivation, drafting, and revision of the manuscript. All AI-generated content has been checked and accordingly revised by the author.
	
	\bibliography{REF}

\begin{thebibliography}{63}%
\makeatletter
\providecommand \@ifxundefined [1]{%
 \@ifx{#1\undefined}
}%
\providecommand \@ifnum [1]{%
 \ifnum #1\expandafter \@firstoftwo
 \else \expandafter \@secondoftwo
 \fi
}%
\providecommand \@ifx [1]{%
 \ifx #1\expandafter \@firstoftwo
 \else \expandafter \@secondoftwo
 \fi
}%
\providecommand \natexlab [1]{#1}%
\providecommand \enquote  [1]{``#1''}%
\providecommand \bibnamefont  [1]{#1}%
\providecommand \bibfnamefont [1]{#1}%
\providecommand \citenamefont [1]{#1}%
\providecommand \href@noop [0]{\@secondoftwo}%
\providecommand \href [0]{\begingroup \@sanitize@url \@href}%
\providecommand \@href[1]{\@@startlink{#1}\@@href}%
\providecommand \@@href[1]{\endgroup#1\@@endlink}%
\providecommand \@sanitize@url [0]{\catcode `\\12\catcode `\$12\catcode
  `\&12\catcode `\#12\catcode `\^12\catcode `\_12\catcode `\%12\relax}%
\providecommand \@@startlink[1]{}%
\providecommand \@@endlink[0]{}%
\providecommand \url  [0]{\begingroup\@sanitize@url \@url }%
\providecommand \@url [1]{\endgroup\@href {#1}{\urlprefix }}%
\providecommand \urlprefix  [0]{URL }%
\providecommand \Eprint [0]{\href }%
\providecommand \doibase [0]{https://doi.org/}%
\providecommand \selectlanguage [0]{\@gobble}%
\providecommand \bibinfo  [0]{\@secondoftwo}%
\providecommand \bibfield  [0]{\@secondoftwo}%
\providecommand \translation [1]{[#1]}%
\providecommand \BibitemOpen [0]{}%
\providecommand \bibitemStop [0]{}%
\providecommand \bibitemNoStop [0]{.\EOS\space}%
\providecommand \EOS [0]{\spacefactor3000\relax}%
\providecommand \BibitemShut  [1]{\csname bibitem#1\endcsname}%
\let\auto@bib@innerbib\@empty
\bibitem [{\citenamefont {Kitaev}(2003)}]{Kitaev2003}%
  \BibitemOpen
  \bibfield  {author} {\bibinfo {author} {\bibfnamefont {A.~Y.}\ \bibnamefont
  {Kitaev}},\ }\bibfield  {title} {\bibinfo {title} {Fault-tolerant quantum
  computation by anyons},\ }\href
  {https://www.sciencedirect.com/science/article/pii/S0003491602000180?casa_token=DZIBHSDJfjEAAAAA:FYUjBuQmODiwjFSJa6A14GF47PlO17YZSbl9ivSLGS6RT1W1CB0AKaqmaYs8H7D_ldDm67LVzw}
  {\bibfield  {journal} {\bibinfo  {journal} {Ann. Phys.}\ }\textbf {\bibinfo
  {volume} {303}},\ \bibinfo {pages} {2} (\bibinfo {year} {2003})}\BibitemShut
  {NoStop}%
\bibitem [{\citenamefont {{Dennis}}\ \emph {et~al.}(2002)\citenamefont
  {{Dennis}}, \citenamefont {{Kitaev}}, \citenamefont {{Landahl}},\ and\
  \citenamefont {{Preskill}}}]{Dennis2002}%
  \BibitemOpen
  \bibfield  {author} {\bibinfo {author} {\bibfnamefont {E.}~\bibnamefont
  {{Dennis}}}, \bibinfo {author} {\bibfnamefont {A.}~\bibnamefont {{Kitaev}}},
  \bibinfo {author} {\bibfnamefont {A.}~\bibnamefont {{Landahl}}},\ and\
  \bibinfo {author} {\bibfnamefont {J.}~\bibnamefont {{Preskill}}},\ }\bibfield
   {title} {\bibinfo {title} {{Topological quantum memory}},\ }\href
  {https://doi.org/10.1063/1.1499754} {\bibfield  {journal} {\bibinfo
  {journal} {Journal of Mathematical Physics}\ }\textbf {\bibinfo {volume}
  {43}},\ \bibinfo {pages} {4452} (\bibinfo {year} {2002})},\ \Eprint
  {https://arxiv.org/abs/quant-ph/0110143} {arXiv:quant-ph/0110143 [quant-ph]}
  \BibitemShut {NoStop}%
\bibitem [{\citenamefont {Wen}(2003)}]{Wen2003}%
  \BibitemOpen
  \bibfield  {author} {\bibinfo {author} {\bibfnamefont {X.-G.}\ \bibnamefont
  {Wen}},\ }\bibfield  {title} {\bibinfo {title} {Quantum orders in an exact
  soluble model},\ }\href {https://doi.org/10.1103/PhysRevLett.90.016803}
  {\bibfield  {journal} {\bibinfo  {journal} {Phys. Rev. Lett.}\ }\textbf
  {\bibinfo {volume} {90}},\ \bibinfo {pages} {016803} (\bibinfo {year}
  {2003})}\BibitemShut {NoStop}%
\bibitem [{\citenamefont {{Castelnovo}}\ and\ \citenamefont
  {{Chamon}}(2007)}]{Castelnovo2007a}%
  \BibitemOpen
  \bibfield  {author} {\bibinfo {author} {\bibfnamefont {C.}~\bibnamefont
  {{Castelnovo}}}\ and\ \bibinfo {author} {\bibfnamefont {C.}~\bibnamefont
  {{Chamon}}},\ }\bibfield  {title} {\bibinfo {title} {{Entanglement and
  topological entropy of the toric code at finite temperature}},\ }\href
  {https://doi.org/10.1103/PhysRevB.76.184442} {\bibfield  {journal} {\bibinfo
  {journal} {\prb}\ }\textbf {\bibinfo {volume} {76}},\ \bibinfo {eid} {184442}
  (\bibinfo {year} {2007})},\ \Eprint {https://arxiv.org/abs/0704.3616}
  {arXiv:0704.3616 [cond-mat.str-el]} \BibitemShut {NoStop}%
\bibitem [{\citenamefont {Castelnovo}\ and\ \citenamefont
  {Chamon}(2008)}]{Castelnovo2008}%
  \BibitemOpen
  \bibfield  {author} {\bibinfo {author} {\bibfnamefont {C.}~\bibnamefont
  {Castelnovo}}\ and\ \bibinfo {author} {\bibfnamefont {C.}~\bibnamefont
  {Chamon}},\ }\bibfield  {title} {\bibinfo {title} {Topological order in a
  three-dimensional toric code at finite temperature},\ }\href
  {https://doi.org/10.1103/PhysRevB.78.155120} {\bibfield  {journal} {\bibinfo
  {journal} {Phys. Rev. B}\ }\textbf {\bibinfo {volume} {78}},\ \bibinfo
  {pages} {155120} (\bibinfo {year} {2008})}\BibitemShut {NoStop}%
\bibitem [{\citenamefont {{Bravyi}}\ \emph {et~al.}(2011)\citenamefont
  {{Bravyi}}, \citenamefont {{Leemhuis}},\ and\ \citenamefont
  {{Terhal}}}]{Bravyi2011}%
  \BibitemOpen
  \bibfield  {author} {\bibinfo {author} {\bibfnamefont {S.}~\bibnamefont
  {{Bravyi}}}, \bibinfo {author} {\bibfnamefont {B.}~\bibnamefont
  {{Leemhuis}}},\ and\ \bibinfo {author} {\bibfnamefont {B.~M.}\ \bibnamefont
  {{Terhal}}},\ }\bibfield  {title} {\bibinfo {title} {{Topological order in an
  exactly solvable 3D spin model}},\ }\href
  {https://doi.org/10.1016/j.aop.2010.11.002} {\bibfield  {journal} {\bibinfo
  {journal} {Annals of Physics}\ }\textbf {\bibinfo {volume} {326}},\ \bibinfo
  {pages} {839} (\bibinfo {year} {2011})},\ \Eprint
  {https://arxiv.org/abs/1006.4871} {arXiv:1006.4871 [quant-ph]} \BibitemShut
  {NoStop}%
\bibitem [{\citenamefont {Bombin}\ \emph {et~al.}(2013)\citenamefont {Bombin},
  \citenamefont {Chhajlany}, \citenamefont {Horodecki},\ and\ \citenamefont
  {Martin-Delgado}}]{Bombin2013}%
  \BibitemOpen
  \bibfield  {author} {\bibinfo {author} {\bibfnamefont {H.}~\bibnamefont
  {Bombin}}, \bibinfo {author} {\bibfnamefont {R.~W.}\ \bibnamefont
  {Chhajlany}}, \bibinfo {author} {\bibfnamefont {M.}~\bibnamefont
  {Horodecki}},\ and\ \bibinfo {author} {\bibfnamefont {M.~A.}\ \bibnamefont
  {Martin-Delgado}},\ }\bibfield  {title} {\bibinfo {title} {Self-correcting
  quantum computers},\ }\href {https://doi.org/10.1088/1367-2630/15/5/055023}
  {\bibfield  {journal} {\bibinfo  {journal} {New Journal of Physics}\ }\textbf
  {\bibinfo {volume} {15}},\ \bibinfo {pages} {055023} (\bibinfo {year}
  {2013})}\BibitemShut {NoStop}%
\bibitem [{\citenamefont {Brown}\ \emph {et~al.}(2016)\citenamefont {Brown},
  \citenamefont {Loss}, \citenamefont {Pachos}, \citenamefont {Self},\ and\
  \citenamefont {Wootton}}]{Brown2016}%
  \BibitemOpen
  \bibfield  {author} {\bibinfo {author} {\bibfnamefont {B.~J.}\ \bibnamefont
  {Brown}}, \bibinfo {author} {\bibfnamefont {D.}~\bibnamefont {Loss}},
  \bibinfo {author} {\bibfnamefont {J.~K.}\ \bibnamefont {Pachos}}, \bibinfo
  {author} {\bibfnamefont {C.~N.}\ \bibnamefont {Self}},\ and\ \bibinfo
  {author} {\bibfnamefont {J.~R.}\ \bibnamefont {Wootton}},\ }\bibfield
  {title} {\bibinfo {title} {Quantum memories at finite temperature},\ }\href
  {https://doi.org/10.1103/RevModPhys.88.045005} {\bibfield  {journal}
  {\bibinfo  {journal} {Rev. Mod. Phys.}\ }\textbf {\bibinfo {volume} {88}},\
  \bibinfo {pages} {045005} (\bibinfo {year} {2016})}\BibitemShut {NoStop}%
\bibitem [{\citenamefont {{Kong}}\ \emph {et~al.}(2020)\citenamefont {{Kong}},
  \citenamefont {{Tian}},\ and\ \citenamefont {{Zhang}}}]{Kong2020}%
  \BibitemOpen
  \bibfield  {author} {\bibinfo {author} {\bibfnamefont {L.}~\bibnamefont
  {{Kong}}}, \bibinfo {author} {\bibfnamefont {Y.}~\bibnamefont {{Tian}}},\
  and\ \bibinfo {author} {\bibfnamefont {Z.-H.}\ \bibnamefont {{Zhang}}},\
  }\bibfield  {title} {\bibinfo {title} {{Defects in the 3-dimensional toric
  code model form a braided fusion 2-category}},\ }\href
  {https://doi.org/10.1007/JHEP12(2020)078} {\bibfield  {journal} {\bibinfo
  {journal} {Journal of High Energy Physics}\ }\textbf {\bibinfo {volume}
  {2020}},\ \bibinfo {eid} {78} (\bibinfo {year} {2020})},\ \Eprint
  {https://arxiv.org/abs/2009.06564} {arXiv:2009.06564 [cond-mat.str-el]}
  \BibitemShut {NoStop}%
\bibitem [{\citenamefont {{Bluvstein}}\ \emph {et~al.}(2024)\citenamefont
  {{Bluvstein}}, \citenamefont {{Evered}}, \citenamefont {{Geim}},
  \citenamefont {{Li}}, \citenamefont {{Zhou}}, \citenamefont {{Manovitz}},
  \citenamefont {{Ebadi}}, \citenamefont {{Cain}}, \citenamefont
  {{Kalinowski}}, \citenamefont {{Hangleiter}} \emph {et~al.}}]{Bluvstein2024}%
  \BibitemOpen
  \bibfield  {author} {\bibinfo {author} {\bibfnamefont {D.}~\bibnamefont
  {{Bluvstein}}}, \bibinfo {author} {\bibfnamefont {S.~J.}\ \bibnamefont
  {{Evered}}}, \bibinfo {author} {\bibfnamefont {A.~A.}\ \bibnamefont
  {{Geim}}}, \bibinfo {author} {\bibfnamefont {S.~H.}\ \bibnamefont {{Li}}},
  \bibinfo {author} {\bibfnamefont {H.}~\bibnamefont {{Zhou}}}, \bibinfo
  {author} {\bibfnamefont {T.}~\bibnamefont {{Manovitz}}}, \bibinfo {author}
  {\bibfnamefont {S.}~\bibnamefont {{Ebadi}}}, \bibinfo {author} {\bibfnamefont
  {M.}~\bibnamefont {{Cain}}}, \bibinfo {author} {\bibfnamefont
  {M.}~\bibnamefont {{Kalinowski}}}, \bibinfo {author} {\bibfnamefont
  {D.}~\bibnamefont {{Hangleiter}}}, \emph {et~al.},\ }\bibfield  {title}
  {\bibinfo {title} {{Logical quantum processor based on reconfigurable atom
  arrays}},\ }\href {https://doi.org/10.1038/s41586-023-06927-3} {\bibfield
  {journal} {\bibinfo  {journal} {\nat}\ }\textbf {\bibinfo {volume} {626}},\
  \bibinfo {pages} {58} (\bibinfo {year} {2024})},\ \Eprint
  {https://arxiv.org/abs/2312.03982} {arXiv:2312.03982 [quant-ph]} \BibitemShut
  {NoStop}%
\bibitem [{\citenamefont {{Google Quantum AI}}\ and\ \citenamefont
  {{Collaborators}}(2025)}]{GQA2025}%
  \BibitemOpen
  \bibfield  {author} {\bibinfo {author} {\bibnamefont {{Google Quantum AI}}}\
  and\ \bibinfo {author} {\bibnamefont {{Collaborators}}},\ }\bibfield  {title}
  {\bibinfo {title} {{Quantum error correction below the surface code
  threshold}},\ }\href {https://doi.org/10.1038/s41586-024-08449-y} {\bibfield
  {journal} {\bibinfo  {journal} {\nat}\ }\textbf {\bibinfo {volume} {638}},\
  \bibinfo {pages} {920} (\bibinfo {year} {2025})},\ \Eprint
  {https://arxiv.org/abs/2408.13687} {arXiv:2408.13687 [quant-ph]} \BibitemShut
  {NoStop}%
\bibitem [{\citenamefont {Alicki}\ \emph {et~al.}(2010)\citenamefont {Alicki},
  \citenamefont {Horodecki}, \citenamefont {Horodecki},\ and\ \citenamefont
  {Horodecki}}]{Alicki2010}%
  \BibitemOpen
  \bibfield  {author} {\bibinfo {author} {\bibfnamefont {R.}~\bibnamefont
  {Alicki}}, \bibinfo {author} {\bibfnamefont {M.}~\bibnamefont {Horodecki}},
  \bibinfo {author} {\bibfnamefont {P.}~\bibnamefont {Horodecki}},\ and\
  \bibinfo {author} {\bibfnamefont {R.}~\bibnamefont {Horodecki}},\ }\bibfield
  {title} {\bibinfo {title} {On thermal stability of topological qubit in
  kitaev's 4d model},\ }\href {https://doi.org/10.1142/S1230161210000023}
  {\bibfield  {journal} {\bibinfo  {journal} {Open Systems \& Information
  Dynamics}\ }\textbf {\bibinfo {volume} {17}},\ \bibinfo {pages} {1} (\bibinfo
  {year} {2010})},\ \Eprint
  {https://arxiv.org/abs/https://doi.org/10.1142/S1230161210000023}
  {https://doi.org/10.1142/S1230161210000023} \BibitemShut {NoStop}%
\bibitem [{\citenamefont {{Breuckmann}}\ \emph {et~al.}(2016)\citenamefont
  {{Breuckmann}}, \citenamefont {{Duivenvoorden}}, \citenamefont {{Michels}},\
  and\ \citenamefont {{Terhal}}}]{Breuckmann2016}%
  \BibitemOpen
  \bibfield  {author} {\bibinfo {author} {\bibfnamefont {N.~P.}\ \bibnamefont
  {{Breuckmann}}}, \bibinfo {author} {\bibfnamefont {K.}~\bibnamefont
  {{Duivenvoorden}}}, \bibinfo {author} {\bibfnamefont {D.}~\bibnamefont
  {{Michels}}},\ and\ \bibinfo {author} {\bibfnamefont {B.~M.}\ \bibnamefont
  {{Terhal}}},\ }\bibfield  {title} {\bibinfo {title} {{Local Decoders for the
  2D and 4D Toric Code}},\ }\href {https://doi.org/10.48550/arXiv.1609.00510}
  {\bibfield  {journal} {\bibinfo  {journal} {arXiv e-prints}\ ,\ \bibinfo
  {eid} {arXiv:1609.00510}} (\bibinfo {year} {2016})},\ \Eprint
  {https://arxiv.org/abs/1609.00510} {arXiv:1609.00510 [quant-ph]} \BibitemShut
  {NoStop}%
\bibitem [{\citenamefont {{Jochym-O'Connor}}\ and\ \citenamefont
  {{Yoder}}(2021)}]{JochymOConnor2021}%
  \BibitemOpen
  \bibfield  {author} {\bibinfo {author} {\bibfnamefont {T.}~\bibnamefont
  {{Jochym-O'Connor}}}\ and\ \bibinfo {author} {\bibfnamefont {T.~J.}\
  \bibnamefont {{Yoder}}},\ }\bibfield  {title} {\bibinfo {title}
  {{Four-dimensional toric code with non-Clifford transversal gates}},\ }\href
  {https://doi.org/10.1103/PhysRevResearch.3.013118} {\bibfield  {journal}
  {\bibinfo  {journal} {Physical Review Research}\ }\textbf {\bibinfo {volume}
  {3}},\ \bibinfo {eid} {013118} (\bibinfo {year} {2021})},\ \Eprint
  {https://arxiv.org/abs/2010.02238} {arXiv:2010.02238 [quant-ph]} \BibitemShut
  {NoStop}%
\bibitem [{\citenamefont {{Berthusen}}\ \emph {et~al.}(2024)\citenamefont
  {{Berthusen}}, \citenamefont {{Dreiling}}, \citenamefont {{Foltz}},
  \citenamefont {{Gaebler}}, \citenamefont {{Gatterman}}, \citenamefont
  {{Gresh}}, \citenamefont {{Hewitt}}, \citenamefont {{Mills}}, \citenamefont
  {{Moses}}, \citenamefont {{Neyenhuis}},\ and\ \citenamefont
  {et~al.}}]{Berthusen2024}%
  \BibitemOpen
  \bibfield  {author} {\bibinfo {author} {\bibfnamefont {N.}~\bibnamefont
  {{Berthusen}}}, \bibinfo {author} {\bibfnamefont {J.}~\bibnamefont
  {{Dreiling}}}, \bibinfo {author} {\bibfnamefont {C.}~\bibnamefont {{Foltz}}},
  \bibinfo {author} {\bibfnamefont {J.~P.}\ \bibnamefont {{Gaebler}}}, \bibinfo
  {author} {\bibfnamefont {T.~M.}\ \bibnamefont {{Gatterman}}}, \bibinfo
  {author} {\bibfnamefont {D.}~\bibnamefont {{Gresh}}}, \bibinfo {author}
  {\bibfnamefont {N.}~\bibnamefont {{Hewitt}}}, \bibinfo {author}
  {\bibfnamefont {M.}~\bibnamefont {{Mills}}}, \bibinfo {author} {\bibfnamefont
  {S.~A.}\ \bibnamefont {{Moses}}}, \bibinfo {author} {\bibfnamefont
  {B.}~\bibnamefont {{Neyenhuis}}},\ and\ \bibinfo {author} {\bibnamefont
  {et~al.}},\ }\bibfield  {title} {\bibinfo {title} {{Experiments with the
  four-dimensional surface code on a quantum charge-coupled device quantum
  computer}},\ }\href {https://doi.org/10.1103/PhysRevA.110.062413} {\bibfield
  {journal} {\bibinfo  {journal} {\pra}\ }\textbf {\bibinfo {volume} {110}},\
  \bibinfo {eid} {062413} (\bibinfo {year} {2024})},\ \Eprint
  {https://arxiv.org/abs/2408.08865} {arXiv:2408.08865 [quant-ph]} \BibitemShut
  {NoStop}%
\bibitem [{\citenamefont {Chamon}(2005)}]{Chamon2005}%
  \BibitemOpen
  \bibfield  {author} {\bibinfo {author} {\bibfnamefont {C.}~\bibnamefont
  {Chamon}},\ }\bibfield  {title} {\bibinfo {title} {{Quantum Glassiness in
  Strongly Correlated Clean Systems: An Example of Topological
  Overprotection}},\ }\href {https://doi.org/10.1103/PhysRevLett.94.040402}
  {\bibfield  {journal} {\bibinfo  {journal} {Phys. Rev. Lett.}\ }\textbf
  {\bibinfo {volume} {94}},\ \bibinfo {pages} {040402} (\bibinfo {year}
  {2005})}\BibitemShut {NoStop}%
\bibitem [{\citenamefont {Haah}(2011)}]{Haah2011}%
  \BibitemOpen
  \bibfield  {author} {\bibinfo {author} {\bibfnamefont {J.}~\bibnamefont
  {Haah}},\ }\bibfield  {title} {\bibinfo {title} {Local stabilizer codes in
  three dimensions without string logical operators},\ }\href
  {https://doi.org/10.1103/PhysRevA.83.042330} {\bibfield  {journal} {\bibinfo
  {journal} {Phys. Rev. A}\ }\textbf {\bibinfo {volume} {83}},\ \bibinfo
  {pages} {042330} (\bibinfo {year} {2011})}\BibitemShut {NoStop}%
\bibitem [{\citenamefont {Vijay}\ \emph {et~al.}(2015)\citenamefont {Vijay},
  \citenamefont {Haah},\ and\ \citenamefont {Fu}}]{Vijay2015}%
  \BibitemOpen
  \bibfield  {author} {\bibinfo {author} {\bibfnamefont {S.}~\bibnamefont
  {Vijay}}, \bibinfo {author} {\bibfnamefont {J.}~\bibnamefont {Haah}},\ and\
  \bibinfo {author} {\bibfnamefont {L.}~\bibnamefont {Fu}},\ }\bibfield
  {title} {\bibinfo {title} {A new kind of topological quantum order: A
  dimensional hierarchy of quasiparticles built from stationary excitations},\
  }\href {https://doi.org/10.1103/PhysRevB.92.235136} {\bibfield  {journal}
  {\bibinfo  {journal} {Phys. Rev. B}\ }\textbf {\bibinfo {volume} {92}},\
  \bibinfo {pages} {235136} (\bibinfo {year} {2015})}\BibitemShut {NoStop}%
\bibitem [{\citenamefont {Vijay}\ \emph {et~al.}(2016)\citenamefont {Vijay},
  \citenamefont {Haah},\ and\ \citenamefont {Fu}}]{Vijay2016}%
  \BibitemOpen
  \bibfield  {author} {\bibinfo {author} {\bibfnamefont {S.}~\bibnamefont
  {Vijay}}, \bibinfo {author} {\bibfnamefont {J.}~\bibnamefont {Haah}},\ and\
  \bibinfo {author} {\bibfnamefont {L.}~\bibnamefont {Fu}},\ }\bibfield
  {title} {\bibinfo {title} {Fracton topological order, generalized lattice
  gauge theory, and duality},\ }\href
  {https://doi.org/10.1103/PhysRevB.94.235157} {\bibfield  {journal} {\bibinfo
  {journal} {Phys. Rev. B}\ }\textbf {\bibinfo {volume} {94}},\ \bibinfo
  {pages} {235157} (\bibinfo {year} {2016})}\BibitemShut {NoStop}%
\bibitem [{\citenamefont {Shirley}\ \emph {et~al.}(2018)\citenamefont
  {Shirley}, \citenamefont {Slagle}, \citenamefont {Wang},\ and\ \citenamefont
  {Chen}}]{Shirley2018}%
  \BibitemOpen
  \bibfield  {author} {\bibinfo {author} {\bibfnamefont {W.}~\bibnamefont
  {Shirley}}, \bibinfo {author} {\bibfnamefont {K.}~\bibnamefont {Slagle}},
  \bibinfo {author} {\bibfnamefont {Z.}~\bibnamefont {Wang}},\ and\ \bibinfo
  {author} {\bibfnamefont {X.}~\bibnamefont {Chen}},\ }\bibfield  {title}
  {\bibinfo {title} {Fracton models on general three-dimensional manifolds},\
  }\href {https://doi.org/10.1103/PhysRevX.8.031051} {\bibfield  {journal}
  {\bibinfo  {journal} {Phys. Rev. X}\ }\textbf {\bibinfo {volume} {8}},\
  \bibinfo {pages} {031051} (\bibinfo {year} {2018})}\BibitemShut {NoStop}%
\bibitem [{\citenamefont {Pai}\ and\ \citenamefont {Pretko}(2018)}]{Pai2018}%
  \BibitemOpen
  \bibfield  {author} {\bibinfo {author} {\bibfnamefont {S.}~\bibnamefont
  {Pai}}\ and\ \bibinfo {author} {\bibfnamefont {M.}~\bibnamefont {Pretko}},\
  }\bibfield  {title} {\bibinfo {title} {Fractonic line excitations: An inroad
  from three-dimensional elasticity theory},\ }\href
  {https://doi.org/10.1103/PhysRevB.97.235102} {\bibfield  {journal} {\bibinfo
  {journal} {Phys. Rev. B}\ }\textbf {\bibinfo {volume} {97}},\ \bibinfo
  {pages} {235102} (\bibinfo {year} {2018})}\BibitemShut {NoStop}%
\bibitem [{\citenamefont {{Pai}}\ and\ \citenamefont
  {{Hermele}}(2019)}]{Pai2019}%
  \BibitemOpen
  \bibfield  {author} {\bibinfo {author} {\bibfnamefont {S.}~\bibnamefont
  {{Pai}}}\ and\ \bibinfo {author} {\bibfnamefont {M.}~\bibnamefont
  {{Hermele}}},\ }\bibfield  {title} {\bibinfo {title} {{Fracton fusion and
  statistics}},\ }\href {https://doi.org/10.1103/PhysRevB.100.195136}
  {\bibfield  {journal} {\bibinfo  {journal} {\prb}\ }\textbf {\bibinfo
  {volume} {100}},\ \bibinfo {eid} {195136} (\bibinfo {year} {2019})},\ \Eprint
  {https://arxiv.org/abs/1903.11625} {arXiv:1903.11625 [cond-mat.str-el]}
  \BibitemShut {NoStop}%
\bibitem [{\citenamefont {Nandkishore}\ and\ \citenamefont
  {Hermele}(2019)}]{Nandkishore2019}%
  \BibitemOpen
  \bibfield  {author} {\bibinfo {author} {\bibfnamefont {R.~M.}\ \bibnamefont
  {Nandkishore}}\ and\ \bibinfo {author} {\bibfnamefont {M.}~\bibnamefont
  {Hermele}},\ }\bibfield  {title} {\bibinfo {title} {Fractons},\ }\href
  {https://doi.org/10.1146/annurev-conmatphys-031218-013604} {\bibfield
  {journal} {\bibinfo  {journal} {Annu. Rev. Condens. Matter Phys.}\ }\textbf
  {\bibinfo {volume} {10}},\ \bibinfo {pages} {295} (\bibinfo {year}
  {2019})}\BibitemShut {NoStop}%
\bibitem [{\citenamefont {Li}\ and\ \citenamefont {Ye}(2020)}]{Li2020}%
  \BibitemOpen
  \bibfield  {author} {\bibinfo {author} {\bibfnamefont {M.-Y.}\ \bibnamefont
  {Li}}\ and\ \bibinfo {author} {\bibfnamefont {P.}~\bibnamefont {Ye}},\
  }\bibfield  {title} {\bibinfo {title} {Fracton physics of spatially extended
  excitations},\ }\href {https://doi.org/10.1103/PhysRevB.101.245134}
  {\bibfield  {journal} {\bibinfo  {journal} {Phys. Rev. B}\ }\textbf {\bibinfo
  {volume} {101}},\ \bibinfo {pages} {245134} (\bibinfo {year}
  {2020})}\BibitemShut {NoStop}%
\bibitem [{\citenamefont {{Pretko}}\ \emph {et~al.}(2020)\citenamefont
  {{Pretko}}, \citenamefont {{Chen}},\ and\ \citenamefont
  {{You}}}]{Pretko2020}%
  \BibitemOpen
  \bibfield  {author} {\bibinfo {author} {\bibfnamefont {M.}~\bibnamefont
  {{Pretko}}}, \bibinfo {author} {\bibfnamefont {X.}~\bibnamefont {{Chen}}},\
  and\ \bibinfo {author} {\bibfnamefont {Y.}~\bibnamefont {{You}}},\ }\bibfield
   {title} {\bibinfo {title} {{Fracton phases of matter}},\ }\href
  {https://doi.org/10.1142/S0217751X20300033} {\bibfield  {journal} {\bibinfo
  {journal} {International Journal of Modern Physics A}\ }\textbf {\bibinfo
  {volume} {35}},\ \bibinfo {eid} {2030003} (\bibinfo {year} {2020})},\ \Eprint
  {https://arxiv.org/abs/2001.01722} {arXiv:2001.01722 [cond-mat.str-el]}
  \BibitemShut {NoStop}%
\bibitem [{\citenamefont {Bravyi}\ and\ \citenamefont
  {Haah}(2013)}]{Bravyi2013a}%
  \BibitemOpen
  \bibfield  {author} {\bibinfo {author} {\bibfnamefont {S.}~\bibnamefont
  {Bravyi}}\ and\ \bibinfo {author} {\bibfnamefont {J.}~\bibnamefont {Haah}},\
  }\bibfield  {title} {\bibinfo {title} {Quantum self-correction in the 3d
  cubic code model},\ }\href {https://doi.org/10.1103/PhysRevLett.111.200501}
  {\bibfield  {journal} {\bibinfo  {journal} {Phys. Rev. Lett.}\ }\textbf
  {\bibinfo {volume} {111}},\ \bibinfo {pages} {200501} (\bibinfo {year}
  {2013})}\BibitemShut {NoStop}%
\bibitem [{\citenamefont {Prem}\ \emph {et~al.}(2017)\citenamefont {Prem},
  \citenamefont {Haah},\ and\ \citenamefont {Nandkishore}}]{Prem2017}%
  \BibitemOpen
  \bibfield  {author} {\bibinfo {author} {\bibfnamefont {A.}~\bibnamefont
  {Prem}}, \bibinfo {author} {\bibfnamefont {J.}~\bibnamefont {Haah}},\ and\
  \bibinfo {author} {\bibfnamefont {R.}~\bibnamefont {Nandkishore}},\
  }\bibfield  {title} {\bibinfo {title} {Glassy quantum dynamics in translation
  invariant fracton models},\ }\href
  {https://doi.org/10.1103/PhysRevB.95.155133} {\bibfield  {journal} {\bibinfo
  {journal} {Phys. Rev. B}\ }\textbf {\bibinfo {volume} {95}},\ \bibinfo
  {pages} {155133} (\bibinfo {year} {2017})}\BibitemShut {NoStop}%
\bibitem [{\citenamefont {Weinstein}\ \emph {et~al.}(2020)\citenamefont
  {Weinstein}, \citenamefont {Cobanera}, \citenamefont {Ortiz},\ and\
  \citenamefont {Nussinov}}]{Weinstein2018}%
  \BibitemOpen
  \bibfield  {author} {\bibinfo {author} {\bibfnamefont {Z.}~\bibnamefont
  {Weinstein}}, \bibinfo {author} {\bibfnamefont {E.}~\bibnamefont {Cobanera}},
  \bibinfo {author} {\bibfnamefont {G.}~\bibnamefont {Ortiz}},\ and\ \bibinfo
  {author} {\bibfnamefont {Z.}~\bibnamefont {Nussinov}},\ }\bibfield  {title}
  {\bibinfo {title} {Absence of finite temperature phase transitions in the
  x-cube model and its zp generalization},\ }\href
  {https://doi.org/https://doi.org/10.1016/j.aop.2019.168018} {\bibfield
  {journal} {\bibinfo  {journal} {Annals of Physics}\ }\textbf {\bibinfo
  {volume} {412}},\ \bibinfo {pages} {168018} (\bibinfo {year}
  {2020})}\BibitemShut {NoStop}%
\bibitem [{\citenamefont {{Li}}\ and\ \citenamefont {{Mong}}(2019)}]{Li2019}%
  \BibitemOpen
  \bibfield  {author} {\bibinfo {author} {\bibfnamefont {Z.}~\bibnamefont
  {{Li}}}\ and\ \bibinfo {author} {\bibfnamefont {R.~S.~K.}\ \bibnamefont
  {{Mong}}},\ }\bibfield  {title} {\bibinfo {title} {{Finite-temperature
  topological entanglement entropy for CSS codes}},\ }\href
  {https://doi.org/10.48550/arXiv.1910.07545} {\bibfield  {journal} {\bibinfo
  {journal} {arXiv e-prints}\ ,\ \bibinfo {eid} {arXiv:1910.07545}} (\bibinfo
  {year} {2019})},\ \Eprint {https://arxiv.org/abs/1910.07545}
  {arXiv:1910.07545 [cond-mat.str-el]} \BibitemShut {NoStop}%
\bibitem [{\citenamefont {M\"uhlhauser}\ \emph {et~al.}(2020)\citenamefont
  {M\"uhlhauser}, \citenamefont {Walther}, \citenamefont {Reiss},\ and\
  \citenamefont {Schmidt}}]{Muehlhauser2020}%
  \BibitemOpen
  \bibfield  {author} {\bibinfo {author} {\bibfnamefont {M.}~\bibnamefont
  {M\"uhlhauser}}, \bibinfo {author} {\bibfnamefont {M.~R.}\ \bibnamefont
  {Walther}}, \bibinfo {author} {\bibfnamefont {D.~A.}\ \bibnamefont {Reiss}},\
  and\ \bibinfo {author} {\bibfnamefont {K.~P.}\ \bibnamefont {Schmidt}},\
  }\bibfield  {title} {\bibinfo {title} {Quantum robustness of fracton
  phases},\ }\href {https://doi.org/10.1103/PhysRevB.101.054426} {\bibfield
  {journal} {\bibinfo  {journal} {Phys. Rev. B}\ }\textbf {\bibinfo {volume}
  {101}},\ \bibinfo {pages} {054426} (\bibinfo {year} {2020})}\BibitemShut
  {NoStop}%
\bibitem [{\citenamefont {{Shen}}\ \emph {et~al.}(2022)\citenamefont {{Shen}},
  \citenamefont {{Wu}}, \citenamefont {{Li}}, \citenamefont {{Qin}},\ and\
  \citenamefont {{Yao}}}]{Shen2022}%
  \BibitemOpen
  \bibfield  {author} {\bibinfo {author} {\bibfnamefont {X.}~\bibnamefont
  {{Shen}}}, \bibinfo {author} {\bibfnamefont {Z.}~\bibnamefont {{Wu}}},
  \bibinfo {author} {\bibfnamefont {L.}~\bibnamefont {{Li}}}, \bibinfo {author}
  {\bibfnamefont {Z.}~\bibnamefont {{Qin}}},\ and\ \bibinfo {author}
  {\bibfnamefont {H.}~\bibnamefont {{Yao}}},\ }\bibfield  {title} {\bibinfo
  {title} {{Fracton topological order at finite temperature}},\ }\href
  {https://doi.org/10.1103/PhysRevResearch.4.L032008} {\bibfield  {journal}
  {\bibinfo  {journal} {Physical Review Research}\ }\textbf {\bibinfo {volume}
  {4}},\ \bibinfo {eid} {L032008} (\bibinfo {year} {2022})},\ \Eprint
  {https://arxiv.org/abs/2109.06887} {arXiv:2109.06887 [cond-mat.str-el]}
  \BibitemShut {NoStop}%
\bibitem [{\citenamefont {{Stengele}}\ \emph {et~al.}(2026)\citenamefont
  {{Stengele}}, \citenamefont {{Caha}}, \citenamefont {{Capel}},\ and\
  \citenamefont {{Warzel}}}]{Stengele2026}%
  \BibitemOpen
  \bibfield  {author} {\bibinfo {author} {\bibfnamefont {S.}~\bibnamefont
  {{Stengele}}}, \bibinfo {author} {\bibfnamefont {L.}~\bibnamefont {{Caha}}},
  \bibinfo {author} {\bibfnamefont {{\'A}.}~\bibnamefont {{Capel}}},\ and\
  \bibinfo {author} {\bibfnamefont {S.}~\bibnamefont {{Warzel}}},\ }\bibfield
  {title} {\bibinfo {title} {{Haah's 3D cubic code thermalizes rapidly}},\
  }\href {https://doi.org/10.48550/arXiv.2609.39959} {\bibfield  {journal}
  {\bibinfo  {journal} {arXiv e-prints}\ ,\ \bibinfo {eid} {arXiv:2609.39959}}
  (\bibinfo {year} {2026})},\ \Eprint {https://arxiv.org/abs/2609.39959}
  {arXiv:2609.39959 [quant-ph]} \BibitemShut {NoStop}%
\bibitem [{\citenamefont {{Li}}(2026)}]{Li2026}%
  \BibitemOpen
  \bibfield  {author} {\bibinfo {author} {\bibfnamefont {M.-Y.}\ \bibnamefont
  {{Li}}},\ }\bibfield  {title} {\bibinfo {title} {{Quantum bootstrap product
  codes}},\ }\href {https://doi.org/10.48550/arXiv.2601.22363} {\bibfield
  {journal} {\bibinfo  {journal} {arXiv e-prints}\ ,\ \bibinfo {eid}
  {arXiv:2601.22363}} (\bibinfo {year} {2026})},\ \Eprint
  {https://arxiv.org/abs/2601.22363} {arXiv:2601.22363 [quant-ph]} \BibitemShut
  {NoStop}%
\bibitem [{\citenamefont {Tillich}\ and\ \citenamefont
  {Zémor}(2014)}]{Tillich2009}%
  \BibitemOpen
  \bibfield  {author} {\bibinfo {author} {\bibfnamefont {J.-P.}\ \bibnamefont
  {Tillich}}\ and\ \bibinfo {author} {\bibfnamefont {G.}~\bibnamefont
  {Zémor}},\ }\bibfield  {title} {\bibinfo {title} {Quantum ldpc codes with
  positive rate and minimum distance proportional to the square root of the
  blocklength},\ }\href {https://doi.org/10.1109/TIT.2013.2292061} {\bibfield
  {journal} {\bibinfo  {journal} {IEEE Transactions on Information Theory}\
  }\textbf {\bibinfo {volume} {60}},\ \bibinfo {pages} {1193} (\bibinfo {year}
  {2014})}\BibitemShut {NoStop}%
\bibitem [{\citenamefont {{Bravyi}}\ and\ \citenamefont
  {{Hastings}}(2013)}]{Bravyi2013}%
  \BibitemOpen
  \bibfield  {author} {\bibinfo {author} {\bibfnamefont {S.}~\bibnamefont
  {{Bravyi}}}\ and\ \bibinfo {author} {\bibfnamefont {M.~B.}\ \bibnamefont
  {{Hastings}}},\ }\bibfield  {title} {\bibinfo {title} {{Homological Product
  Codes}},\ }\href {https://doi.org/10.48550/arXiv.1311.0885} {\bibfield
  {journal} {\bibinfo  {journal} {arXiv e-prints}\ ,\ \bibinfo {eid}
  {arXiv:1311.0885}} (\bibinfo {year} {2013})},\ \Eprint
  {https://arxiv.org/abs/1311.0885} {arXiv:1311.0885 [quant-ph]} \BibitemShut
  {NoStop}%
\bibitem [{\citenamefont {{Zeng}}\ and\ \citenamefont
  {{Pryadko}}(2019)}]{Zeng2019a}%
  \BibitemOpen
  \bibfield  {author} {\bibinfo {author} {\bibfnamefont {W.}~\bibnamefont
  {{Zeng}}}\ and\ \bibinfo {author} {\bibfnamefont {L.~P.}\ \bibnamefont
  {{Pryadko}}},\ }\bibfield  {title} {\bibinfo {title} {{Higher-Dimensional
  Quantum Hypergraph-Product Codes with Finite Rates}},\ }\href
  {https://doi.org/10.1103/PhysRevLett.122.230501} {\bibfield  {journal}
  {\bibinfo  {journal} {\prl}\ }\textbf {\bibinfo {volume} {122}},\ \bibinfo
  {eid} {230501} (\bibinfo {year} {2019})},\ \Eprint
  {https://arxiv.org/abs/1810.01519} {arXiv:1810.01519 [quant-ph]} \BibitemShut
  {NoStop}%
\bibitem [{\citenamefont {{Hu}}\ \emph {et~al.}(2025)\citenamefont {{Hu}},
  \citenamefont {{Li}},\ and\ \citenamefont {{Ye}}}]{Hu2025}%
  \BibitemOpen
  \bibfield  {author} {\bibinfo {author} {\bibfnamefont {Y.-T.}\ \bibnamefont
  {{Hu}}}, \bibinfo {author} {\bibfnamefont {M.-Y.}\ \bibnamefont {{Li}}},\
  and\ \bibinfo {author} {\bibfnamefont {P.}~\bibnamefont {{Ye}}},\ }\bibfield
  {title} {\bibinfo {title} {{Preparing code states via seed-entangler-enriched
  sequential quantum circuits: Application to tetradigit topological
  error-correcting codes}},\ }\href {https://doi.org/10.1103/d8gs-fnwt}
  {\bibfield  {journal} {\bibinfo  {journal} {\prb}\ }\textbf {\bibinfo
  {volume} {112}},\ \bibinfo {eid} {165139} (\bibinfo {year} {2025})},\ \Eprint
  {https://arxiv.org/abs/2503.05374} {arXiv:2503.05374 [quant-ph]} \BibitemShut
  {NoStop}%
\bibitem [{\citenamefont {Li}\ and\ \citenamefont {Ye}(2021)}]{Li2021}%
  \BibitemOpen
  \bibfield  {author} {\bibinfo {author} {\bibfnamefont {M.-Y.}\ \bibnamefont
  {Li}}\ and\ \bibinfo {author} {\bibfnamefont {P.}~\bibnamefont {Ye}},\
  }\bibfield  {title} {\bibinfo {title} {{Fracton physics of spatially extended
  excitations. II. Polynomial ground state degeneracy of exactly solvable
  models}},\ }\href {https://doi.org/10.1103/PhysRevB.104.235127} {\bibfield
  {journal} {\bibinfo  {journal} {Phys. Rev. B}\ }\textbf {\bibinfo {volume}
  {104}},\ \bibinfo {pages} {235127} (\bibinfo {year} {2021})}\BibitemShut
  {NoStop}%
\bibitem [{SM()}]{SM}%
  \BibitemOpen
  \bibfield  {title} {\bibinfo {title} {See supplemental material at
  url-will-be-inserted-by-publisher},\ }\href@noop {} {\ }\BibitemShut
  {NoStop}%
\bibitem [{\citenamefont {{Rakovszky}}\ and\ \citenamefont
  {{Khemani}}(2024)}]{Rakovszky2024}%
  \BibitemOpen
  \bibfield  {author} {\bibinfo {author} {\bibfnamefont {T.}~\bibnamefont
  {{Rakovszky}}}\ and\ \bibinfo {author} {\bibfnamefont {V.}~\bibnamefont
  {{Khemani}}},\ }\bibfield  {title} {\bibinfo {title} {{The Physics of (good)
  LDPC Codes II. Product constructions}},\ }\href
  {https://doi.org/10.48550/arXiv.2402.16831} {\bibfield  {journal} {\bibinfo
  {journal} {arXiv e-prints}\ ,\ \bibinfo {eid} {arXiv:2402.16831}} (\bibinfo
  {year} {2024})},\ \Eprint {https://arxiv.org/abs/2402.16831}
  {arXiv:2402.16831 [quant-ph]} \BibitemShut {NoStop}%
\bibitem [{\citenamefont {{Tan}}\ \emph {et~al.}(2025)\citenamefont {{Tan}},
  \citenamefont {{Roberts}}, \citenamefont {{Tantivasadakarn}}, \citenamefont
  {{Yoshida}},\ and\ \citenamefont {{Yao}}}]{Tan2025}%
  \BibitemOpen
  \bibfield  {author} {\bibinfo {author} {\bibfnamefont {Y.}~\bibnamefont
  {{Tan}}}, \bibinfo {author} {\bibfnamefont {B.}~\bibnamefont {{Roberts}}},
  \bibinfo {author} {\bibfnamefont {N.}~\bibnamefont {{Tantivasadakarn}}},
  \bibinfo {author} {\bibfnamefont {B.}~\bibnamefont {{Yoshida}}},\ and\
  \bibinfo {author} {\bibfnamefont {N.~Y.}\ \bibnamefont {{Yao}}},\ }\bibfield
  {title} {\bibinfo {title} {{Fracton models from product codes}},\ }\href
  {https://doi.org/10.1103/f48m-rlh3} {\bibfield  {journal} {\bibinfo
  {journal} {Physical Review Research}\ }\textbf {\bibinfo {volume} {7}},\
  \bibinfo {eid} {L032062} (\bibinfo {year} {2025})},\ \Eprint
  {https://arxiv.org/abs/2312.08462} {arXiv:2312.08462 [quant-ph]} \BibitemShut
  {NoStop}%
\bibitem [{\citenamefont {{Panteleev}}\ and\ \citenamefont
  {{Kalachev}}(2020)}]{Panteleev2020}%
  \BibitemOpen
  \bibfield  {author} {\bibinfo {author} {\bibfnamefont {P.}~\bibnamefont
  {{Panteleev}}}\ and\ \bibinfo {author} {\bibfnamefont {G.}~\bibnamefont
  {{Kalachev}}},\ }\bibfield  {title} {\bibinfo {title} {{Quantum LDPC Codes
  with Almost Linear Minimum Distance}},\ }\href
  {https://doi.org/10.48550/arXiv.2012.04068} {\bibfield  {journal} {\bibinfo
  {journal} {arXiv e-prints}\ ,\ \bibinfo {eid} {arXiv:2012.04068}} (\bibinfo
  {year} {2020})},\ \Eprint {https://arxiv.org/abs/2012.04068}
  {arXiv:2012.04068 [cs.IT]} \BibitemShut {NoStop}%
\bibitem [{\citenamefont {{Breuckmann}}\ and\ \citenamefont
  {{Eberhardt}}(2020)}]{Breuckmann2020}%
  \BibitemOpen
  \bibfield  {author} {\bibinfo {author} {\bibfnamefont {N.~P.}\ \bibnamefont
  {{Breuckmann}}}\ and\ \bibinfo {author} {\bibfnamefont {J.~N.}\ \bibnamefont
  {{Eberhardt}}},\ }\bibfield  {title} {\bibinfo {title} {{Balanced Product
  Quantum Codes}},\ }\href {https://doi.org/10.48550/arXiv.2012.09271}
  {\bibfield  {journal} {\bibinfo  {journal} {arXiv e-prints}\ ,\ \bibinfo
  {eid} {arXiv:2012.09271}} (\bibinfo {year} {2020})},\ \Eprint
  {https://arxiv.org/abs/2012.09271} {arXiv:2012.09271 [quant-ph]} \BibitemShut
  {NoStop}%
\bibitem [{\citenamefont {Vidal}(2007)}]{Vidal2007}%
  \BibitemOpen
  \bibfield  {author} {\bibinfo {author} {\bibfnamefont {G.}~\bibnamefont
  {Vidal}},\ }\bibfield  {title} {\bibinfo {title} {Entanglement
  renormalization},\ }\href {https://doi.org/10.1103/PhysRevLett.99.220405}
  {\bibfield  {journal} {\bibinfo  {journal} {Phys. Rev. Lett.}\ }\textbf
  {\bibinfo {volume} {99}},\ \bibinfo {pages} {220405} (\bibinfo {year}
  {2007})}\BibitemShut {NoStop}%
\bibitem [{\citenamefont {{Haah}}(2014)}]{Haah2014}%
  \BibitemOpen
  \bibfield  {author} {\bibinfo {author} {\bibfnamefont {J.}~\bibnamefont
  {{Haah}}},\ }\bibfield  {title} {\bibinfo {title} {{Bifurcation in
  entanglement renormalization group flow of a gapped spin model}},\ }\href
  {https://doi.org/10.1103/PhysRevB.89.075119} {\bibfield  {journal} {\bibinfo
  {journal} {\prb}\ }\textbf {\bibinfo {volume} {89}},\ \bibinfo {eid} {075119}
  (\bibinfo {year} {2014})},\ \Eprint {https://arxiv.org/abs/1310.4507}
  {arXiv:1310.4507 [cond-mat.str-el]} \BibitemShut {NoStop}%
\bibitem [{\citenamefont {{Swingle}}\ and\ \citenamefont
  {{McGreevy}}(2016)}]{Swingle2016a}%
  \BibitemOpen
  \bibfield  {author} {\bibinfo {author} {\bibfnamefont {B.}~\bibnamefont
  {{Swingle}}}\ and\ \bibinfo {author} {\bibfnamefont {J.}~\bibnamefont
  {{McGreevy}}},\ }\bibfield  {title} {\bibinfo {title} {{Mixed s -sourcery:
  Building many-body states using bubbles of nothing}},\ }\href
  {https://doi.org/10.1103/PhysRevB.94.155125} {\bibfield  {journal} {\bibinfo
  {journal} {\prb}\ }\textbf {\bibinfo {volume} {94}},\ \bibinfo {eid} {155125}
  (\bibinfo {year} {2016})},\ \Eprint {https://arxiv.org/abs/1607.05753}
  {arXiv:1607.05753 [cond-mat.str-el]} \BibitemShut {NoStop}%
\bibitem [{\citenamefont {Dua}\ \emph {et~al.}(2020)\citenamefont {Dua},
  \citenamefont {Sarkar}, \citenamefont {Williamson},\ and\ \citenamefont
  {Cheng}}]{Dua2020}%
  \BibitemOpen
  \bibfield  {author} {\bibinfo {author} {\bibfnamefont {A.}~\bibnamefont
  {Dua}}, \bibinfo {author} {\bibfnamefont {P.}~\bibnamefont {Sarkar}},
  \bibinfo {author} {\bibfnamefont {D.~J.}\ \bibnamefont {Williamson}},\ and\
  \bibinfo {author} {\bibfnamefont {M.}~\bibnamefont {Cheng}},\ }\bibfield
  {title} {\bibinfo {title} {Bifurcating entanglement-renormalization group
  flows of fracton stabilizer models},\ }\href
  {https://doi.org/10.1103/PhysRevResearch.2.033021} {\bibfield  {journal}
  {\bibinfo  {journal} {Phys. Rev. Research}\ }\textbf {\bibinfo {volume}
  {2}},\ \bibinfo {pages} {033021} (\bibinfo {year} {2020})}\BibitemShut
  {NoStop}%
\bibitem [{\citenamefont {{San Miguel}}\ \emph {et~al.}(2021)\citenamefont
  {{San Miguel}}, \citenamefont {{Dua}},\ and\ \citenamefont
  {{Williamson}}}]{SanMiguel2021}%
  \BibitemOpen
  \bibfield  {author} {\bibinfo {author} {\bibfnamefont {J.~F.}\ \bibnamefont
  {{San Miguel}}}, \bibinfo {author} {\bibfnamefont {A.}~\bibnamefont
  {{Dua}}},\ and\ \bibinfo {author} {\bibfnamefont {D.~J.}\ \bibnamefont
  {{Williamson}}},\ }\bibfield  {title} {\bibinfo {title} {{Bifurcating
  subsystem symmetric entanglement renormalization in two dimensions}},\ }\href
  {https://doi.org/10.1103/PhysRevB.103.035148} {\bibfield  {journal} {\bibinfo
   {journal} {\prb}\ }\textbf {\bibinfo {volume} {103}},\ \bibinfo {eid}
  {035148} (\bibinfo {year} {2021})},\ \Eprint
  {https://arxiv.org/abs/2010.15124} {arXiv:2010.15124 [cond-mat.str-el]}
  \BibitemShut {NoStop}%
\bibitem [{\citenamefont {{Li}}\ and\ \citenamefont {{Ye}}(2023)}]{Li2023}%
  \BibitemOpen
  \bibfield  {author} {\bibinfo {author} {\bibfnamefont {M.-Y.}\ \bibnamefont
  {{Li}}}\ and\ \bibinfo {author} {\bibfnamefont {P.}~\bibnamefont {{Ye}}},\
  }\bibfield  {title} {\bibinfo {title} {{Hierarchy of entanglement
  renormalization and long-range entangled states}},\ }\href
  {https://doi.org/10.1103/PhysRevB.107.115169} {\bibfield  {journal} {\bibinfo
   {journal} {\prb}\ }\textbf {\bibinfo {volume} {107}},\ \bibinfo {eid}
  {115169} (\bibinfo {year} {2023})},\ \Eprint
  {https://arxiv.org/abs/2211.14136} {arXiv:2211.14136 [quant-ph]} \BibitemShut
  {NoStop}%
\bibitem [{\citenamefont {Slagle}\ and\ \citenamefont
  {Kim}(2017)}]{Slagle2017a}%
  \BibitemOpen
  \bibfield  {author} {\bibinfo {author} {\bibfnamefont {K.}~\bibnamefont
  {Slagle}}\ and\ \bibinfo {author} {\bibfnamefont {Y.~B.}\ \bibnamefont
  {Kim}},\ }\bibfield  {title} {\bibinfo {title} {Quantum field theory of
  x-cube fracton topological order and robust degeneracy from geometry},\
  }\href {https://doi.org/10.1103/PhysRevB.96.195139} {\bibfield  {journal}
  {\bibinfo  {journal} {Phys. Rev. B}\ }\textbf {\bibinfo {volume} {96}},\
  \bibinfo {pages} {195139} (\bibinfo {year} {2017})}\BibitemShut {NoStop}%
\bibitem [{\citenamefont {Slagle}\ \emph {et~al.}(2019)\citenamefont {Slagle},
  \citenamefont {Aasen},\ and\ \citenamefont {Williamson}}]{Slagle2019}%
  \BibitemOpen
  \bibfield  {author} {\bibinfo {author} {\bibfnamefont {K.}~\bibnamefont
  {Slagle}}, \bibinfo {author} {\bibfnamefont {D.}~\bibnamefont {Aasen}},\ and\
  \bibinfo {author} {\bibfnamefont {D.}~\bibnamefont {Williamson}},\ }\bibfield
   {title} {\bibinfo {title} {{Foliated Field Theory and String-Membrane-Net
  Condensation Picture of Fracton Order}},\ }\href
  {https://doi.org/10.21468/SciPostPhys.6.4.043} {\bibfield  {journal}
  {\bibinfo  {journal} {SciPost Phys.}\ }\textbf {\bibinfo {volume} {6}},\
  \bibinfo {pages} {43} (\bibinfo {year} {2019})}\BibitemShut {NoStop}%
\bibitem [{\citenamefont {{Wang}}\ and\ \citenamefont
  {{Xu}}(2019)}]{Wang2019a}%
  \BibitemOpen
  \bibfield  {author} {\bibinfo {author} {\bibfnamefont {J.}~\bibnamefont
  {{Wang}}}\ and\ \bibinfo {author} {\bibfnamefont {K.}~\bibnamefont {{Xu}}},\
  }\bibfield  {title} {\bibinfo {title} {{Higher-Rank Tensor Field Theory of
  Non-Abelian Fracton and Embeddon}},\ }\href@noop {} {\bibfield  {journal}
  {\bibinfo  {journal} {arXiv e-prints}\ ,\ \bibinfo {eid} {arXiv:1909.13879}}
  (\bibinfo {year} {2019})},\ \Eprint {https://arxiv.org/abs/1909.13879}
  {arXiv:1909.13879 [hep-th]} \BibitemShut {NoStop}%
\bibitem [{\citenamefont {Wang}\ and\ \citenamefont {Yau}(2020)}]{Wang2020a}%
  \BibitemOpen
  \bibfield  {author} {\bibinfo {author} {\bibfnamefont {J.}~\bibnamefont
  {Wang}}\ and\ \bibinfo {author} {\bibfnamefont {S.-T.}\ \bibnamefont {Yau}},\
  }\bibfield  {title} {\bibinfo {title} {Non-abelian gauged fracton matter
  field theory: Sigma models, superfluids, and vortices},\ }\href
  {https://doi.org/10.1103/PhysRevResearch.2.043219} {\bibfield  {journal}
  {\bibinfo  {journal} {Phys. Rev. Research}\ }\textbf {\bibinfo {volume}
  {2}},\ \bibinfo {pages} {043219} (\bibinfo {year} {2020})}\BibitemShut
  {NoStop}%
\bibitem [{\citenamefont {{Seiberg}}\ and\ \citenamefont
  {{Shao}}(2020)}]{Seiberg2020d}%
  \BibitemOpen
  \bibfield  {author} {\bibinfo {author} {\bibfnamefont {N.}~\bibnamefont
  {{Seiberg}}}\ and\ \bibinfo {author} {\bibfnamefont {S.-H.}\ \bibnamefont
  {{Shao}}},\ }\bibfield  {title} {\bibinfo {title} {{Exotic $\mathbb{Z}_N$
  Symmetries, Duality, and Fractons in 3+1-Dimensional Quantum Field Theory}},\
  }\href@noop {} {\bibfield  {journal} {\bibinfo  {journal} {arXiv e-prints}\
  ,\ \bibinfo {eid} {arXiv:2004.06115}} (\bibinfo {year} {2020})},\ \Eprint
  {https://arxiv.org/abs/2004.06115} {arXiv:2004.06115 [cond-mat.str-el]}
  \BibitemShut {NoStop}%
\bibitem [{\citenamefont {Yuan}\ \emph {et~al.}(2020)\citenamefont {Yuan},
  \citenamefont {Chen},\ and\ \citenamefont {Ye}}]{Yuan2020}%
  \BibitemOpen
  \bibfield  {author} {\bibinfo {author} {\bibfnamefont {J.-K.}\ \bibnamefont
  {Yuan}}, \bibinfo {author} {\bibfnamefont {S.~A.}\ \bibnamefont {Chen}},\
  and\ \bibinfo {author} {\bibfnamefont {P.}~\bibnamefont {Ye}},\ }\bibfield
  {title} {\bibinfo {title} {Fractonic superfluids},\ }\href
  {https://doi.org/10.1103/PhysRevResearch.2.023267} {\bibfield  {journal}
  {\bibinfo  {journal} {Phys. Rev. Research}\ }\textbf {\bibinfo {volume}
  {2}},\ \bibinfo {pages} {023267} (\bibinfo {year} {2020})}\BibitemShut
  {NoStop}%
\bibitem [{\citenamefont {Slagle}(2021)}]{Slagle2021}%
  \BibitemOpen
  \bibfield  {author} {\bibinfo {author} {\bibfnamefont {K.}~\bibnamefont
  {Slagle}},\ }\bibfield  {title} {\bibinfo {title} {{Foliated Quantum Field
  Theory of Fracton Order}},\ }\href
  {https://doi.org/10.1103/PhysRevLett.126.101603} {\bibfield  {journal}
  {\bibinfo  {journal} {Phys. Rev. Lett.}\ }\textbf {\bibinfo {volume} {126}},\
  \bibinfo {pages} {101603} (\bibinfo {year} {2021})}\BibitemShut {NoStop}%
\bibitem [{\citenamefont {{Ma}}\ \emph {et~al.}(2022)\citenamefont {{Ma}},
  \citenamefont {{Shirley}}, \citenamefont {{Cheng}}, \citenamefont {{Levin}},
  \citenamefont {{McGreevy}},\ and\ \citenamefont {{Chen}}}]{Ma2022a}%
  \BibitemOpen
  \bibfield  {author} {\bibinfo {author} {\bibfnamefont {X.}~\bibnamefont
  {{Ma}}}, \bibinfo {author} {\bibfnamefont {W.}~\bibnamefont {{Shirley}}},
  \bibinfo {author} {\bibfnamefont {M.}~\bibnamefont {{Cheng}}}, \bibinfo
  {author} {\bibfnamefont {M.}~\bibnamefont {{Levin}}}, \bibinfo {author}
  {\bibfnamefont {J.}~\bibnamefont {{McGreevy}}},\ and\ \bibinfo {author}
  {\bibfnamefont {X.}~\bibnamefont {{Chen}}},\ }\bibfield  {title} {\bibinfo
  {title} {{Fractonic order in infinite-component Chern-Simons gauge
  theories}},\ }\href {https://doi.org/10.1103/PhysRevB.105.195124} {\bibfield
  {journal} {\bibinfo  {journal} {\prb}\ }\textbf {\bibinfo {volume} {105}},\
  \bibinfo {eid} {195124} (\bibinfo {year} {2022})},\ \Eprint
  {https://arxiv.org/abs/2010.08917} {arXiv:2010.08917 [cond-mat.str-el]}
  \BibitemShut {NoStop}%
\bibitem [{\citenamefont {{Chen}}\ \emph {et~al.}(2023)\citenamefont {{Chen}},
  \citenamefont {{Lam}},\ and\ \citenamefont {{Ma}}}]{Chen2023a}%
  \BibitemOpen
  \bibfield  {author} {\bibinfo {author} {\bibfnamefont {X.}~\bibnamefont
  {{Chen}}}, \bibinfo {author} {\bibfnamefont {H.~T.}\ \bibnamefont {{Lam}}},\
  and\ \bibinfo {author} {\bibfnamefont {X.}~\bibnamefont {{Ma}}},\ }\bibfield
  {title} {\bibinfo {title} {{Ground State Degeneracy of Infinite-Component
  Chern-Simons-Maxwell Theories: Foliated vs. Non-foliated Fracton Orders}},\
  }\href {https://doi.org/10.48550/arXiv.2306.00291} {\bibfield  {journal}
  {\bibinfo  {journal} {arXiv e-prints}\ ,\ \bibinfo {eid} {arXiv:2306.00291}}
  (\bibinfo {year} {2023})},\ \Eprint {https://arxiv.org/abs/2306.00291}
  {arXiv:2306.00291 [cond-mat.str-el]} \BibitemShut {NoStop}%
\bibitem [{\citenamefont {{Ebisu}}\ \emph
  {et~al.}(2024{\natexlab{a}})\citenamefont {{Ebisu}}, \citenamefont
  {{Honda}},\ and\ \citenamefont {{Nakanishi}}}]{Ebisu2024a}%
  \BibitemOpen
  \bibfield  {author} {\bibinfo {author} {\bibfnamefont {H.}~\bibnamefont
  {{Ebisu}}}, \bibinfo {author} {\bibfnamefont {M.}~\bibnamefont {{Honda}}},\
  and\ \bibinfo {author} {\bibfnamefont {T.}~\bibnamefont {{Nakanishi}}},\
  }\bibfield  {title} {\bibinfo {title} {{Anomaly inflow for dipole symmetry
  and higher form foliated field theories}},\ }\href
  {https://doi.org/10.1007/JHEP09(2024)061} {\bibfield  {journal} {\bibinfo
  {journal} {Journal of High Energy Physics}\ }\textbf {\bibinfo {volume}
  {2024}},\ \bibinfo {eid} {61} (\bibinfo {year} {2024}{\natexlab{a}})},\
  \Eprint {https://arxiv.org/abs/2406.04919} {arXiv:2406.04919
  [cond-mat.str-el]} \BibitemShut {NoStop}%
\bibitem [{\citenamefont {{Ebisu}}\ \emph
  {et~al.}(2024{\natexlab{b}})\citenamefont {{Ebisu}}, \citenamefont
  {{Honda}},\ and\ \citenamefont {{Nakanishi}}}]{Ebisu2024b}%
  \BibitemOpen
  \bibfield  {author} {\bibinfo {author} {\bibfnamefont {H.}~\bibnamefont
  {{Ebisu}}}, \bibinfo {author} {\bibfnamefont {M.}~\bibnamefont {{Honda}}},\
  and\ \bibinfo {author} {\bibfnamefont {T.}~\bibnamefont {{Nakanishi}}},\
  }\bibfield  {title} {\bibinfo {title} {{Multipole and fracton topological
  order via gauging foliated symmetry protected topological phases}},\ }\href
  {https://doi.org/10.1103/PhysRevResearch.6.023166} {\bibfield  {journal}
  {\bibinfo  {journal} {Physical Review Research}\ }\textbf {\bibinfo {volume}
  {6}},\ \bibinfo {eid} {023166} (\bibinfo {year} {2024}{\natexlab{b}})},\
  \Eprint {https://arxiv.org/abs/2401.10677} {arXiv:2401.10677
  [cond-mat.str-el]} \BibitemShut {NoStop}%
\bibitem [{\citenamefont {{Gorantla}}\ \emph {et~al.}(2025)\citenamefont
  {{Gorantla}}, \citenamefont {{Prem}}, \citenamefont {{Tantivasadakarn}},\
  and\ \citenamefont {{Williamson}}}]{Gorantla2025a}%
  \BibitemOpen
  \bibfield  {author} {\bibinfo {author} {\bibfnamefont {P.}~\bibnamefont
  {{Gorantla}}}, \bibinfo {author} {\bibfnamefont {A.}~\bibnamefont {{Prem}}},
  \bibinfo {author} {\bibfnamefont {N.}~\bibnamefont {{Tantivasadakarn}}},\
  and\ \bibinfo {author} {\bibfnamefont {D.~J.}\ \bibnamefont {{Williamson}}},\
  }\bibfield  {title} {\bibinfo {title} {{String membrane nets from higher-form
  gauging: An alternate route to p-string condensation}},\ }\href
  {https://doi.org/10.1103/qq9n-16hk} {\bibfield  {journal} {\bibinfo
  {journal} {\prb}\ }\textbf {\bibinfo {volume} {112}},\ \bibinfo {eid}
  {125124} (\bibinfo {year} {2025})},\ \Eprint
  {https://arxiv.org/abs/2505.13604} {arXiv:2505.13604 [cond-mat.str-el]}
  \BibitemShut {NoStop}%
\bibitem [{\citenamefont {{You}}(2025)}]{You2025}%
  \BibitemOpen
  \bibfield  {author} {\bibinfo {author} {\bibfnamefont {Y.}~\bibnamefont
  {{You}}},\ }\bibfield  {title} {\bibinfo {title} {{Quantum Liquids: Emergent
  Higher-Rank Gauge Theory and Fractons}},\ }\href
  {https://doi.org/10.1146/annurev-conmatphys-040721-023549} {\bibfield
  {journal} {\bibinfo  {journal} {Annual Review of Condensed Matter Physics}\
  }\textbf {\bibinfo {volume} {16}},\ \bibinfo {pages} {83} (\bibinfo {year}
  {2025})},\ \Eprint {https://arxiv.org/abs/2403.17074} {arXiv:2403.17074
  [cond-mat.str-el]} \BibitemShut {NoStop}%
\bibitem [{\citenamefont {{Li}}\ and\ \citenamefont {{Ye}}(2026)}]{Li2026a}%
  \BibitemOpen
  \bibfield  {author} {\bibinfo {author} {\bibfnamefont {B.-X.}\ \bibnamefont
  {{Li}}}\ and\ \bibinfo {author} {\bibfnamefont {P.}~\bibnamefont {{Ye}}},\
  }\bibfield  {title} {\bibinfo {title} {{Infinite-component BF topological
  field theory: Connection of fracton order, Toeplitz braiding, and
  non-Hermitian amplification}},\ }\href {https://doi.org/10.1103/3dh7-ktmd}
  {\bibfield  {journal} {\bibinfo  {journal} {\prb}\ }\textbf {\bibinfo
  {volume} {113}},\ \bibinfo {eid} {125141} (\bibinfo {year} {2026})},\ \Eprint
  {https://arxiv.org/abs/2511.09301} {arXiv:2511.09301 [cond-mat.str-el]}
  \BibitemShut {NoStop}%
\end{thebibliography}%


\begin{thebibliography}{99}
		\makeatletter
		\let\auto@bib@innerbib\@empty
		\makeatother
		
		\bibitem{SM_Li2020}
		M.-Y.~Li and P.~Ye, Fracton physics of spatially extended excitations, Phys. Rev. B \textbf{101}, 245134 (2020).
		
		\bibitem{SM_Li2026}
		M.-Y.~Li, Quantum bootstrap product codes, arXiv:2601.22363 (2026).
		
		\bibitem{SM_VijayHaahFu2016}
		S.~Vijay, J.~Haah, and L.~Fu, Fracton topological order, generalized lattice gauge theory, and duality, Phys. Rev. B \textbf{94}, 235157 (2016).
		
		\bibitem{SM_BravyiHaah2013}
		S.~Bravyi and J.~Haah, Quantum self-correction in the 3D cubic code model, Phys. Rev. Lett. \textbf{111}, 200501 (2013).
		
		\bibitem{SM_Bombin2013}
		H.~Bomb\'in, R.~W.~Chhajlany, M.~Horodecki, and M.~A.~Martin-Delgado, Self-correcting quantum computers, New J. Phys. \textbf{15}, 055023 (2013).
		
		\bibitem{SM_Alicki2010}
		R.~Alicki, M.~Horodecki, P.~Horodecki, and R.~Horodecki, On thermal stability of topological qubit in Kitaev's 4D model, Open Syst. Inf. Dyn. \textbf{17}, 1 (2010) [arXiv:0811.0033].
		
		\bibitem{SM_Haah2013}
		J.~Haah, Commuting Pauli Hamiltonians as maps between free modules, Commun. Math. Phys. \textbf{324}, 351 (2013).
		
	\end{thebibliography}
	
	\clearpage
	\onecolumngrid
	
	\setcounter{section}{0}
	\setcounter{figure}{0}
	\setcounter{table}{0}
	\setcounter{equation}{0}
	\setcounter{theorem}{0}
	\setcounter{proposition}{0}
	\setcounter{lemma}{0}
	\setcounter{corollary}{0}
	\setcounter{definition}{0}
	\setcounter{remark}{0}
	
	\renewcommand{\thesection}{S\arabic{section}}
	\renewcommand{\thetable}{S\arabic{table}}
	\renewcommand{\thefigure}{S\arabic{figure}}
	\renewcommand{\theequation}{S\arabic{equation}}
	\renewcommand{\thetheorem}{S\arabic{theorem}}
	\renewcommand{\theproposition}{S\arabic{proposition}}
	\renewcommand{\thelemma}{S\arabic{lemma}}
	\renewcommand{\thecorollary}{S\arabic{corollary}}
	\renewcommand{\thedefinition}{S\arabic{definition}}
	\renewcommand{\theremark}{S\arabic{remark}}
	\renewcommand{\bibnumfmt}[1]{[S#1]}
	\renewcommand{\citenumfont}[1]{S#1}
	
	\begin{center}
		\Large\textbf{Supplemental Material for ``Thermally stable fracton orders in bootstrapped homological product codes''} \\
		\vspace{0.3cm}
		\normalsize Meng-Yuan Li \\
		\textit{\small Chen-Ning Yang Institute for Advanced Study, Tsinghua University, Beijing 100084, China} \\
		\textit{\small Beijing Key Laboratory of Cold Atom Quantum Computation, Tsinghua University, 100084, Beijing, China}
		\vspace{0.4cm}
	\end{center}
	
	\tableofcontents
	
	\section{Lattice Models and Basic Properties}
	\label{sec:models}
	
	In this section, we give the explicit lattice realizations of the
	quintuple and sextuple codes, including their stabilizer generators,
	representative extended excitations, and logical operators.
	We also establish the restricted mobility of their loop excitations
	and derive the exact code distance of the quintuple code.
	The general lower bounds on logical energy barriers and the proof of
	thermal stability are presented in Secs.~\ref{sec:sm_stability}
	and~\ref{sec:sm_box_proof}.
	
	\subsection{Lattice conventions and the X-cube complex}
	\label{sec:sm_s1_conv}
	\label{sec:sm_s1_qbp}
	
	\emph{Lattice conventions.}---
	We consider a $D$-dimensional hypercubic lattice with unit lattice
	spacing and coordinate directions $\hat{x}_1,\dots,\hat{x}_D$.
	Unless otherwise specified, periodic boundary conditions are imposed
	with linear size $L$.
	
	Following Ref.~\cite{SM_Li2020}, an elementary $a$-cell spanning
	directions $\hat{x}_{i_1},\dots,\hat{x}_{i_a}$ is denoted by
	$\gamma_a^{(i_1\cdots i_a)}$ and labeled by its center coordinates
	$\mathbf r=(r_1,\dots,r_D)$, where
	\begin{equation}
		r_j\in\Z_L+\frac{\epsilon_j}{2},
		\qquad
		\epsilon_j=
		\begin{cases}
			1,&j\in\{i_1,\dots,i_a\},\\
			0,&\text{otherwise}.
		\end{cases}
	\end{equation}
	The corresponding tensor-product summand is
	$[\epsilon_1\cdots\epsilon_D]$, with $a=\sum_j\epsilon_j$.
	
	Two cells of different dimensions $a$ and $b$ are nearest if
	their center-to-center Manhattan distance is $|a-b|/2$.
	Equivalently, the lower-dimensional cell is a face of the
	higher-dimensional one.
	For a stabilizer centered at $\gamma$,
	$\mathsf{X}_{i_1\cdots i_a}$ denotes the product of Pauli $X$
	operators on all $\gamma_a^{(i_1\cdots i_a)}$ cells nearest to
	$\gamma$, and similarly for $\mathsf{Z}_{i_1\cdots i_a}$.
	An additional index $\ell\in\{\spI,\spII\}$ distinguishes
	different species on the same cell.
	
	For $P=X,Z$, we denote an extended Pauli operator supported on
	a set $\mS$ of qubits by
	\begin{equation}
		W^P(\mS):=\prod_{\gamma\in\mS}P_\gamma,
	\end{equation}
	where the qubit label $\gamma$ includes the species index when
	necessary.
	In particular, $\mD_{ij}(\gamma,\ell)$ denotes a rectangular
	array of species-$\ell$ qubits on cells of type $\gamma$,
	extending along $\hat{x}_i$ and $\hat{x}_j$ at fixed remaining
	coordinates.
	The species index is omitted for cells hosting a single qubit.
	The directions spanned by the constituent cells need not
	coincide with those of the membrane.
	
	\emph{The X-cube complex.}---
	For a periodic repetition complex $\cC^{\mathrm{1D}}$, the
	boundary map $\delta_j$ sends a link along $\hat{x}_j$ to its
	two endpoints.
	The $(3,2,0)$-QBP of three such complexes yields the X-cube
	complex~\cite{SM_Li2026}
	\begin{equation}
		\XC:\quad
		\underbrace{[111]^{\spI}\oplus[111]^{\spII}}_{C_2^{\mathrm{XC}}}
		\xrightarrow{\dXC{2}}
		\underbrace{[011]\oplus[101]\oplus[110]}_{C_1^{\mathrm{XC}}}
		\xrightarrow{\dXC{1}}
		\underbrace{[000]}_{C_0^{\mathrm{XC}}},
	\end{equation}
	with
	\begin{equation}
		\dXC{1}=
		\begin{pmatrix}
			\delta_2\delta_3&
			\delta_1\delta_3&
			\delta_1\delta_2
		\end{pmatrix},
		\qquad
		\dXC{2}=
		\begin{pmatrix}
			\delta_1&\delta_1\\
			\delta_2&0\\
			0&\delta_3
		\end{pmatrix}.
		\label{eq:SM_AB_xc}
	\end{equation}
	This gives the conventional X-cube
	model~\cite{SM_VijayHaahFu2016} on the dual lattice, up to an
	exchange of Pauli types.
	
	The two columns of $\dXC{2}$ correspond to independent bootstrap
	branches. The remaining solution $\delta_2+\delta_3$ is their
	sum and is not included as an additional generator.
	Indeed, including all three branches would introduce a
	weight-$3$ cycle at degree $2$, which would become a local
	logical operator in the quintuple code.
	
	\emph{Torus homology.}---
	The construction of BHP codes requires the homology of $\XC$
	at all three degrees.
	
	\begin{lemma}
		\label{lem:SM_xcube_hom}
		On a three-torus of linear sizes $(L_1,L_2,L_3)$, the Betti
		numbers $b_i=\dim_{\F_2}H_i(\XC)$ are
		\begin{equation}
			(b_0,b_1,b_2)
			=(\Sigma_1-2,\,2\Sigma_1-3,\,\Sigma_1-1),
			\qquad
			\Sigma_1=L_1+L_2+L_3.
			\label{eq:SM_xc_hom}
		\end{equation}
	\end{lemma}
	
	\begin{proof}
		A vertex-stabilizer identity is specified by a binary
		function $f(r_1,r_2,r_3)$ whose sum over the four corners
		of every elementary plaquette vanishes.
		The difference of $f$ along each coordinate direction is
		therefore independent of the other two coordinates, giving
		\begin{equation}
			f(r_1,r_2,r_3)=f_1(r_1)+f_2(r_2)+f_3(r_3).
			\label{eq:SM_planar_parity}
		\end{equation}
		The three functions contain $\Sigma_1$ binary variables
		with two independent constant-shift redundancies.
		Hence $b_0=\dim\ker(\dXC{1})^{\mathsf T}=\Sigma_1-2$.
		
		Similarly, a cube-stabilizer identity is specified by two
		binary functions $c_1,c_2$ satisfying
		\begin{equation}
			\delta_2c_1=0,\qquad
			\delta_3c_2=0,\qquad
			\delta_1(c_1+c_2)=0.
			\label{eq:SM_xc_top_cycle}
		\end{equation}
		Thus $c_1$ and $c_2$ are independent of $r_2$ and $r_3$,
		respectively, and their differences along $\hat{x}_1$
		coincide. The general solution is
		\begin{equation}
			c_1=f_1(r_1)+f_3(r_3),\qquad
			c_2=f_1(r_1)+f_2(r_2),
			\label{eq:SM_xc_top_parameterization}
		\end{equation}
		with one redundancy corresponding to adding $1$ to all
		three functions simultaneously.
		Hence $b_2=\dim\ker\dXC{2}=\Sigma_1-1$.
		
		Finally, the vanishing Euler characteristic of $\XC$
		gives $b_1=b_0+b_2=2\Sigma_1-3$.
	\end{proof}
	
	\subsection{Stabilizer Hamiltonian of the quintuple code}
	\label{sec:quin_def}
	
	The quintuple code $\BHPcode{1}{2}{2}$ is defined by the
	degree-$2$ window of
	\begin{equation}
		T=\BHPcomplex{1}{2}
		=\XC\otimes\cC^{(4)}\otimes\cC^{(5)},
	\end{equation}
	where $\cC^{(4)}$ and $\cC^{(5)}$ are $\cC^{\mathrm{1D}}$ complexes
	along the two lateral directions $\hat{x}_4,\hat{x}_5$.
	The remaining three directions $\hat{x}_1,\hat{x}_2,\hat{x}_3$
	are referred to as the base directions.
	
	The five chain groups $T_0,\dots,T_4$ contain
	$(1,5,9,7,2)$ generators per unit cell, respectively.
	Their geometric assignments are summarized in
	Table~\ref{tab:SM_5d_cells} and
	Fig.~\ref{fig:fork_quintuple} of the main text.
	
	\begin{table}[tbp]
		\caption{Cell assignments of the 5D quintuple code.
			The blocks $u_q^{(i)}$ specify the components of a
			chain vector $u_q\in T_q$.
			For qubits, the last column gives the numbers of
			incident $X$- and $Z$-stabilizers, respectively.
			For stabilizers and redundancy relations, it gives
			the numbers of constituent qubits and stabilizers,
			respectively.}
		\label{tab:SM_5d_cells}
		\begin{ruledtabular}
			\begin{tabular}{llll}
				Chain block & Geometric cells & Number per unit cell
				& Degrees or weights\\
				\colrule
				\multicolumn{4}{l}{\textit{Physical qubits ($T_2$)}}\\
				$u_2^{(1)}$
				& $\gamma_3^{(123)}$ ($\spI,\spII$)
				& $2$ & $(4,4)$ each\\
				$u_2^{(2)}$
				& $\gamma_3^{(234)},\gamma_3^{(134)},\gamma_3^{(124)}$
				& $3$ & $(6,6),(6,4),(6,4)$\\
				$u_2^{(3)}$
				& $\gamma_3^{(235)},\gamma_3^{(135)},\gamma_3^{(125)}$
				& $3$ & $(6,6),(6,4),(6,4)$\\
				$u_2^{(4)}$
				& $\gamma_2^{(45)}$
				& $1$ & $(4,12)$\\
				\colrule
				\multicolumn{4}{l}{\textit{$X$-stabilizers ($T_1$)}}\\
				$u_1^{(1)}$
				& $\gamma_2^{(23)},\gamma_2^{(13)},\gamma_2^{(12)}$
				& $3$ & $8,6,6$\\
				$u_1^{(2)},u_1^{(3)}$
				& $\gamma_1^{(4)},\gamma_1^{(5)}$
				& $2$ & $14,14$\\
				\colrule
				\multicolumn{4}{l}{\textit{$Z$-stabilizers ($T_3$)}}\\
				$u_3^{(1)}$
				& $\gamma_4^{(1234)}$ ($\spI,\spII$)
				& $2$ & $6,6$\\
				$u_3^{(2)}$
				& $\gamma_4^{(1235)}$ ($\spI,\spII$)
				& $2$ & $6,6$\\
				$u_3^{(3)}$
				& $\gamma_4^{(2345)},\gamma_4^{(1345)},
				\gamma_4^{(1245)}$
				& $3$ & $8,8,8$\\
				\colrule
				\multicolumn{4}{l}{\textit{Local redundancy relations}}\\
				$u_0$ & $\gamma_0$ & $1$ & $16$\\
				$u_4$ & $\gamma_5^{(12345)}$ ($\spI,\spII$)
				& $2$ & $8,8$
			\end{tabular}
		\end{ruledtabular}
	\end{table}
	
	\emph{Boundary maps.}---
	Using the block ordering in Table~\ref{tab:SM_5d_cells}, the
	homological-product differentials are
	\begin{equation}
		\begin{aligned}
			\dHP{1}&=
			\begin{pmatrix}
				\dXC{1}&\delta_4&\delta_5
			\end{pmatrix},
			&
			\dHP{2}&=
			\begin{pmatrix}
				\dXC{2}&\delta_4&\delta_5&0\\
				0&\dXC{1}&0&\delta_5\\
				0&0&\dXC{1}&\delta_4
			\end{pmatrix},
			\\[6pt]
			\dHP{3}&=
			\begin{pmatrix}
				\delta_4&\delta_5&0\\
				\dXC{2}&0&\delta_5\\
				0&\dXC{2}&\delta_4\\
				0&0&\dXC{1}
			\end{pmatrix},
			&
			\dHP{4}&=
			\begin{pmatrix}
				\delta_5\\
				\delta_4\\
				\dXC{2}
			\end{pmatrix},
		\end{aligned}
		\label{eq:SM_5d_mats}
	\end{equation}
	where identity maps on spectator factors are implicit.
	The rows of $\dHP{2}$ and columns of $\dHP{3}$ specify the
	$X$- and $Z$-stabilizers, respectively, while $\dHP{1}$ and
	$\dHP{4}$ specify their local redundancy relations.
	
	\emph{Stabilizer generators.}---
	The Hamiltonian reads
	\begin{equation}
		H=-J_X\sum_A A-J_Z\sum_B B,
		\qquad J_X,J_Z>0,
		\label{eq:SM_5d_ham}
	\end{equation}
	with $J_X=J_Z=1$ in the main text.
	In the nearest-cell notation, the five $X$-stabilizers per
	unit cell are
	\begin{align}
		A_{\gamma_2^{(23)}}
		&=\mathsf{X}_{123,\spI}\mathsf{X}_{123,\spII}
		\mathsf{X}_{234}\mathsf{X}_{235},
		\label{eq:SM_Ar1}\\
		A_{\gamma_2^{(13)}}
		&=\mathsf{X}_{123,\spI}
		\mathsf{X}_{134}\mathsf{X}_{135},
		\label{eq:SM_Ar2}\\
		A_{\gamma_2^{(12)}}
		&=\mathsf{X}_{123,\spII}
		\mathsf{X}_{124}\mathsf{X}_{125},
		\label{eq:SM_Ar3}\\
		A_{\gamma_1^{(4)}}
		&=\mathsf{X}_{45}
		\mathsf{X}_{234}\mathsf{X}_{134}\mathsf{X}_{124},
		\label{eq:SM_As4}\\
		A_{\gamma_1^{(5)}}
		&=\mathsf{X}_{45}
		\mathsf{X}_{235}\mathsf{X}_{135}\mathsf{X}_{125}.
		\label{eq:SM_As5}
	\end{align}
	The seven $Z$-stabilizers per unit cell are
	\begin{align}
		B_{\gamma_4^{(1234)},\spI}
		&=\mathsf{Z}_{123,\spI}
		\mathsf{Z}_{234}\mathsf{Z}_{134},
		\label{eq:SM_Bd41}\\
		B_{\gamma_4^{(1234)},\spII}
		&=\mathsf{Z}_{123,\spII}
		\mathsf{Z}_{234}\mathsf{Z}_{124},
		\label{eq:SM_Bd42}\\
		B_{\gamma_4^{(1235)},\spI}
		&=\mathsf{Z}_{123,\spI}
		\mathsf{Z}_{235}\mathsf{Z}_{135},
		\label{eq:SM_Bd51}\\
		B_{\gamma_4^{(1235)},\spII}
		&=\mathsf{Z}_{123,\spII}
		\mathsf{Z}_{235}\mathsf{Z}_{125},
		\label{eq:SM_Bd52}\\
		B_{\gamma_4^{(2345)}}
		&=\mathsf{Z}_{234}\mathsf{Z}_{235}\mathsf{Z}_{45},
		\label{eq:SM_Be1}\\
		B_{\gamma_4^{(1345)}}
		&=\mathsf{Z}_{134}\mathsf{Z}_{135}\mathsf{Z}_{45},
		\label{eq:SM_Be2}\\
		B_{\gamma_4^{(1245)}}
		&=\mathsf{Z}_{124}\mathsf{Z}_{125}\mathsf{Z}_{45}.
		\label{eq:SM_Be3}
	\end{align}
	For example, $A_{\gamma_1^{(4)}}$ acts on two lateral
	plaquettes and four cubes of each of the three indicated
	orientations, giving weight $2+3\times4=14$.
	Representative stabilizers are illustrated in
	Fig.~\ref{fig:quintuple_stab_deform}(a) of the main text.
	
	\emph{Local redundancy relations.}---
	At each vertex $\gamma_0$, the product of the twelve nearest
	base-plaquette and four nearest lateral-link $X$-stabilizers
	is the identity:
	\begin{equation}
		\prod_{\substack{\gamma_2^{(bc)}\text{ nearest to }\gamma_0\\
				1\le b<c\le3}}
		A_{\gamma_2^{(bc)}}
		\prod_{\substack{\gamma_1^{(j)}\text{ nearest to }\gamma_0\\
				j=4,5}}
		A_{\gamma_1^{(j)}}=I.
		\label{eq:SM_5d_X_relation}
	\end{equation}
	At each $5$-cell, there are two $Z$-stabilizer identities,
	each involving the two nearest stabilizers of each of the
	following four types:
	\begin{equation}
		\begin{array}{c|cccc}
			\spI&
			B_{\gamma_4^{(1234)},\spI}&
			B_{\gamma_4^{(1235)},\spI}&
			B_{\gamma_4^{(2345)}}&
			B_{\gamma_4^{(1345)}}\\[3pt]
			\spII&
			B_{\gamma_4^{(1234)},\spII}&
			B_{\gamma_4^{(1235)},\spII}&
			B_{\gamma_4^{(2345)}}&
			B_{\gamma_4^{(1245)}}
		\end{array}
		\label{eq:SM_5d_redundancies}
	\end{equation}
	Every excitation configuration must have even parity in
	each of these local relations, forbidding isolated stabilizer
	violations in both Pauli sectors.
	
	\subsection{Extended excitations of the quintuple code}
	\label{sec:quin_exc}
	\label{sec:sm_s1_mobility}
	
	Following Ref.~\cite{SM_Li2020}, we denote by $(d_e,d_m)$ an
	intrinsically $d_e$-dimensional excitation freely mobile and
	deformable within a $d_m$-dimensional subsystem.
	Their generating operators are summarized in
	Table~\ref{tab:SM_5d_exc}.
	
	\begin{table}[tbp]
		\caption{Representative loop excitations of the quintuple
			code generated by membranes in the lateral $(4,5)$
			plane.
			The notation $\langle i_1,\dots,i_a\rangle$ abbreviates
			$\langle\hat{x}_{i_1},\dots,\hat{x}_{i_a}\rangle$.
			The double-layer membrane $\widetilde W_3^Z$ is defined
			in Eq.~\eqref{eq:SM_dipole_W}.
			The three flavors of $(1,3)$ loops are labeled by their
			allowed base direction.}
		\label{tab:SM_5d_exc}
		\begin{ruledtabular}
			\begin{tabular}{llll}
				Excitation & Generating operator
				& Violated stabilizers & Mobile subsystem\\
				\colrule
				$(1,2)$ loop
				& $W^Z(\mD_{45}(\gamma_2^{(45)}))$
				& $A$ & $\langle4,5\rangle$\\[3pt]
				$(1,4)$ loop dipole
				& $\widetilde W_3^Z(\mD_{45}(\gamma_2^{(45)}))$
				& $A$ & $\langle1,2,4,5\rangle$\\[3pt]
				$(1,3)$ loop, $f=1$
				& $W^X(\mD_{45}(\gamma_3^{(123)},\spI)
				\cup\mD_{45}(\gamma_3^{(123)},\spII))$
				& $B$ ($\spI,\spII$)
				& $\langle1,4,5\rangle$\\[3pt]
				$(1,3)$ loop, $f=2$
				& $W^X(\mD_{45}(\gamma_3^{(123)},\spI))$
				& $B$ ($\spI$)
				& $\langle2,4,5\rangle$\\[3pt]
				$(1,3)$ loop, $f=3$
				& $W^X(\mD_{45}(\gamma_3^{(123)},\spII))$
				& $B$ ($\spII$)
				& $\langle3,4,5\rangle$
			\end{tabular}
		\end{ruledtabular}
	\end{table}
	
	\emph{$(1,2)$ loops and $(1,4)$ loop dipoles.}---
	By Eqs.~\eqref{eq:SM_As4} and~\eqref{eq:SM_As5}, the membrane
	\begin{equation}
		W^Z(\mD_{45}(\gamma_2^{(45)}))
		=\prod_{\gamma\in\mD_{45}(\gamma_2^{(45)})}Z_\gamma
		\label{eq:SM_WZ45}
	\end{equation}
	on an $R\times S$ rectangle flips only the $2R+2S$
	$X$-stabilizers on its boundary links, generating a $(1,2)$
	loop.
	Attaching a transverse membrane
	$W^Z(\mD_{24}(\gamma_3^{(234)}))$ produces a double line of
	excited $A_{\gamma_1^{(4)}}$ stabilizers along the shared
	boundary, separated along $\hat{x}_3$.
	Only one line cancels the original segment, leaving an energetic
	crease and forming a chairon-type complex excitation
	[Fig.~\ref{fig:quintuple_stab_deform}(b) of the main text].
	
	In contrast, the double-layer membrane
	\begin{equation}
		\widetilde W_3^Z(\mD_{45}(\gamma_2^{(45)}))
		:=
		\prod_{\gamma\in\mD_{45}(\gamma_2^{(45)})}
		Z_\gamma Z_{\gamma+\hat{x}_3}
		\label{eq:SM_dipole_W}
	\end{equation}
	generates a pair of $(1,2)$ loops whose shared boundary with
	the transverse membrane cancels completely.
	Compatible membranes exist on all six coordinate two-planes of
	$\langle\hat{x}_1,\hat{x}_2,\hat{x}_4,\hat{x}_5\rangle$,
	as listed in Table~\ref{tab:SM_dipole_planes}.
	
	\begin{table}[tbp]
		\caption{Compatible membranes generating a $(1,4)$ loop
			dipole with separation along $\hat{x}_3$.
			The last two columns specify the excited stabilizers
			along the two boundary directions of each membrane.
			The prefix $2\times$ denotes a double line separated
			by one lattice spacing along $\hat{x}_3$.}
		\label{tab:SM_dipole_planes}
		\begin{ruledtabular}
			\begin{tabular}{llll}
				Plane $(i,j)$ & Generating operator
				& Boundary along $\hat{x}_i$
				& Boundary along $\hat{x}_j$\\
				\colrule
				$(4,5)$
				& $\widetilde W_3^Z(\mD_{45}(\gamma_2^{(45)}))$
				& $2\times A_{\gamma_1^{(4)}}$
				& $2\times A_{\gamma_1^{(5)}}$\\[3pt]
				$(2,4)$
				& $W^Z(\mD_{24}(\gamma_3^{(234)}))$
				& $A_{\gamma_2^{(23)}}$
				& $2\times A_{\gamma_1^{(4)}}$\\[3pt]
				$(2,5)$
				& $W^Z(\mD_{25}(\gamma_3^{(235)}))$
				& $A_{\gamma_2^{(23)}}$
				& $2\times A_{\gamma_1^{(5)}}$\\[3pt]
				$(1,4)$
				& $W^Z(\mD_{14}(\gamma_3^{(134)}))$
				& $A_{\gamma_2^{(13)}}$
				& $2\times A_{\gamma_1^{(4)}}$\\[3pt]
				$(1,5)$
				& $W^Z(\mD_{15}(\gamma_3^{(135)}))$
				& $A_{\gamma_2^{(13)}}$
				& $2\times A_{\gamma_1^{(5)}}$\\[3pt]
				$(1,2)$
				& $W^Z(\mD_{12}(\gamma_3^{(123)},\spI))$
				& $A_{\gamma_2^{(13)}}$
				& $A_{\gamma_2^{(23)}}$
			\end{tabular}
		\end{ruledtabular}
	\end{table}
	
	The boundary stabilizers depend only on the segment direction,
	rather than the membrane orientation.
	Consequently, these membranes can be joined along matching
	boundaries without producing additional excitations, giving
	a $(1,4)$ loop dipole.
	Analogous dipoles exist for separations along $\hat{x}_1$
	and $\hat{x}_2$.
	
	\emph{$(1,3)$ loops.}---
	In the opposite Pauli sector, the two species of
	$\gamma_3^{(123)}$ qubits allow three nontrivial local
	operators,
	\begin{equation}
		X_{\gamma,\spI}X_{\gamma,\spII},\qquad
		X_{\gamma,\spI},\qquad
		X_{\gamma,\spII},
		\label{eq:SM_flavor_fusion}
	\end{equation}
	which we label by flavors $f=1,2,3$, respectively.
	A lateral membrane of flavor $f$ excites
	$B_{\gamma_4^{(1234)},\ell}$ and
	$B_{\gamma_4^{(1235)},\ell}$ stabilizers along its boundary,
	with species determined by Table~\ref{tab:SM_5d_exc}.
	
	For each flavor, the compatible $X$-membranes in the three
	coordinate two-planes of
	$\langle\hat{x}_f,\hat{x}_4,\hat{x}_5\rangle$ are
	\begin{equation}
		\begin{array}{c|ccc}
			\text{Flavor}
			&(4,5)\text{ membrane}
			&(f,4)\text{ membrane}
			&(f,5)\text{ membrane}\\
			\hline
			1
			&\gamma_3^{(123)}\;(\spI,\spII)
			&\gamma_3^{(235)}
			&\gamma_3^{(234)}\\[3pt]
			2
			&\gamma_3^{(123)}\;(\spI)
			&\gamma_3^{(135)}
			&\gamma_3^{(134)}\\[3pt]
			3
			&\gamma_3^{(123)}\;(\spII)
			&\gamma_3^{(125)}
			&\gamma_3^{(124)}
		\end{array}
		\label{eq:SM_13_membranes}
	\end{equation}
	where each entry specifies the qubits acted upon by $X$.
	Membranes in the same row join without a crease
	[Fig.~\ref{fig:quintuple_stab_deform}(c) of the main text].
	Joining two different flavors along a common lateral boundary
	instead leaves a crease carrying the third flavor, since the
	product of all three operators in
	Eq.~\eqref{eq:SM_flavor_fusion} is the identity.
	
	\emph{Cubic-framework complex excitations.}---
	Let $\mathcal V_{123}(\gamma_2^{(45)})$ denote a rectangular
	array of $\gamma_2^{(45)}$ qubits of size
	$R_1\times R_2\times R_3$ in the base subsystem at fixed
	lateral coordinates.
	The operator
	\begin{equation}
		W^X(\mathcal V_{123}(\gamma_2^{(45)}))
		=\prod_{\gamma\in\mathcal V_{123}(\gamma_2^{(45)})}X_\gamma
		\label{eq:SM_WX_cubic}
	\end{equation}
	generates a cubic framework of
	$4(R_1+R_2+R_3)$ violated $Z$-stabilizers
	[Fig.~\ref{fig:quintuple_stab_deform}(d) of the main text].
	Indeed, Eqs.~\eqref{eq:SM_Be1}--\eqref{eq:SM_Be3} imply that
	all violations cancel except along the twelve edges, where
	the stabilizer types are
	\begin{equation}
		\begin{array}{c|ccc}
			\text{Edge direction}
			&\hat{x}_1&\hat{x}_2&\hat{x}_3\\
			\hline
			\text{Violated stabilizer}
			&B_{\gamma_4^{(2345)}}
			&B_{\gamma_4^{(1345)}}
			&B_{\gamma_4^{(1245)}}
		\end{array}
	\end{equation}
	At each corner, three edges of different flavors meet at a
	trivalent junction satisfying both local $Z$-stabilizer
	redundancies in Eq.~\eqref{eq:SM_5d_redundancies}.
	This gives a non-manifold-like complex excitation in the
	terminology of Ref.~\cite{SM_Li2020}.
	
	\emph{Restricted mobility.}---
	The compatible membranes above establish the allowed
	deformations of the three loop families.
	We now verify that their restricted mobility is intrinsic,
	rather than a consequence of the particular membrane
	operators chosen above.
	
	\begin{proposition}[Transverse rigidity of loop excitations]
		\label{prop:SM_loop_rigidity}
		Consider an $R\times S$ rectangular loop or loop dipole
		in the lateral plane from Table~\ref{tab:SM_5d_exc},
		on the infinite lattice.
		A unit translation within its mobile subsystem can be
		implemented by a Pauli operator of weight $O(R+S)$,
		whereas a unit translation along any forbidden coordinate
		direction requires weight at least $2RS$.
	\end{proposition}
	
	\begin{proof}
		For an allowed translation, the difference between the
		original and translated configurations is generated by
		membrane strips along the boundary, using the compatible
		membranes listed above.
		Their total weight is $O(R+S)$.
		
		For a forbidden translation, we project the syndrome onto
		the lateral directions and the translation direction,
		summing over the remaining base coordinates modulo~$2$.
		Such a projection cannot increase the number of occupied
		qubits in a binary configuration.
		
		\emph{$(1,2)$ loops.}---
		Consider translation along $\hat{x}_3$ and project the
		excited lateral-link $X$-stabilizers by summing over
		$r_1,r_2$.
		A $\gamma_3^{(123)}$ qubit does not contribute to these
		stabilizers, while a $\gamma_3^{(bc4)}$ or
		$\gamma_3^{(bc5)}$ qubit contributes four parallel links
		at the corners of a base plaquette.
		At least one of its two base directions is summed over,
		so these contributions cancel pairwise.
		
		The projected syndrome in each fixed-$r_3$ layer is
		therefore precisely the boundary of the projected
		$\gamma_2^{(45)}$ qubits acted upon by $Z$.
		On an infinite square lattice, a finite plaquette
		configuration is uniquely determined by its boundary,
		since there is no nonempty finite boundaryless
		$2$-chain.
		
		A translation operator must produce the original and
		translated loops simultaneously.
		Their projected boundaries thus require the entire
		$R\times S$ rectangle to be filled in each of two
		distinct layers, giving weight at least $2RS$.
		The same argument applies to the other base directions.
		
		\emph{$(1,4)$ loop dipoles.}---
		For a dipole initially occupying layers $r_3=0,1$,
		translation along $\hat{x}_3$ produces a syndrome
		consisting of two loops at $r_3=0,2$, since the shared
		layer cancels.
		The preceding projection again gives the lower bound
		$2RS$.
		
		\emph{$(1,3)$ loops.}---
		For a flavor-$f$ loop translated along $\hat{x}_a$,
		$a\neq f$, project the occupations of
		$B_{\gamma_4^{(1234)},\ell}$ and
		$B_{\gamma_4^{(1235)},\ell}$ onto
		$\langle\hat{x}_a,\hat{x}_4,\hat{x}_5\rangle$.
		Contributions from transverse membrane qubits associated
		with directions $\hat{x}_b$, $b\neq a$, cancel pairwise
		under the projection.
		The remaining transverse contributions carry flavor $a$
		and are eliminated by retaining the following species
		parity:
		\begin{equation}
			\begin{array}{c|ccc}
				\text{Translation direction}
				&\hat{x}_1&\hat{x}_2&\hat{x}_3\\
				\hline
				\text{Retained parity}
				&\spI+\spII&\spII&\spI
			\end{array}
			\label{eq:SM_flavor_projection}
		\end{equation}
		Here $\spI+\spII$ denotes addition modulo~$2$.
		Each retained parity vanishes for flavor $a$ but is
		nonzero for either of the other two flavors.
		
		Consequently, only $\gamma_3^{(123)}$ qubits contribute
		to the retained parity, and the original and translated
		loops both survive.
		Identifying the projected stabilizers with edges of the
		dual lateral lattice, the same unique-filling argument
		gives the lower bound $2RS$.
	\end{proof}
	
	The lower bounds also hold on a sufficiently large torus
	for fixed $R,S$, where noncontractible complementary fillings
	are more costly.
	These bounds characterize the operator weight required for
	translation, rather than its energy barrier: a contractible
	loop can, for example, be annihilated and recreated in another
	layer without a macroscopic excess energy cost.
	
	\subsection{Logical operators, code distance, and energy barrier}
	\label{sec:sm_s1_dist}
	
	\emph{Ground-state degeneracy.}---
	Since a periodic repetition complex has one-dimensional
	homology in both degrees $0$ and $1$, the K\"unneth formula
	gives
	\begin{equation}
		H_2(T)\cong
		H_2(\XC)\oplus H_1(\XC)^{\oplus2}\oplus H_0(\XC).
		\label{eq:SM_5d_kunneth}
	\end{equation}
	Using Lemma~\ref{lem:SM_xcube_hom}, we obtain
	\begin{equation}
		k=b_2+2b_1+b_0=6(L_1+L_2+L_3)-9,
	\end{equation}
	independent of the lateral sizes $L_4,L_5$.
	On an isotropic five-torus,
	\begin{equation}
		k=18L-9,\qquad \mathrm{GSD}=2^{18L-9}.
		\label{eq:SM_5d_k}
	\end{equation}
	
	\emph{Membrane logical operators.}---
	Extending the membranes generating $(1,2)$ and $(1,3)$ loops
	over entire noncontractible lateral planes gives the
	zero-syndrome operators
	\begin{align}
		\overline Z
		&=\prod_{\gamma\in\mD_{45}(\gamma_2^{(45)})}Z_\gamma,
		\label{eq:SM_5d_Z_logical}\\
		\overline X_\ell
		&=\prod_{\gamma\in\mD_{45}(\gamma_3^{(123)})}
		X_{\gamma,\ell},
		\qquad \ell\in\{\spI,\spII\}.
		\label{eq:SM_5d_X_logical}
	\end{align}
	Their nontriviality follows from parity at fixed lateral
	coordinates.
	Every $Z$-stabilizer acts on either zero or four
	$\gamma_2^{(45)}$ qubits at given lateral coordinates,
	whereas $\overline Z$ acts on exactly one.
	Similarly, every $X$-stabilizer acts on an even number of
	$\gamma_3^{(123)}$ qubits of each species at given lateral
	coordinates, whereas $\overline X_\ell$ acts on exactly one
	of species $\ell$.
	Neither operator is therefore a product of stabilizers.
	Both have weight $L^2$, giving $d_X,d_Z\le L^2$.
	
	\emph{Exact code distance.}---
	For the matching lower bound, we use two properties of the
	X-cube complex on an isotropic three-torus:
	
	\begin{enumerate}
		\item Every nontrivial $X$- or $Z$-logical operator has
		weight at least $L$~\cite{SM_VijayHaahFu2016}.
		
		\item Every nonzero binary selection of vertex or cube
		stabilizers whose product is the identity contains at
		least $L^2$ generators.
	\end{enumerate}
	
	The second property follows from
	Eqs.~\eqref{eq:SM_planar_parity}
	and~\eqref{eq:SM_xc_top_parameterization}.
	For example, if $f_1$ in Eq.~\eqref{eq:SM_planar_parity}
	is nonconstant, every column parallel to $\hat{x}_1$
	contains at least one selected vertex, giving weight at
	least $L^2$.
	The other directions and the two cube species obey the same
	argument, while any nonzero constant component has weight
	$L^3$.
	
	\begin{proposition}[Exact distance of the quintuple code]
		\label{prop:SM_5d_distance}
		On an isotropic five-torus of linear size $L\ge2$,
		\begin{equation}
			d_X=d_Z=d=L^2.
		\end{equation}
	\end{proposition}
	
	\begin{proof}
		Consider a nontrivial $Z$-logical operator represented by
		a cycle
		$u_2=(u_2^{(1)},u_2^{(2)},u_2^{(3)},u_2^{(4)})$
		in the block ordering of Table~\ref{tab:SM_5d_cells}.
		
		For a periodic repetition complex, the degree-$1$
		homology class is detected by evaluating the occupation
		of any fixed link, while the degree-$0$ class is detected
		by summing vertex occupations modulo~$2$.
		Tensoring these maps with the identity on $\XC$ extracts
		the corresponding K\"unneth components in
		Eq.~\eqref{eq:SM_5d_kunneth}.
		Different choices of link induce the same map on homology.
		
		At least one of the following components is nonzero.
		
		\emph{$H_0(\XC)$ component.}---
		Fixing both lateral link coordinates in $u_2^{(4)}$
		gives a nonzero $H_0(\XC)$ class on each of the $L^2$
		disjoint slices.
		Hence $\wt(u_2^{(4)})\ge L^2$.
		
		\emph{$H_1(\XC)$ components.}---
		For a nonzero component wrapping around $\hat{x}_4$,
		fix the $\hat{x}_4$ link coordinate in $u_2^{(2)}$
		and sum over the $\hat{x}_5$ vertex coordinate.
		Each of the $L$ disjoint slices gives a nontrivial
		X-cube logical operator of weight at least $L$.
		Since summation modulo~$2$ cannot increase weight,
		$\wt(u_2^{(2)})\ge L^2$.
		The other component follows by exchanging directions
		$4$ and $5$.
		
		\emph{$H_2(\XC)$ component.}---
		Summing $u_2^{(1)}$ over both lateral vertex coordinates
		gives a nonzero cube-stabilizer identity of $\XC$,
		involving at least $L^2$ generators.
		Thus $\wt(u_2^{(1)})\ge L^2$.
		
		For $X$-logical operators, the dual argument interchanges
		slicing and summation on each repetition factor.
		The three possibilities are $L^2$ nonempty slices of
		$u_2^{(1)}$, $L$ disjoint slices supporting nontrivial
		X-cube $X$-logical operators, or a nonzero vertex-stabilizer
		identity obtained by summing $u_2^{(4)}$ over both lateral
		coordinates.
		Each again requires at least $L^2$ qubits.
		
		Together with Eqs.~\eqref{eq:SM_5d_Z_logical}
		and~\eqref{eq:SM_5d_X_logical}, this establishes
		$d_X=d_Z=L^2$.
	\end{proof}
	
	\emph{Logical energy barrier.}---
	Both logical membranes in
	Eqs.~\eqref{eq:SM_5d_Z_logical}
	and~\eqref{eq:SM_5d_X_logical} can be grown row by row using
	single-qubit Pauli operators.
	A partially completed membrane has at most two boundary loops
	of total length $2L$ with two additional step edges.
	Thus
	\begin{equation}
		\Delta_Z\le4J_X(L+1),\qquad
		\Delta_X\le4J_Z(L+1).
		\label{eq:SM_5d_barrier_upper}
	\end{equation}
	The matching $\Omega(L)$ lower bounds for arbitrary logical
	paths follow from Sec.~\ref{sec:sm_s2_barrier}.
	
	Combining these results, the quintuple code has parameters
	\begin{equation}
		[[9L^5,\;18L-9,\;L^2]],
		\qquad
		\Delta_X,\Delta_Z=\Theta(L).
	\end{equation}
	
	\subsection{The sextuple code}
	\label{sec:sext_def}
	
	Replacing the two lateral repetition complexes of the
	quintuple code by a second X-cube complex gives the sextuple
	code $\BHPcode{2}{0}{2}$, defined by
	\begin{equation}
		T=\BHPcomplex{2}{0}
		=\cC^{\mathrm{XC}}_{(123)}
		\otimes\cC^{\mathrm{XC}}_{(456)}.
		\label{eq:SM_sext_complex}
	\end{equation}
	The model is invariant under the exchange of its two
	three-dimensional coordinate blocks,
	\begin{equation}
		\mathcal F:\quad
		(\hat{x}_1,\hat{x}_2,\hat{x}_3)
		\longleftrightarrow
		(\hat{x}_4,\hat{x}_5,\hat{x}_6).
		\label{eq:SM_factor_swap}
	\end{equation}
	
	\emph{Stabilizer Hamiltonian.}---
	The five chain groups $T_0,\dots,T_4$ contain
	$(1,6,13,12,4)$ generators per unit cell, respectively.
	The physical qubits consist of two species on each of
	$\gamma_3^{(123)}$ and $\gamma_3^{(456)}$, together with
	nine qubits on mixed $4$-cells spanning two directions in
	each block.
	The complete cell assignments are summarized in
	Table~\ref{tab:SM_6d_cells}.
	
	\begin{table}[tbp]
		\caption{Cell assignments of the 6D sextuple code.
			Here $1\le b<c\le3$ and $4\le\mu<\nu\le6$.
			The last column follows the conventions of
			Table~\ref{tab:SM_5d_cells}.
			For a mixed $4$-cell, the $Z$-stabilizer degree is
			$8$ if it omits both $\hat{x}_1$ and $\hat{x}_4$,
			$6$ if it omits exactly one of them, and $4$
			otherwise.}
		\label{tab:SM_6d_cells}
		\begin{ruledtabular}
			\begin{tabular}{lll}
				Geometric cells & Number per unit cell
				& Degrees or weights\\
				\colrule
				\multicolumn{3}{l}{\textit{Physical qubits ($T_2$)}}\\
				$\gamma_3^{(123)}$ ($\spI,\spII$)
				& $2$ & $(4,12)$ each\\
				$\gamma_4^{(bc\mu\nu)}$
				& $9$ & $(8,4),(8,6)$ or $(8,8)$\\
				$\gamma_3^{(456)}$ ($\spI,\spII$)
				& $2$ & $(4,12)$ each\\
				\colrule
				\multicolumn{3}{l}{\textit{$X$-stabilizers ($T_1$)}}\\
				$\gamma_2^{(23)},\gamma_2^{(13)},\gamma_2^{(12)}$
				& $3$ & $16,14,14$\\
				$\gamma_2^{(56)},\gamma_2^{(46)},\gamma_2^{(45)}$
				& $3$ & $16,14,14$\\
				\colrule
				\multicolumn{3}{l}{\textit{$Z$-stabilizers ($T_3$)}}\\
				$\gamma_5^{(123\mu\nu)}$ ($\spI,\spII$)
				& $6$ & $8$ each\\
				$\gamma_5^{(bc456)}$ ($\spI,\spII$)
				& $6$ & $8$ each\\
				\colrule
				\multicolumn{3}{l}{\textit{Local redundancy relations}}\\
				$\gamma_0$
				& $1$ & $24$\\
				$\gamma_6^{(123456)}$ (four species)
				& $4$ & $8$ each
			\end{tabular}
		\end{ruledtabular}
	\end{table}
	
\begin{figure}[tbp]
		\centering
		\includegraphics[width=0.96\textwidth]
		{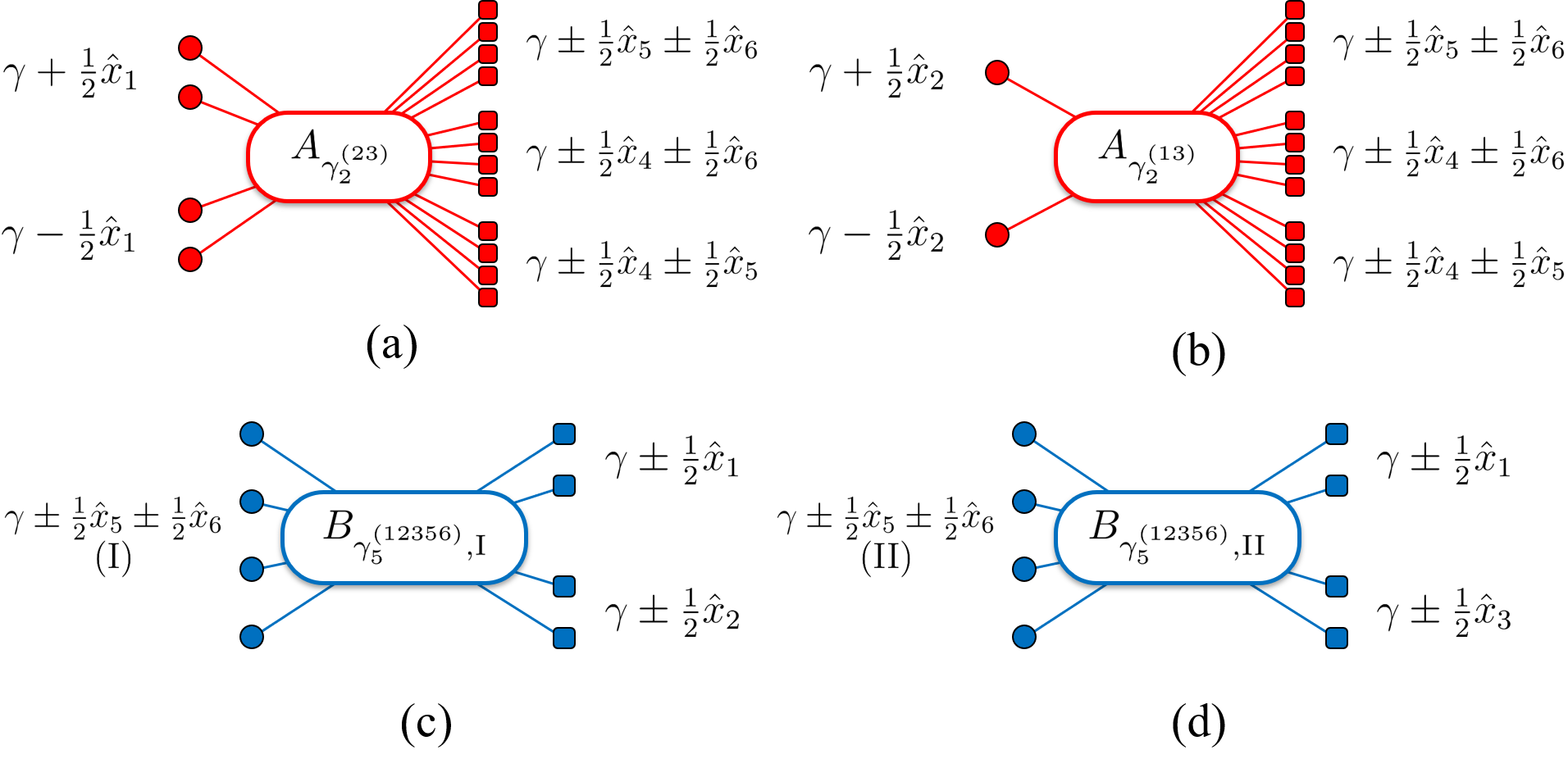}
		\caption{Representative stabilizers of the 6D sextuple code.
			Red and blue denote $X$- and $Z$-type stabilizers and
			their incident qubit operators, respectively.
			(a)~$A_{\gamma_2^{(23)}}$ (weight $16$), coupling to
			both species on $\gamma_3^{(123)}$ and twelve mixed
			$4$-cell qubits.
			(b)~$A_{\gamma_2^{(13)}}$ (weight $14$), coupling to
			only species $\spI$ on $\gamma_3^{(123)}$.
			(c),(d)~$B_{\gamma_5^{(12356)},\spI}$ and
			$B_{\gamma_5^{(12356)},\spII}$ (weight $8$ each).
			Qubit positions are labeled by their offsets from
			the central stabilizer cell $\gamma$, with independent
			$\pm$ signs.}
		\label{fig:SM_sextuple_stabilizers}
	\end{figure}

	The Hamiltonian again takes the form
	$H=-J_X\sum_A A-J_Z\sum_B B$.
	The three $X$-stabilizers associated with the first block are
	\begin{align}
		A_{\gamma_2^{(23)}}
		&=\mathsf{X}_{123,\spI}\mathsf{X}_{123,\spII}
		\mathsf{X}_{2356}\mathsf{X}_{2346}\mathsf{X}_{2345},
		\label{eq:SM_Sext_Ar1}\\
		A_{\gamma_2^{(13)}}
		&=\mathsf{X}_{123,\spI}
		\mathsf{X}_{1356}\mathsf{X}_{1346}\mathsf{X}_{1345},
		\label{eq:SM_Sext_Ar2}\\
		A_{\gamma_2^{(12)}}
		&=\mathsf{X}_{123,\spII}
		\mathsf{X}_{1256}\mathsf{X}_{1246}\mathsf{X}_{1245}.
		\label{eq:SM_Sext_Ar3}
	\end{align}
	For each $4\le\mu<\nu\le6$, the two $Z$-stabilizers on
	$\gamma_5^{(123\mu\nu)}$ are
	\begin{align}
		B_{\gamma_5^{(123\mu\nu)},\spI}
		&=\mathsf{Z}_{123,\spI}
		\mathsf{Z}_{23\mu\nu}\mathsf{Z}_{13\mu\nu},
		\label{eq:SM_Sext_Bd1}\\
		B_{\gamma_5^{(123\mu\nu)},\spII}
		&=\mathsf{Z}_{123,\spII}
		\mathsf{Z}_{23\mu\nu}\mathsf{Z}_{12\mu\nu}.
		\label{eq:SM_Sext_Bd2}
	\end{align}
	The remaining three $X$-stabilizers and six $Z$-stabilizers
	follow by the factor-exchange symmetry $\mathcal F$.
	Representative stabilizers are illustrated in
	Fig.~\ref{fig:SM_sextuple_stabilizers}.
	
	The two flanking chain groups $T_0$ and $T_4$ yield one
	$X$-stabilizer identity at each vertex and four
	$Z$-stabilizer identities at each $6$-cell.
	The former involves the $24$ nearest plaquette stabilizers,
	while the latter are indexed by the four pairs of bootstrap
	branches $(\ell_1,\ell_2)\in\{\spI,\spII\}^2$.
	
	\emph{Restricted $(1,2)$ loops.}---
	Consider the membrane
	\begin{equation}
		W^Z(\mD_{12}(\gamma_3^{(123)},\spI))
		=\prod_{\gamma\in\mD_{12}(\gamma_3^{(123)})}
		Z_{\gamma,\spI}.
		\label{eq:SM_sext_WZ}
	\end{equation}
	By Eqs.~\eqref{eq:SM_Sext_Ar1} and~\eqref{eq:SM_Sext_Ar2},
	an $R\times S$ membrane excites $2R+2S$ stabilizers of types
	$A_{\gamma_2^{(23)}}$ and $A_{\gamma_2^{(13)}}$ along its
	boundary, generating a loop freely deformable within the
	$\langle\hat{x}_1,\hat{x}_2\rangle$ plane.
	
	To verify its transverse rigidity, consider a translation
	along $\hat{x}_a$, $a\in\{3,4,5,6\}$.
	Project the first-block $X$-stabilizer occupations by summing
	over all second-block coordinates except $r_a$ if $a$ belongs
	to the second block.
	Each mixed $4$-cell qubit flips four first-block stabilizers
	at the corners of a second-block plaquette, whose contributions
	cancel pairwise under this projection.
	
	The projected $A_{\gamma_2^{(13)}}$ syndrome therefore
	receives contributions only from species-$\spI$
	$\gamma_3^{(123)}$ qubits, through the difference operator
	$\delta_2$.
	Since $\delta_2$ is injective on finite-support configurations
	on the infinite lattice, this syndrome uniquely determines
	the projected species-$\spI$ configuration.
	Translating the loop between two distinct layers thus requires
	filling both $R\times S$ rectangles, giving minimum weight
	$2RS$, compared with the perimeter-scale weight sufficient
	for in-plane motion.
	
	The other two coordinate planes of the first block similarly
	host $(1,2)$ loops generated by
	\begin{equation}
		W^Z(\mD_{13}(\gamma_3^{(123)},\spII)),
		\qquad
		W^Z\bigl(
		\mD_{23}(\gamma_3^{(123)},\spI)
		\cup\mD_{23}(\gamma_3^{(123)},\spII)
		\bigr).
	\end{equation}
	The corresponding three loop families in the second block
	follow by $\mathcal F$.
	
	\emph{Ground-state degeneracy.}---
	The K\"unneth formula gives
	\begin{equation}
		H_2(T)\cong
		\bigoplus_{i=0}^2
		H_i(\cC^{\mathrm{XC}}_{(123)})
		\otimes
		H_{2-i}(\cC^{\mathrm{XC}}_{(456)}).
	\end{equation}
	Writing $\Sigma_1=L_1+L_2+L_3$ and
	$\Sigma_2=L_4+L_5+L_6$, Lemma~\ref{lem:SM_xcube_hom} yields
	\begin{equation}
		k=(\Sigma_1-2)(\Sigma_2-1)
		+(2\Sigma_1-3)(2\Sigma_2-3)
		+(\Sigma_1-1)(\Sigma_2-2).
		\label{eq:SM_sext_k}
	\end{equation}
	On an isotropic six-torus, the sextuple code therefore
	encodes
	\begin{equation}
		k=54L^2-54L+13
	\end{equation}
	logical qubits in $n=13L^6$ physical qubits.
	
	\emph{Logical operators and energy barrier.}---
	A pair of anticommuting logical membranes is
	\begin{equation}
		\overline Z
		=\prod_{\gamma\in\mD_{12}(\gamma_3^{(123)})}
		Z_{\gamma,\spI},
		\qquad
		\overline X
		=\prod_{\gamma\in\mD_{45}(\gamma_3^{(123)})}
		X_{\gamma,\spI},
		\label{eq:SM_sext_logicals}
	\end{equation}
	where both membranes span entire noncontractible planes
	chosen to overlap on exactly one qubit.
	The $Z$ membrane has no boundary, while every
	$Z$-stabilizer overlaps the $X$ membrane on an even number
	of qubits.
	Both operators therefore have zero syndrome, and their
	anticommutation establishes their nontriviality.
	
	Growing the $Z$ membrane row by row produces at most $2L+2$
	violated $X$-stabilizers.
	For the $X$ membrane, stabilizers involving $(4,6)$ and
	$(5,6)$ plaquettes of the second block detect doubled
	boundary lines, while those involving $(4,5)$ plaquettes
	detect at most four corners of a partially completed row.
	The number of violated $Z$-stabilizers is thus at most
	$2(2L+2)+4=4L+8$.
	Consequently,
	\begin{equation}
		\Delta_Z\le4J_X(L+1),\qquad
		\Delta_X\le8J_Z(L+2).
		\label{eq:SM_sext_upper_bounds}
	\end{equation}
	Together with the lower bounds of
	Sec.~\ref{sec:sm_s2_barrier}, this gives
	$\Delta_X,\Delta_Z=\Theta(L)$.
	
	Thus the sextuple code achieves a quadratic growth of the
	number of logical qubits while retaining the linear logical
	energy barrier of the quintuple code.
	The thermal stability of both models follows from the common
	geometric properties established in the following sections.
	
	\section{Thermal Stability from Local Properties of Excitation Clusters}
	\label{sec:sm_stability}
	
	We establish a thermal-stability criterion for geometrically local CSS
	stabilizer codes that is independent of the BHP construction.
	Based on the geometric conditions inspired by Ref.~\cite{SM_Bombin2013}, we follow the proof technique in Ref.~\cite{SM_Alicki2010,SM_BravyiHaah2013}, but extends the scope to the thermal stability of the entire
	encoded logical space.
	The two geometric properties required by the criterion are verified for a class of BHP codes in
	Sec.~\ref{sec:sm_box_proof}.
	
	\subsection{Excitation clusters and the thermal-stability criterion}
	\label{sec:sm_s2_setup}
	
	\emph{Hamiltonian and excitation configurations.}---We consider a
	family of geometrically local CSS stabilizer codes defined on a
	$D$-dimensional torus $\mathbb{T}^D$ of linear size $L$ (with fixed
	spatial dimension $D$), with $n$ physical qubits, $\Nchk$ stabilizer
	checks, and stabilizer group $\cS := \langle S_a \rangle$, governed by
	the commuting Hamiltonian
	\begin{equation}
		H = -\sum_a J_a S_a,
		\label{eq:SM_css_ham}
	\end{equation}
	where the check couplings are uniformly bounded above and
	away from zero, so that each check violation carries an energy
	penalty
	$0<\varepsilon_-\leq 2J_a\leq\varepsilon_+<\infty$,
	with $\varepsilon_\pm$ independent of $L$.
	We assume uniform geometric locality: there are $O(1)$ qubits and
	checks per unit cell, every check and every qubit has bounded spatial
	range, and the checks obey bounded-range local redundancy relations
	(identities of the form $\prod_{a\in r} S_a = I$ among nearby checks of
	the same Pauli type) with each check participating in $O(1)$ relations.
	We measure spatial distance on $\mathbb{T}^D$ in the $\ell_\infty$
	metric on unit-cell coordinates, so a \emph{box of linear extent $R$}
	is a shifted hypercube $\mathbf{a} + [0,R]^D$ ($\mathbf{a}\in\Z^D$).
	
	We represent an excitation configuration (syndrome) by the set $s$ of
	violated checks, with excitation energy above the ground space
	\begin{equation}
		E(s) = \sum_{a \in s} 2J_a \ge \varepsilon_- |s|,
		\label{eq:SM_syndrome_energy}
	\end{equation}
	and write $\syn(P)$ for the syndrome created by a Pauli operator $P$
	(so syndrome addition is symmetric difference).
	It is essential to distinguish between two notions of validity for a
	check set $s$: we call $s$ \emph{locally closed} if it has even overlap
	with every local redundancy relation, and \emph{physically realizable}
	if $s = \syn(P)$ for some Pauli operator $P$ on the torus.
	Every physically realizable syndrome is locally closed, whereas a
	locally closed configuration wrapping globally around $\mathbb{T}^D$
	need not be physically realizable on its own.
	
	\emph{Excitation clusters and the relation graph.}---To organize
	excitations into connected clusters, consider first the 5D quintuple
	code: two excited $X$-stabilizers on links sharing a vertex participate in
	the same local vertex redundancy, so the violated checks along the
	boundary of a $W^Z(\mD_{45})$ membrane form a single connected loop,
	and the same rule groups branched or creased excitations into connected
	complexes.
	In general, we define the \emph{relation graph} on the checks of each
	Pauli sector by connecting two checks whenever they appear in a common
	local redundancy relation.
	By geometric locality, this graph has bounded maximum degree
	$d_{\mathrm{rel}} = O(1)$ and bounded edge length $O(1)$; consequently,
	any connected cluster $C$ of $|C|$ checks fits inside a box of linear
	extent $O(|C|)$.
	Because distinct connected components of a syndrome share no
	local redundancy relation, \emph{every connected cluster of a locally
		closed configuration is individually locally closed}.

	\begin{definition}[Box correctability and local logical triviality]
		\label{def:SM_box}
		A geometrically local CSS code on $\mathbb{T}^D$ of linear size $L$
		satisfies \emph{box correctability} and \emph{local logical
			triviality} if there exist $L$-independent constants
		$\alpha, c_{\mathrm{fill}}, c_{\mathrm{box}} > 0$ such that in both
		$X$- and $Z$-stabilizer sectors (for all sufficiently large $L$):
		\begin{enumerate}
			\item[\textup{(i)}] \emph{Box correctability:} Every locally
			closed connected cluster $C$ of $m < \alpha L$ violated checks
			is the exact syndrome of a Pauli operator $R_C$ supported in a
			box containing $C$ of linear extent at most
			$c_{\mathrm{fill}} m$.
			\item[\textup{(ii)}] \emph{Local logical triviality:} Every
			zero-syndrome Pauli operator supported in a box of linear
			extent $< c_{\mathrm{box}} L$ is a stabilizer (up to an overall
			Pauli phase).
		\end{enumerate}
	\end{definition}
	
	Note that box correctability bounds the \emph{linear spatial extent} of
	the correction $R_C$, not its Pauli weight: a contractible loop of
	perimeter $m$, for instance, may require a membrane correction of
	weight $O(m^2)$ whose spatial support still lies inside a box of linear
	extent $O(m)$.
	
	\emph{Safe configurations and canonical recovery.}---Fix a sufficiently
	small $L$-independent cutoff constant $\eta \in (0,\alpha)$ (chosen
	explicitly in Proposition~\ref{prop:SM_dec_inv} below), and define the
	set $G$ of \emph{safe configurations} as all physically realizable
	syndromes whose relation-graph connected components each contain fewer
	than $\eta L$ violated checks.
	For every locally closed connected cluster $C$ of size $|C| < \eta L$,
	choose once and for all a deterministic Pauli representative $R_C$
	satisfying Definition~\ref{def:SM_box}\textup{(i)} that depends
	\emph{solely on $C$} (and not on the presence or locations of any other
	clusters).
	For each $s \in G$, define the canonical recovery operator
	$R_s := \prod_C R_C$ as the product over all connected components $C$
	of $s$ (with $R_0 = I$ and any fixed factor ordering); for realizable
	$s \notin G$, fix any Pauli representative $R_s$ with $\syn(R_s) = s$.
	The support boxes of different $R_C$ are allowed to
	overlap arbitrarily: because syndrome addition is modulo~$2$ and Pauli
	operators commute up to global phases, $\syn(R_s) = s$ holds without
	assuming that the small clusters or their correction regions are
	spatially separated.
	
	\emph{Thermal initialization, readout, and main theorem.}---Let
	$V: \cH_{\mathrm{log}} \to \cH_{\mathrm{phys}}$ be the encoding
	isometry into the $2^{k(L)}$-dimensional ground space ($\Pi_0 = VV^\dagger$),
	and let $\Pi_s := R_s \Pi_0 R_s^\dagger$ be the orthogonal projector
	onto the syndrome-$s$ sector ($\sum_s \Pi_s = I$).
	At inverse temperature $\beta$, the equilibrium Gibbs distribution over
	physically realizable syndromes is
	$\mu_\beta(s) := Z_\beta^{-1} e^{-\beta E(s)}$, with partition function
	$Z_\beta := \sum_s e^{-\beta E(s)}$.
	To prepare a thermally initialized memory state encoding an arbitrary
	logical density matrix $\rho$ (possibly entangled with an external
	reference $\cH_R$), we sample a syndrome $s$ from $\mu_\beta$ and apply
	$R_s$ to the ground-space codeword $V\rho V^\dagger$.
	This produces a state whose \emph{syndrome marginal} is already in
	thermal equilibrium $\mu_\beta$ while preserving the full logical state
	$\rho$ (reducing to the physical Gibbs state $e^{-\beta H}/\Tr e^{-\beta H}$
	only when $\rho$ is maximally mixed).
	The system then evolves passively for time $t$ under the
	Schr\"odinger-picture Davies semigroup $e^{t\cL_*}$ without active
	correction, and is read out once at time $t$ by measuring the syndrome
	and applying $R_s^\dagger$.
	Mathematically, the thermal initialization channel $\cE_\beta$ and
	final recovery channel $\cR$ read
	\begin{equation}
		\cE_\beta(\rho) = \sum_s \mu_\beta(s)\, R_s V\rho V^\dagger R_s^\dagger,
		\qquad
		\cR(\varrho) = \sum_s V^\dagger R_s^\dagger \Pi_s \varrho \Pi_s R_s V,
		\label{eq:SM_init_rec}
	\end{equation}
	which satisfy $\cR \circ \cE_\beta = \id_{\mathrm{log}}$.
	We quantify full-logical-space memory error via the diamond norm: for a
	difference of quantum channels $\mathcal{D}$,
	$\|\mathcal{D}\|_\diamond := \sup_\rho \|(\mathcal{D}\otimes\id_R)(\rho)\|_1$,
	where $\|X\|_1 := \Tr\sqrt{X^\dagger X}$ and the supremum runs over all
	joint states $\rho$ on $\cH_{\mathrm{log}}\otimes\cH_R$.
	
	\begin{theorem}[Thermal stability of local CSS codes]
		\label{thm:main_stability}
		Let $\cC$ be a geometrically local CSS stabilizer code on
		$\mathbb{T}^D$ satisfying box correctability and local logical
		triviality (Definition~\ref{def:SM_box}), with $k(L)$ logical
		qubits, coupled to weak-coupling Davies thermal baths at inverse
		temperature $\beta$ via independent single-qubit Pauli interactions
		with bounded total jump rate $\nu$ per qubit.
		Then the code distance $d$ and both single-qubit-path logical
		energy barriers $\Delta_X, \Delta_Z$ grow at least linearly with
		$L$ ($d, \Delta_X, \Delta_Z = \Omega(L)$).
		Moreover, there exists an $L$-independent inverse temperature
		$\beta_{\mathrm P} > 0$ such that for every $\beta > \beta_{\mathrm P}$
		there is an $L$-independent decay rate $a(\beta) > 0$ for which,
		for all sufficiently large $L$ and all $t \ge 0$,
		\begin{equation}
			\bigl\|\cR \circ e^{t\cL_*} \circ \cE_\beta - \id_{\mathrm{log}}\bigr\|_\diamond
			\le \poly(L)\,(1 + t)\,e^{-a(\beta)L},
			\label{eq:SM_main_thm_bound}
		\end{equation}
		establishing a simultaneous memory lifetime
		$\tau \ge e^{a(\beta)L}/\poly(L)$ for the entire thermally
		initialized logical space.
	\end{theorem}
	
	The sharper intermediate channel bound in Eq.~\eqref{eq:main_diamond} of
	the main text is derived directly in Sec.~\ref{sec:sm_s2_davies} and
	combined with the Peierls bound of Sec.~\ref{sec:sm_s2_peierls} to
	yield Eq.~\eqref{eq:SM_main_thm_bound}.
	Throughout the remainder of this section, stabilizer membership for
	Pauli operators is understood up to an overall phase in
	$\{\pm 1, \pm i\}$.
	
	\subsection{Local fluctuations and the logical energy barrier}
	\label{sec:sm_s2_barrier}
	
	The geometric core of our proof is that a single local Pauli flip
	cannot alter the decoded logical state as long as all excitation
	clusters remain small before and after the flip.
	
	\begin{proposition}[Local decoder invariance]
		\label{prop:SM_dec_inv}
		Choose $\eta \in (0,\alpha)$ small enough that
		$2 c_{\mathrm{fill}} \eta < c_{\mathrm{box}}$.
		Then for all sufficiently large $L$, whenever $s \in G$ and $P$ is
		a single-qubit Pauli operator such that $s' = s + \syn(P) \in G$,
		\begin{equation}
			R_{s'}^\dagger P R_s \in \cS.
			\label{eq:SM_dec_inv}
		\end{equation}
	\end{proposition}
	\begin{proof}
		Because the code is geometrically local, the single-qubit flip $P$
		modifies only the $O(1)$ checks within a fixed interaction radius
		of $\supp(P)$.
		Any excitation cluster $C$ of $s$ that neither contains one of
		these modified checks nor is adjacent to one in the relation graph
		cannot be altered, split, or merged by $P$, and therefore persists
		unchanged as a connected cluster of $s' = s + \syn(P)$ (and
		conversely for clusters of $s'$).
		Since the local correction $R_C$ depends solely on $C$, the
		corrections for all unchanged clusters cancel pairwise in
		$R_{s'}^\dagger P R_s$ up to an overall Pauli phase (even when
		their support boxes overlap).
		
		Every remaining factor in $R_{s'}^\dagger P R_s$ is either $P$
		itself or the correction $R_C$ of an affected cluster $C$ (in $s$
		or in $s'$) that intersects a fixed $O(1)$ neighborhood of
		$\supp(P)$.
		Because $s, s' \in G$, each such cluster has size $< \eta L$, so by
		Definition~\ref{def:SM_box}\textup{(i)} its correction $R_C$ is
		supported in a box containing $C$ of linear extent at most
		$c_{\mathrm{fill}} \eta L$.
		Hence every remaining factor lies within $\ell_\infty$ distance
		$c_{\mathrm{fill}} \eta L + O(1)$ of $\supp(P)$, confining the
		entire operator $R_{s'}^\dagger P R_s$ to a single box centered at
		$\supp(P)$ of linear extent at most
		$2 c_{\mathrm{fill}} \eta L + O(1)$.
		Since $2 c_{\mathrm{fill}} \eta < c_{\mathrm{box}}$, this box has
		linear extent $< c_{\mathrm{box}} L$ for all sufficiently large
		$L$.
		Finally,
		$\syn(R_{s'}^\dagger P R_s) = s' + \syn(P) + s = 0$, so local
		logical triviality (Definition~\ref{def:SM_box}\textup{(ii)})
		forces $R_{s'}^\dagger P R_s \in \cS$.
	\end{proof}
	
	It is instructive to contrast this mechanism with the 2D toric code,
	where a pair of point excitations can be created and one charge wound
	around the torus to enact a nontrivial logical operator while the
	instantaneous excitation energy stays $O(1)$.
	Although the 2D toric code satisfies local logical triviality, it
	violates box correctability: once the two point charges separate beyond
	a single local neighborhood, each isolated charge forms a small cluster
	that cannot be removed locally on its own, so no cluster-local recovery
	$R_s = \prod_C R_C$ exists.
	In contrast, box correctability excludes isolated clusters carrying
	charges that cannot be neutralized locally.
	Together with local logical triviality, it prevents the motion of small
	clusters from accumulating into a logical error.
	
	\emph{Lower bounds on the logical energy barrier and code distance.}---Consider any sequence of single-qubit Pauli operators
	$P_1,\ldots,P_M$ starting from an arbitrary safe syndrome
	$s_0\in G$ and generating a trajectory of syndromes
	$s_i=s_{i-1}+\operatorname{syn}(P_i)$ that remains
	entirely inside $G$ ($s_0,\ldots,s_M\in G$).
	Inserting $R_{s_i}R_{s_i}^\dagger=I$ at each intermediate
	step telescopes the decoded net operator into a product
	of single-step invariants,
	\begin{equation}
		R_{s_M}^\dagger P_M\cdots P_1 R_{s_0}
		=
		\big(R_{s_M}^\dagger P_M R_{s_{M-1}}\big)
		\cdots
		\big(R_{s_1}^\dagger P_1 R_{s_0}\big)
		\in\mathcal S,
		\label{eq:SM_telescope}
	\end{equation}
	by repeated application of Proposition~\ref{sec:sm_box_proof}.
	Thus, any trajectory remaining inside $G$ preserves the
	decoded logical state, irrespective of its initial syndrome.
	
	In particular, consider a path starting from the ground
	space ($s_0=0$) and implementing a nontrivial logical
	operator $\overline P=P_M\cdots P_1$.
	Since $s_M=s_0=0$ and $R_{s_0}=R_{s_M}=I$,
	Eq.~\eqref{eq:SM_telescope} would imply $\overline P\in\mathcal S$
	if the entire trajectory remained inside $G$, a
	contradiction.
	Therefore, every single-qubit path implementing a nontrivial logical
	operator must visit at least one configuration outside $G$, i.e., must
	contain a connected cluster of at least $\eta L$ violated checks.
	By Eq.~\eqref{eq:SM_syndrome_energy}, this establishes an energy-barrier
	lower bound
	$\Delta_X, \Delta_Z \ge \varepsilon_- \eta L = \Omega(L)$
	(matched up to constants by the membrane-growth upper bounds
	for the quintuple and sextuple codes in
	Eqs.~\eqref{eq:SM_5d_barrier_upper}
	and~\eqref{eq:SM_sext_upper_bounds}, respectively).
	
	An at-least-linear lower bound on the code distance follows as a
	corollary.
	Any nontrivial logical Pauli operator $\bar{P}$ of weight $w$ can be
	assembled by applying its $w$ single-qubit Pauli factors one by one.
	Because each qubit participates in $O(1)$ checks, every intermediate
	operator along this path violates at most $O(w)$ checks in total, so
	every connected cluster along the path has size $O(w)$.
	Since at least one cluster must contain $\eta L$ or more violated
	checks, the logical operator must have weight $w = \Omega(L)$, yielding
	$d = \min\{d_X, d_Z\} = \Omega(L)$.
	
	\subsection{Exponential suppression of macroscopic excitation clusters}
	\label{sec:sm_s2_peierls}
	
	We next show that at sufficiently low temperatures, configurations
	outside $G$ carry exponentially small Gibbs weight.
	In a standard Peierls argument, one would erase a single macroscopic
	cluster and compare Boltzmann weights before and after erasure.
	Here, however, a macroscopic cluster wrapping around $\mathbb{T}^D$
	need not be physically realizable in isolation, so erasing just one
	large cluster could produce an unphysical configuration absent from the
	syndrome partition function $Z_\beta$.
	
	Box correctability resolves this obstacle: rather than erasing one
	large cluster, we erase \emph{all} clusters of size $\ge \eta L$
	simultaneously.
	Because the original syndrome $s \in G^c$ is locally closed, every
	remaining cluster of size $< \eta L$ is individually locally closed and
	therefore preparable by a local Pauli operator via
	Definition~\ref{def:SM_box}\textup{(i)}.
	Their union $s_<$ is therefore a physically realizable syndrome in $G$,
	allowing us to compare the Boltzmann weight of $s$ with that of its
	small-cluster background $s_<$, summed over
	$Z_G := \sum_{s \in G} e^{-\beta E(s)}$.
	
	To bound the configurational entropy of large clusters, recall a
	standard counting fact for any graph of maximum degree
	$d_{\mathrm{rel}}$: the number of connected vertex subsets of size $m$
	containing a specified vertex is at most $\Lambda^m$, where
	$\Lambda = e\max\{1, d_{\mathrm{rel}}\}$~\cite{SM_Bombin2013}.
	
	\begin{lemma}[Peierls bound on macroscopic clusters]
		\label{lem:SM_peierls}
		Let $\Lambda > 1$ be a cluster-counting constant (e.g.,
		$\Lambda = e\max\{1, d_{\mathrm{rel}}\}$) such that at most
		$\Lambda^m$ connected check sets of size $m$ contain any given
		check.
		Then for every inverse temperature $\beta > 0$,
		\begin{equation}
			\mu_\beta(G^c)
			\le \Nchk \sum_{m = \lceil \eta L \rceil}^{\Nchk}
			\bigl(\Lambda e^{-\beta\varepsilon_-}\bigr)^m.
			\label{eq:SM_peierls_sum}
		\end{equation}
		In particular, whenever
		$\beta > \beta_{\mathrm P} := \varepsilon_-^{-1}\log\Lambda$, we
		have $\mu_\beta(G^c) \le \poly(L)\,e^{-a(\beta)L}$ with
		$a(\beta) := \eta(\beta\varepsilon_- - \log\Lambda) > 0$.
	\end{lemma}
	\begin{proof}
		Let $\cK_{\ge}$ denote the set of all connected check clusters on the
		relation graph of size $\ge \eta L$.
		Every physically realizable syndrome $s$ decomposes uniquely into its
		small-cluster background $s_< \in G$ (physically realizable by box
		correctability, as shown above) and a disjoint subset
		$\mathcal{M}(s) \subseteq \cK_{\ge}$ of large clusters (empty if
		$s \in G$), with additive energy
		$E(s) \ge E(s_<) + \varepsilon_- \sum_{C \in \mathcal{M}(s)} |C|$.
		Because $s \mapsto (s_<, \mathcal{M}(s))$ is injective and every
		Boltzmann weight is positive, summing $e^{-\beta E(s)}$ over all
		realizable syndromes $s$ and enlarging the sum to all pairs
		$(s_<, \mathcal{M}) \in G \times 2^{\cK_{\ge}}$ (relaxing
		disjointness and global-compatibility constraints) factorizes the
		partition-function bound:
		\begin{align}
			Z_\beta
			&\le \sum_{s_< \in G} e^{-\beta E(s_<)}
			\sum_{\mathcal{M} \subseteq \cK_{\ge}}
			\prod_{C \in \mathcal{M}} e^{-\beta\varepsilon_-|C|}
			= Z_G \prod_{C \in \cK_{\ge}}
			\bigl(1 + e^{-\beta\varepsilon_-|C|}\bigr) \le Z_G \exp\!\left(\sum_{C \in \cK_{\ge}}
			e^{-\beta\varepsilon_-|C|}\right),
			\label{eq:SM_Z_ratio}
		\end{align}
		where the equality expands the product over subsets
		$\mathcal{M} \subseteq \cK_{\ge}$ and the second inequality uses
		$1 + x \le e^x$.
		Grouping $C \in \cK_{\ge}$ by size $m = |C| \in [\lceil\eta L\rceil, \Nchk]$,
		since each size-$m$ cluster contains at least one of the $\Nchk$ checks
		and at most $\Lambda^m$ such clusters contain a given check, we have
		$X := \sum_{C\in\cK_{\ge}} e^{-\beta\varepsilon_-|C|} \le \Nchk \sum_{m=\lceil\eta L\rceil}^{\Nchk} (\Lambda e^{-\beta\varepsilon_-})^m$.
		From Eq.~\eqref{eq:SM_Z_ratio}, $\mu_\beta(G) = Z_G/Z_\beta \ge e^{-X}$;
		applying $1 - e^{-X} \le X$ (valid for all $X \ge 0$) gives
		\begin{equation}
			\mu_\beta(G^c) = 1 - \frac{Z_G}{Z_\beta}
			\le 1 - e^{-X} \le X
			\le \Nchk\sum_{m=\lceil\eta L\rceil}^{\Nchk}
			\bigl(\Lambda e^{-\beta\varepsilon_-}\bigr)^m.
		\end{equation}
		For $\beta\varepsilon_- > \log\Lambda$, the ratio
		$q := \Lambda e^{-\beta\varepsilon_-} = e^{-(\beta\varepsilon_- - \log\Lambda)} < 1$,
		so extending the sum to all $m \ge \lceil\eta L\rceil$ yields the
		convergent geometric series
		$\mu_\beta(G^c) \le \frac{\Nchk}{1 - q}\,q^{\eta L} = \poly(L)\,e^{-a(\beta)L}$
		with $a(\beta) = \eta(\beta\varepsilon_- - \log\Lambda) > 0$.
	\end{proof}
	
	\subsection{Thermal dynamics and full-logical-space memory lifetime}
	\label{sec:sm_s2_davies}
	
	To convert the equilibrium bound of Lemma~\ref{lem:SM_peierls} into a
	quantum memory lifetime for the entire $k(L)$-qubit logical space, we must
	establish that thermal evolution neither distinguishes nor dephases
	different logical states inside a fixed syndrome sector, and that the
	probability of ever visiting $G^c$ up to time $t$ grows at most
	linearly with $t$.
	
	\emph{Davies master equation on syndrome blocks.}---Following
	Refs.~\cite{SM_Alicki2010,SM_BravyiHaah2013,SM_Bombin2013}, we couple $H$ weakly to
	local Markovian thermal baths at inverse temperature $\beta$ through
	\emph{independent} single-qubit Pauli interactions
	$H_{\mathrm{int}} = \sum_P P \otimes \phi_P$, where $P$ runs over the
	$3n$ single-qubit Pauli operators $\sigma_j^{(\alpha)}$
	($j=1,\dots,n$, $\alpha \in \{x,y,z\}$) and $\{\phi_P\}$ are
	uncorrelated local bath operators.
	Each channel $P$ has a nonnegative bath spectral density $g_P(\omega)$
	satisfying the KMS detailed-balance condition
	$g_P(-\omega) = e^{-\beta\omega} g_P(\omega)$.
	By geometric locality and the uniform upper bound
	$\varepsilon_+$ on the energy penalty per violated check,
	each single-qubit Pauli flip changes the energy by a bounded
	amount,
	$|E(s)-E(s+\operatorname{syn}(P))|=O(1)$.
	Thus, for local thermal baths whose spectral densities are
	uniformly bounded on this frequency range, the outgoing
	jump rates
	$\gamma_P(s):=g_P\big(E(s)-E(s+\operatorname{syn}(P))\big)$
	satisfy
	$\sum_{\alpha=x,y,z}\gamma_{\sigma_j^{(\alpha)}}(s)
	\leq\nu$
	for every qubit $j$ and syndrome $s$, with $\nu$ independent
	of $L$, $j$, and $s$.
	Consequently, the total outgoing jump rate satisfies
	$\sum_P\gamma_P(s)\leq\nu n$.
	
	In the Born--Markov secular (Davies) limit, the independence of the
	bath couplings ensures that there are no cross-terms between distinct
	Pauli operators $P \neq P'$, and the Schr\"odinger-picture generator
	takes the Lindblad form
	\begin{equation}
		\cL_*(\varrho) = -i[H + H_{\mathrm{LS}}, \varrho]
		+ \sum_{P,\omega} g_P(\omega)
		\Bigl(P(\omega)\varrho P(\omega)^\dagger
		- \tfrac{1}{2}\bigl\{P(\omega)^\dagger P(\omega), \varrho\bigr\}\Bigr),
		\label{eq:SM_davies_lindblad}
	\end{equation}
	where $P(\omega) := \sum_{s,s':\,E(s)-E(s')=\omega} \Pi_{s'} P \Pi_s$
	is the Bohr-frequency jump operator associated with $P$, and
	$H_{\mathrm{LS}} = \sum_{P,\omega} \lambda_P(\omega) P(\omega)^\dagger P(\omega)$
	($\lambda_P(\omega)\in\R$) is the Lamb-shift Hamiltonian.
	Each single-qubit Pauli $P$ maps every syndrome sector
	$\Pi_s$ deterministically into $\Pi_{s+\syn(P)}$ with an energy change
	$E(s) - E(s+\syn(P))$ that depends only on $s$ and $P$, and not on the
	encoded logical state.
	Restricted to $\Pi_s$, the jump operator therefore simplifies to
	\begin{equation}
		P(\omega)\Pi_s =
		\begin{cases}
			P\Pi_s, & \omega = E(s) - E(s+\syn(P)), \\
			0, & \text{otherwise.}
		\end{cases}
		\label{eq:SM_P_omega_block}
	\end{equation}
	Consequently, $P(\omega)^\dagger P(\omega)\Pi_s$ is equal to $\Pi_s$
	for $\omega = E(s) - E(s+\syn(P))$ and vanishes otherwise.
	It follows that $H$, $H_{\mathrm{LS}}$, and the damping operator
	$\sum_{P,\omega} g_P(\omega) P(\omega)^\dagger P(\omega)$ all act as
	scalars on each $2^{k(L)}$-dimensional syndrome subspace $\Pi_s$.
	In particular, for any density matrix $\varrho_s$ supported strictly
	inside $\Pi_s$ ($\varrho_s = \Pi_s \varrho_s \Pi_s$), the commutator
	$[H + H_{\mathrm{LS}}, \varrho_s]$ vanishes identically, and
	Eq.~\eqref{eq:SM_davies_lindblad} reduces exactly to
	\begin{equation}
		\cL_*(\varrho_s) = \sum_P \gamma_P(s)\bigl(P\varrho_s P - \varrho_s\bigr).
		\label{eq:SM_block_master}
	\end{equation}
	
	\emph{Equivalence to a classical random Pauli process.}---Equation~\eqref{eq:SM_block_master}
	shows that on syndrome-block-diagonal states, the Davies master
	equation is precisely the evolution equation of a stochastic single-qubit
	Pauli jump process with input-independent rates.
	Concretely, let $s(t)$ be the continuous-time Markov chain on
	realizable syndromes initialized at $s(0) \sim \mu_\beta$, in which
	each single-qubit Pauli $P$ fires independently at rate $\gamma_P(s)$
	and updates $s \mapsto s + \syn(P)$, and let $W(t)$ be the time-ordered
	product of all Pauli flips applied up to time $t$ (with $W(0) = I$).
	For any logical state $\rho$ (including a joint state on
	$\cH_{\mathrm{log}}\otimes\cH_R$ entangled with an auxiliary reference
	system $\cH_R$), define the physical state averaged over both the
	initial thermal draw $s(0) \sim \mu_\beta$ and all random single-qubit
	Pauli jump trajectories up to time $t$:
	\begin{equation}
		\varrho(t) := \mathbb{E}\Bigl[\bigl(W(t) R_{s(0)} V \otimes I_R\bigr)
		\rho \bigl(V^\dagger R_{s(0)}^\dagger W(t)^\dagger \otimes I_R\bigr)\Bigr].
		\label{eq:SM_random_pauli_state}
	\end{equation}
	Writing $U := W(t) R_{s(0)}$ (modulo phase),
	$\varrho_{s,U} := (U V \otimes I_R)\rho(V^\dagger U^\dagger \otimes I_R)$
	(which lies strictly inside $\Pi_s \otimes I_R$), and letting
	$p_t(s, U)$ be the probability of realizing $(s, U)$ at time $t$, we
	have $\varrho(t) = \sum_{s,U} p_t(s,U)\,\varrho_{s,U}$.
	Differentiating via the classical master (Kolmogorov forward) equation
	$\frac{d}{dt} p_t(s,U) = \sum_P [\gamma_P(s+\syn(P))\,p_t(s+\syn(P),PU) - \gamma_P(s)\,p_t(s,U)]$,
	reindexing the inflow term via $(s',U') = (s+\syn(P),PU)$ (so
	$\varrho_{s,U} = (P\otimes I_R)\varrho_{s',U'}(P\otimes I_R)$), and
	applying Eq.~\eqref{eq:SM_block_master} term by term yields
	$\frac{d}{dt}\varrho(t) = \sum_{s,U} p_t(s,U)\,(\cL_* \otimes \id_R)(\varrho_{s,U}) = (\cL_* \otimes \id_R)(\varrho(t))$,
	with initial condition $\varrho(0) = (\cE_\beta \otimes \id_R)(\rho)$.
	By uniqueness of solutions to linear ordinary differential equations on
	a finite-dimensional space,
	$\varrho(t) = (e^{t\cL_*} \circ \cE_\beta \otimes \id_R)(\rho)$
	identically for all $t \ge 0$.
	
	\emph{Detailed balance and stationarity.}---Summing over all
	single-qubit Pauli flips that connect two distinct syndromes
	$s \neq s'$ gives the total transition rate of the Markov chain
	$s(t)$, $\gamma_{s\to s'} := \sum_{P:\,s+\syn(P)=s'} \gamma_P(s)$.
	Because $P^2 = I$, each flip $P$ taking $s \to s' = s + \syn(P)$ with
	energy release $\omega = E(s) - E(s')$ pairs with the reverse flip
	$s' \to s$ releasing $-\omega$.
	By the KMS condition,
	$\mu_\beta(s')\gamma_P(s') = Z_\beta^{-1} e^{-\beta E(s')} e^{-\beta\omega} g_P(\omega) = \mu_\beta(s)\gamma_P(s)$.
	Summing over $P$ establishes detailed balance
	$\mu_\beta(s)\gamma_{s\to s'} = \mu_\beta(s')\gamma_{s'\to s}$, and
	hence stationarity of $\mu_\beta$ under the syndrome Markov chain.
	
	\emph{Full-logical-space protection and proof of Theorem~\ref{thm:main_stability}.}---Let
	$\Phi_t := \cR \circ e^{t\cL_*} \circ \cE_\beta$ denote the effective
	logical channel at time $t$, and let $p_{\mathrm{safe}}(t)$ be the
	probability that the stationary syndrome trajectory $(s(u))_{0\le u\le t}$
	remains inside $G$ throughout $[0,t]$.
	On every safe trajectory ($s(u) \in G$ for all $u \in [0,t]$),
	applying Eq.~\eqref{eq:SM_telescope} to the sequence of Pauli jumps
	comprising $W(t)$ gives $R_{s(t)}^\dagger W(t) R_{s(0)} \in \cS$.
	Acting on $V\cH_{\mathrm{log}}$, this operator reduces to the identity
	up to a global phase that cancels between ket and bra, so final
	recovery $\cR$ restores the exact input state $\rho$ (including its
	entanglement with $\cH_R$).
	Because the trajectory probabilities are independent of
	$\rho$, splitting the expectation in Eq.~\eqref{eq:SM_random_pauli_state}
	between safe trajectories and trajectories visiting $G^c$ expresses the
	logical channel as a convex mixture
	\begin{equation}
		\Phi_t = p_{\mathrm{safe}}(t)\,\id_{\mathrm{log}}
		+ \bigl(1 - p_{\mathrm{safe}}(t)\bigr)\,\Psi_t,
		\label{eq:SM_channel_mixture}
	\end{equation}
	where $\Psi_t$ is a trace-preserving completely positive map (the
	conditional logical channel given that $G^c$ is visited).
	Because any two quantum channels have diamond distance at most $2$,
	we obtain
	\begin{equation}
		\bigl\|\Phi_t - \id_{\mathrm{log}}\bigr\|_\diamond
		= \bigl(1 - p_{\mathrm{safe}}(t)\bigr)\bigl\|\Psi_t - \id_{\mathrm{log}}\bigr\|_\diamond
		\le 2\bigl(1 - p_{\mathrm{safe}}(t)\bigr).
		\label{eq:SM_diamond_psafe}
	\end{equation}
	
	Finally, a trajectory fails to stay in $G$ during $[0,t]$ either if it
	starts in $G^c$ (probability $\mu_\beta(G^c)$) or if it makes at least
	one transition from $G$ to $G^c$ during $[0,t]$.
	The latter probability cannot exceed the expected number of
	$G \to G^c$ jumps in $[0,t]$.
	By stationarity of $\mu_\beta$, the total probability current from $G$
	to $G^c$ equals the total probability current returning from $G^c$ to
	$G$ (the internal currents within $G$ cancel pairwise).
	Since the outgoing rate from each $s' \in G^c$ back into $G$ satisfies
	$\sum_{s \in G} \gamma_{s' \to s} \le \sum_P \gamma_P(s') \le \nu n$,
	this return current is bounded by $\nu n \mu_\beta(G^c)$:
	\begin{align}
		1 - p_{\mathrm{safe}}(t)
		&\le \mu_\beta(G^c) + t \sum_{s \in G} \mu_\beta(s)
		\sum_{s' \in G^c} \gamma_{s \to s'}
		\nonumber\\
		&= \mu_\beta(G^c) + t \sum_{s' \in G^c} \mu_\beta(s')
		\sum_{s \in G} \gamma_{s' \to s}
		\le (1 + \nu n t)\,\mu_\beta(G^c).
		\label{eq:SM_exit_bound}
	\end{align}
	Combining Eqs.~\eqref{eq:SM_diamond_psafe} and~\eqref{eq:SM_exit_bound}
	yields Eq.~\eqref{eq:main_diamond} of the main text,
	\begin{equation}
		\bigl\|\cR \circ e^{t\cL_*} \circ \cE_\beta - \id_{\mathrm{log}}\bigr\|_\diamond
		\le 2(1 + \nu n t)\,\mu_\beta(G^c).
	\end{equation}
	Substituting the Peierls bound of Lemma~\ref{lem:SM_peierls} (together
	with $n, \Nchk = \poly(L)$) and the distance and barrier bounds of
	Sec.~\ref{sec:sm_s2_barrier} completes the proof of
	Theorem~\ref{thm:main_stability}.
	
	\section{Local Correctability and Logical Triviality of BHP Codes}
	\label{sec:sm_box_proof}
	
	In this section, we verify that every code in the thermally
	stable $(3,2,0)$-BHP class
	$\widetilde{\mathcal C}^{(3,2,0)\text{-BHP}}$
	---built from $y$-graded, boundary-concentrated locally exact
	classical inputs in a strictly interior window---satisfies
	the two geometric properties required by Theorem~S1:
	box correctability and local logical triviality
	(Definition~S1).
	In particular, this class includes every repetition-input
	product $\mathcal B_{r,m}^{(\kappa)}$ of $r\geq 1$ X-cube
	complexes and $m\geq 0$ 1D repetition complexes satisfying
	$2\leq\kappa\leq 2r+m-2$.
	This reduces to answering two physical questions on the infinite
	lattice: why every small locally closed excitation cluster can be
	removed by a local operator, and why every local zero-syndrome Pauli
	operator is a stabilizer.
	We separate the proof into \emph{existence}---established by local
	exactness of the infinite-lattice chain complex
	(Secs.~\ref{sec:sm_s3_local}--\ref{sec:sm_s3_products})---and
	\emph{spatial extent}---controlled via polynomial grading
	(Sec.~\ref{sec:sm_s3_support}).
	
	On the infinite lattice, local exactness at the qubit and check layers is simply the algebraic counterpart of local logical triviality and the existence of finite-support corrections, while polynomial grading supplies the quantitative $O(m)$ support bound needed for box correctability. The key advantage of this reformulation is that, unlike direct geometric verification on the $D$-dimensional torus $\mathbb{T}^D$, both algebraic properties are preserved under $(3,2,0)$-QBP and HP. This reduces the proof for the entire high-dimensional BHP hierarchy to elementary checks on the classical input codes (and in particular to the 1D repetition code $\cC^{\mathrm{1D}}$).
	
	\subsection{Local excitations and the infinite-lattice complex}
	\label{sec:sm_s3_local}
	
	\emph{From the finite torus to the infinite lattice.}---Although
	logical operators of a code on $\mathbb{T}^D$ reflect global torus
	topology, Definition~\ref{def:SM_box} involves only excitation clusters
	and zero-syndrome operators confined to boxes smaller than a fixed
	fraction of $L$.
	When a box is sufficiently small compared with $L$, neither the
	configuration inside it nor the bounded-range checks and redundancy
	relations touching it can wrap around the periodic boundaries of
	$\mathbb{T}^D$.
	Any such configuration therefore lifts faithfully to the infinite
	lattice $\Z^D$ without altering its syndrome or its local closure.
	
	\emph{Polynomial representation and local exactness.}---
	To establish local exactness, we use the polynomial representation
	of translation-invariant stabilizer codes~\cite{SM_Haah2013}.
	Assigning each cell to the integer unit cell at its negative
	corner, we represent a unit translation along $\hat{x}_j$ by
	multiplication by $x_j$. A finite-support configuration on
	$\Z^D$ is then represented by a vector of Laurent polynomials
	over
	\begin{equation}
		R_D:=\F_2[x_1^{\pm1},\dots,x_D^{\pm1}],
	\end{equation}
	with one component for each cell species.
	
	For example, the boundary map $\delta_j$ of a repetition
	complex sends a link to its two endpoints and is therefore
	represented by multiplication by $y_j:=1+x_j$.
	The X-cube differentials in Eq.~\eqref{eq:SM_AB_xc} are
	correspondingly obtained by replacing $\delta_j$ with $y_j$.
	
	For a polynomial $f$ and a polynomial matrix $M$, define
	spatial inversion $\iota$ and the lattice adjoint $\dagger$ by
	\begin{equation}
		f^\iota(x_1,\dots,x_D)
		:=f(x_1^{-1},\dots,x_D^{-1}),
		\qquad
		M^\dagger:=(M^\iota)^{\mathsf T}.
		\label{eq:SM_involution}
	\end{equation}
	For a CSS code with qubits at degree $\kappa$, the syndromes
	of $Z$- and $X$-type Pauli operators are given by
	\begin{equation}
		s_X=\dHP{\kappa}u_\kappa^{(Z)},\qquad
		s_Z=(\dHP{\kappa+1})^\dagger u_\kappa^{(X)}.
	\end{equation}
	Spatial inversion converts the adjoint maps in the second
	equation into ordinary matrix transposes.
	
	For the BHP complexes considered here, the boundary matrices
	have entries in the ordinary polynomial ring
	\begin{equation}
		\Rloc{D}:=\F_2[x_1,\dots,x_D]
		=\F_2[y_1,\dots,y_D],
		\qquad y_j=1+x_j.
		\label{eq:SM_poly_ring}
	\end{equation}
	By translating any finite-support configuration into the
	nonnegative orthant, we can therefore work over $\Rloc{D}$
	rather than $R_D$. For the adjoint complex, we first apply
	spatial inversion and then perform the same translation.
	Working over the ordinary polynomial ring allows us to control
	the spatial extent of local corrections through polynomial
	degrees in Sec.~\ref{sec:sm_s3_support}.
	
	We denote the resulting finite-rank free chain complex by
	\begin{equation}
		\Tloc:
		0\longrightarrow\Tlocq{c_T}
		\xrightarrow{\dHP{c_T}}\cdots
		\xrightarrow{\dHP{1}}\Tlocq{0}
		\longrightarrow0,
	\end{equation}
	and its $\Rloc{D}$-linear dual by
	$(\Tloc)^*:=\mathrm{Hom}_{\Rloc{D}}(\Tloc,\Rloc{D})$,
	whose coboundary maps are the ordinary matrix transposes
	$(\dHP{i+1})^{\mathsf T}$.
	
	In this language, the four local exactness conditions summarized in
	Table~\ref{tab:SM_exactness_dict} guarantee the existence of
	finite-support corrections and stabilizer decompositions in both Pauli
	sectors.
	Exactness solves the \emph{existence} problem on $\Z^D$ (yielding a
	finite-support preimage), whereas box correctability additionally
	requires bounding the \emph{spatial extent} of that preimage in terms
	of the cluster's own bounding box.
	
	\begin{table}[tbp]
		\caption{Local exactness conditions on the finite-support chain complex $\Tloc$ and its dual $(\Tloc)^*$ sufficient for local correctability and local logical triviality on $\Z^D$.}
		\label{tab:SM_exactness_dict}
		\begin{ruledtabular}
			\begin{tabular}{lc}
				Physical property on $\Z^D$ & Local algebraic condition \\
				\colrule
				Locally closed $X$-stabilizer cluster is removable & $H_{\kappa-1}(\Tloc) = 0$ \\
				Zero-syndrome local $Z$ operator is a stabilizer & $H_\kappa(\Tloc) = 0$ \\
				Locally closed $Z$-stabilizer cluster is removable & $H^{\kappa+1}((\Tloc)^*) = 0$ \\
				Zero-syndrome local $X$ operator is a stabilizer & $H^\kappa((\Tloc)^*) = 0$ \\
			\end{tabular}
		\end{ruledtabular}
	\end{table}
	
	\subsection{Local exactness of the elementary factors}
	\label{sec:sm_s3_factors}
	
	We say that a finite-rank free local complex $\cC_{\mathrm{loc}}$ of
	top degree $c \ge 1$ over $\Rloc{D}$ has \emph{boundary-concentrated
		local exactness} if its homology is confined to degree~$0$
	($H_i(\cC_{\mathrm{loc}}) = 0$ for all $i \ge 1$, with
	$H_0(\cC_{\mathrm{loc}}) \neq 0$) and its dual cohomology is confined
	to the top degree $c$ ($H^i(\cC_{\mathrm{loc}}^*) = 0$ for all
	$i \neq c$).
	We first verify this property directly for the two elementary building
	blocks of the repetition-input BHP hierarchy, $\cC^{\mathrm{1D}}_{\mathrm{loc}}$
	and $\cC^{\mathrm{XC}}_{\mathrm{loc}}$, and then note its extension to
	general classical inputs.
	
	\begin{proposition}[Local exactness of the repetition and X-cube factors]
		\label{prop:SM_elem_exact}
		Both the 1D repetition complex $\cC^{\mathrm{1D}}_{\mathrm{loc}}$
		(top degree $c = 1$ over $\Rloc{1}$) and the 3D X-cube fork complex
		$\cC^{\mathrm{XC}}_{\mathrm{loc}}$ (top degree $c = 2$ over
		$\Rloc{3}$) satisfy boundary-concentrated local exactness.
	\end{proposition}
	\begin{proof}
		\emph{1D repetition complex.}---For
		$\cC^{\mathrm{1D}}_{\mathrm{loc}}: 0 \to \Rloc{1} \xrightarrow{y} \Rloc{1} \to 0$,
		multiplication by $y = 1 + x$ on $\F_2[y]$ is injective (no
		nonempty finite string on an infinite chain has empty boundary),
		giving $H_1(\cC^{\mathrm{1D}}_{\mathrm{loc}}) = 0$ and identically
		$H^0((\cC^{\mathrm{1D}}_{\mathrm{loc}})^*) = 0$ in the dual.
		Meanwhile, a single isolated check excitation cannot be created by
		any finite-support operator, so
		$H_0(\cC^{\mathrm{1D}}_{\mathrm{loc}}) = \F_2[y]/(y) \cong \F_2 \neq 0$.
		
		\emph{3D X-cube fork complex.}---Over $\Rloc{3} = \F_2[y_1,y_2,y_3]$,
		the differentials of
		$\cC^{\mathrm{XC}}_{\mathrm{loc}}: 0 \to \Rloc{3}^2 \xrightarrow{\dXC{2}} \Rloc{3}^3 \xrightarrow{\dXC{1}} \Rloc{3} \to 0$
		are
		\begin{equation}
			\dXC{1} = \begin{pmatrix} y_2 y_3 & y_1 y_3 & y_1 y_2 \end{pmatrix},
			\qquad
			\dXC{2} = \begin{pmatrix} y_1 & y_1 \\ y_2 & 0 \\ 0 & y_3 \end{pmatrix}.
			\label{eq:SM_xcube_poly}
		\end{equation}
		Suppose $(a, b, c)^{\mathsf{T}} \in \ker \dXC{1}$, i.e.,
		\begin{equation}
			y_2 y_3 a + y_1 y_3 b + y_1 y_2 c = 0.
			\label{eq:SM_xcube_ker}
		\end{equation}
		Since the last two terms are divisible by $y_1$, unique
		factorization in $\F_2[y_1,y_2,y_3]$ forces $y_1 \mid a$, and
		symmetrically $y_2 \mid b$ and $y_3 \mid c$.
		Writing $a = y_1 w_1$, $b = y_2 w_2$, and $c = y_3 w_3$,
		Eq.~\eqref{eq:SM_xcube_ker} becomes
		$y_1 y_2 y_3(w_1 + w_2 + w_3) = 0$, so $w_1 = w_2 + w_3$ and hence
		$(a,b,c)^{\mathsf{T}} = \dXC{2}(w_2, w_3)^{\mathsf{T}}$.
		Thus $H_1(\cC^{\mathrm{XC}}_{\mathrm{loc}}) = 0$.
		From the bottom two rows of $\dXC{2}$, $\dXC{2}(w_2, w_3)^{\mathsf{T}} = 0$
		forces $w_2 = w_3 = 0$, giving
		$H_2(\cC^{\mathrm{XC}}_{\mathrm{loc}}) = 0$; meanwhile, the
		constant polynomial $1 \notin \im \dXC{1}$, so
		$H_0(\cC^{\mathrm{XC}}_{\mathrm{loc}}) \neq 0$.
		
		In the dual complex $(\cC^{\mathrm{XC}}_{\mathrm{loc}})^*$,
		$(\dXC{1})^{\mathsf{T}}$ is manifestly injective ($H^0 = 0$).
		If $(a, b, c)^{\mathsf{T}} \in \ker (\dXC{2})^{\mathsf{T}}$, then
		$y_1 a + y_2 b = 0$ and $y_1 a + y_3 c = 0$, i.e.,
		$y_1 a = y_2 b = y_3 c$.
		Because $y_1, y_2, y_3$ are pairwise coprime in
		$\F_2[y_1,y_2,y_3]$, this common polynomial is divisible by
		$y_1 y_2 y_3$: writing $y_1 a = y_2 b = y_3 c = y_1 y_2 y_3 \xi$
		gives $(a,b,c)^{\mathsf{T}} = (\dXC{1})^{\mathsf{T}}\xi$, proving
		$H^1((\cC^{\mathrm{XC}}_{\mathrm{loc}})^*) = 0$.
	\end{proof}
	
	\emph{Extension to general locally exact classical inputs.}---The same
	conclusion holds for the $(3,2,0)$-QBP complex $\cC^{(3,2,0)}_{\mathrm{loc}}$
	built from any three finite-rank free classical complexes
	$\cC^{(j)}_{\mathrm{loc}}: 0 \to C_1^{(j)} \xrightarrow{\delta_j} C_0^{(j)} \to 0$
	over independent polynomial rings $\Rloc{D_j}$ that satisfy
	boundary-concentrated local exactness ($H_1 = 0$, $H^0 = 0$,
	$H_0 \neq 0$).
	Viewing each check space as an $\F_2$-vector space and choosing a
	direct-sum complement $C_0^{(j)} = I_j \oplus Q_j$ to the locally
	realizable subspace $I_j := \im(\delta_j)$, the three single-$Q$
	summands ($Q_1 \otimes I_2 \otimes I_3$, etc.) inside
	$C_0 = \bigotimes_{j=1}^3 (I_j \oplus Q_j)$ are pairwise disjoint.
	Hence any $u = (u^{(1)}, u^{(2)}, u^{(3)}) \in \ker\partial_1$ must
	have vanishing $Q_j$-components, so $u^{(j)} = \delta_j w_j$ for
	unique $w_j \in \bigotimes_a C_1^{(a)}$; substituting into
	$\partial_1 u = 0$ gives $\delta_1\delta_2\delta_3(w_1+w_2+w_3) = 0$,
	whence $w_1 = w_2 + w_3$ and $u = \partial_2(w_2, w_3)$ ($H_1 = 0$),
	while injectivity of $\delta_2,\delta_3$ gives $H_2 = 0$ and
	$Q_1\otimes Q_2\otimes Q_3$ survives in $H_0 \neq 0$.
	Dually, injectivity of $\delta_j^{\mathsf{T}}$ makes
	$\partial_1^{\mathsf{T}}$ injective ($H^0 = 0$), and any
	$u \in \ker\partial_2^{\mathsf{T}}$ obeys
	$\delta_1^{\mathsf{T}} u^{(1)} = \delta_2^{\mathsf{T}} u^{(2)} = \delta_3^{\mathsf{T}} u^{(3)}$,
	which lies in the triple intersection
	$\bigcap_{j=1}^3 \im(\delta_j^{\mathsf{T}}) = \im(\delta_1^{\mathsf{T}}\otimes\delta_2^{\mathsf{T}}\otimes\delta_3^{\mathsf{T}})$
	(tensor products over $\F_2$), giving $u = \partial_1^{\mathsf{T}}\xi$
	and $H^1 = 0$.
	
	\subsection{Local exactness of BHP products}
	\label{sec:sm_s3_products}
	
	Let $\Tloc = \bigotimes_{\alpha=1}^{N_f} \cC^{(\alpha)}_{\mathrm{loc}}$
	be a homological product of $N_f$ elementary factors
	(e.g., $r$ copies of $\cC^{\mathrm{XC}}_{\mathrm{loc}}$ and $m$ copies
	of $\cC^{\mathrm{1D}}_{\mathrm{loc}}$) defined over independent
	coordinate rings $\Rloc{D_\alpha}$, with total dimension
	$D = \sum_\alpha D_\alpha$ and top degree $c_T = \sum_\alpha c_\alpha$.
	Because $\Rloc{D} \cong \bigotimes_\alpha \Rloc{D_\alpha}$ and each
	factor is finite-rank free, the dual complex factorizes as
	$(\Tloc)^* \cong \bigotimes_\alpha (\cC^{(\alpha)}_{\mathrm{loc}})^*$.
	Since all tensor products are taken over the field $\F_2$, the
	K\"unneth formula gives
	\begin{equation}
		H_i(\Tloc) \cong \bigoplus_{\sum_\alpha i_\alpha = i}
		\bigotimes_\alpha H_{i_\alpha}(\cC^{(\alpha)}_{\mathrm{loc}}),
		\qquad
		H^i((\Tloc)^*) \cong \bigoplus_{\sum_\alpha i_\alpha = i}
		\bigotimes_\alpha H^{i_\alpha}((\cC^{(\alpha)}_{\mathrm{loc}})^*).
		\label{eq:SM_kunneth_loc}
	\end{equation}
	If every factor has boundary-concentrated local exactness, then for any
	$i \ge 1$ every summand in $H_i(\Tloc)$ has at least one factor with
	$i_\alpha \ge 1$ and vanishes, while for any $i < c_T$ every summand in
	$H^i((\Tloc)^*)$ has at least one factor with $i_\alpha < c_\alpha$ and
	vanishes (with $H_0(\Tloc) \cong \bigotimes_\alpha H_0(\cC^{(\alpha)}_{\mathrm{loc}}) \neq 0$).
	Thus homological products preserve boundary-concentrated local
	exactness: nontrivial local homology remains strictly confined to
	degree~$0$, and nontrivial dual cohomology remains strictly confined to
	degree~$c_T$.
	
	\emph{Why a strictly interior window is required.}---Extracting a CSS
	code at degree $\kappa$ places physical qubits, checks, and local
	redundancy relations along the chain complex as
	\begin{equation}
		\cdots \longrightarrow
		\underbrace{\Tlocq{\kappa+2}}_{\text{$Z$-redundancies}}
		\longrightarrow
		\underbrace{\Tlocq{\kappa+1}}_{\text{$Z$-stabilizers}}
		\longrightarrow
		\underbrace{\Tlocq{\kappa}}_{\text{qubits}}
		\longrightarrow
		\underbrace{\Tlocq{\kappa-1}}_{\text{$X$-stabilizers}}
		\longrightarrow
		\underbrace{\Tlocq{\kappa-2}}_{\text{$X$-redundancies}}
		\longrightarrow \cdots,
		\label{eq:SM_window_diagram}
	\end{equation}
	where the boundary maps run from left to right,
	encoding $Z$-stabilizer redundancies and the syndromes
	of $Z$-type errors, while the dual coboundary maps run
	from right to left, encoding $X$-stabilizer redundancies
	and the syndromes of $X$-type errors.
	Whenever $c_T \ge 4$ and $\kappa$ lies in the \emph{strictly interior
		window} $2 \le \kappa \le c_T - 2$, both $\kappa - 1$ and $\kappa$
	are strictly above $0$, and both $\kappa$ and $\kappa + 1$ are strictly
	below $c_T$.
	All four exactness conditions in Table~\ref{tab:SM_exactness_dict}
	therefore hold simultaneously.
	We emphasize that local redundancy relations alone do not guarantee
	box correctability: redundancies enforce local closure on realizable
	syndromes, whereas local exactness ($H_{\kappa-1} = H^{\kappa+1} = 0$)
	is the stronger property ensuring that every locally closed small
	cluster is indeed removable.
	
	\subsection{Spatial extent of local corrections and the BHP hierarchy}
	\label{sec:sm_s3_support}
	
	\emph{Local logical triviality requires no support bound.}---Let
	$\pi: \Z^D \to \mathbb{T}^D$ be the quotient map modulo~$L$.
	Because the torus complex $T$ is obtained by reducing coordinates
	modulo~$L$, $\pi$ is a chain map commuting with all differentials:
	$\partial^{\mathrm{HP}}_{\mathbb{T}^D} \circ \pi = \pi \circ \partial^{\mathrm{HP}}_{\Z^D}$
	(and likewise for the adjoint maps).
	Any zero-syndrome Pauli operator $u_\kappa$ on $\mathbb{T}^D$ confined
	to a box small enough that neither $u_\kappa$ nor the checks touching
	it wrap around $\mathbb{T}^D$ lifts faithfully to a zero-syndrome
	operator $\tilde{u}_\kappa$ on $\Z^D$.
	By $H_\kappa(\Tloc) = 0$ (or $H^\kappa((\Tloc)^*) = 0$),
	$\tilde{u}_\kappa$ admits a finite-support stabilizer preimage
	$\tilde{v}$ on $\Z^D$; applying $\pi$ yields
	$\partial^{\mathrm{HP}}_{\kappa+1,\mathbb{T}^D}(\pi(\tilde{v})) = u_\kappa$
	for the $Z$ sector (and analogously with the lattice adjoint map for
	the $X$ sector), proving that $u_\kappa$ is a stabilizer on
	$\mathbb{T}^D$ regardless of how far $\tilde{v}$ extends on $\Z^D$.
	Quantitative support control is therefore needed \emph{only} for box
	correctability of excitation clusters.
	
	\emph{Coordinate-wise multigrading for the repetition-input BHP
		hierarchy.}---In $\BHPcomplex{r}{m} = (\cC^{\mathrm{XC}})^{\otimes r} \otimes (\cC^{\mathrm{1D}})^{\otimes m}$,
	every cell species is labeled by a binary occupancy vector
	$\boldsymbol{\epsilon} = (\epsilon_1, \dots, \epsilon_D) \in \{0,1\}^D$
	specifying which coordinate axes the cell spans.
	Inspecting the elementary boundary maps---$\delta_j = y_j$ in
	$\cC^{\mathrm{1D}}$ and Eq.~\eqref{eq:SM_xcube_poly} in
	$\cC^{\mathrm{XC}}$---shows that every term multiplies by $y_j$ if and
	only if it lowers $\epsilon_j$ from $1$ to $0$.
	Consequently, \emph{each coordinate direction $j \in \{1,\dots,D\}$
		independently conserves the multidegree}
	\begin{equation}
		d_j := \deg_{y_j} + \epsilon_j
		\label{eq:SM_multideg}
	\end{equation}
	under every differential $\dHP{q}$ (and dually,
	$d_j^* := \deg_{y_j} - \epsilon_j$ is conserved under
	$(\dHP{q})^{\mathsf{T}}$).
	
	This coordinate-wise conservation bounds the spatial extent of local
	corrections in three steps:
	\begin{enumerate}
		\item \emph{Bounding multidegrees from the cluster box.}
		Suppose a locally closed cluster $u_q$ on $\Z^D$ has unit-cell
		coordinates inside a box $\mathbf{a} + \prod_{j=1}^D [0, R_j]$.
		Shifting $\mathbf{a}$ to the origin and expanding
		$x_j^{r_j} = (1 + y_j)^{r_j}$ ($0 \le r_j \le R_j$) gives
		$\deg_{y_j} \le R_j$ in every species component, so every nonzero
		multidegree component of $u_q$ has $d_j \le R_j + 1$ for all $j$.
		\item \emph{Projecting onto present multidegrees.}
		Because $\dHP{q}$ and $\dHP{q+1}$ conserve
		$\mathbf{d} = (d_1,\dots,d_D)$, distinct multidegree sectors
		decouple.
		By local exactness, each nonzero multidegree piece of $u_q$ admits
		a polynomial preimage, and discarding all extraneous multidegrees
		from that preimage leaves a valid solution $u_{q+1}$ whose
		components satisfy
		$\deg_{y_j} = d_j - \epsilon_j \le R_j + 1$ for every $j$.
		\item \emph{Returning to real space.}
		Substituting $y_j = 1 + x_j$ back never increases $\deg_{x_j}$,
		so after shifting back by $\mathbf{a}$, the correction $u_{q+1}$
		has unit-cell coordinates inside
		$\mathbf{a} + \prod_{j=1}^D [0, R_j + 1]$.
		Applying the identical argument to the inverted dual complex
		$(\Tloc)^*$ (with $d_j^* = \deg_{y_j} - \epsilon_j$ conserved) and
		inverting back confines the $X$-sector correction to
		$\mathbf{a} + \prod_{j=1}^D [-1, R_j]$.
	\end{enumerate}
	Thus, for every repetition-input BHP code
	$\mathcal B_{r,m}^{(\kappa)}$ in the strictly interior window
	$2\leq\kappa\leq 2r+m-2$, a locally closed cluster on
	$\mathbb Z^D$ whose unit-cell bounding box has side lengths
	$(R_1,\ldots,R_D)$ admits a correction supported inside
	the same box expanded by at most one unit cell along each
	axis ($R_{\mathrm{correction}}\leq R+1$, where
	$R=\max_j R_j$).
	
	For general classical inputs, we call a parity-check map $y$-graded if
	fixed integer offsets can be assigned to its bit and check species such
	that every nonzero matrix entry is homogeneous in the difference
	variables, with degree equal to the offset of the input species minus
	that of the output species.
	The resulting total graded degree is conserved by the parity-check map,
	with additive offsets under tensor products and opposite offsets in the
	dual complex.
	Replacing $\mathbf{d}$ by this total graded degree (which is at most
	$DR + O(1)$ on a box of linear extent $R$) in the same three-step
	argument confines the correction to a box of linear extent $DR + O(1)$,
	which still satisfies box correctability.
	
	\begin{table}[tbp]
		\caption{The three minimal length-5 constructions($c_T=4$, $\kappa=2$) obtained from $T^{(r,m)}=(C^{\rm XC})^{\otimes r} \otimes(C^{\rm 1D})^{\otimes m}$ on isotropic tori.
		The $r=0$ case, corresponding to the conventional 4D toric code without bootstrapping, is included for comparison.}
		\label{tab:SM_family}
		\begin{ruledtabular}
			\footnotesize
			\begin{tabular}{llcccc}
				Code & Shorthand & Complex & $D$ & Length $c_T{+}1$ & Logical qubits $k$ \\
				\colrule
				4D toric code & $\BHPcode{0}{4}{2}$ & $\BHPcomplex{0}{4}$  & $4$ & $5$ & $6$ \\
				5D quintuple code & $\BHPcode{1}{2}{2}$ & $\BHPcomplex{1}{2}$  & $5$ & $5$ & $18L - 9$ \\
				6D sextuple code & $\BHPcode{2}{0}{2}$ & $\BHPcomplex{2}{0}$  & $6$ & $5$ & $54L^2 - 54L + 13$ \\
			\end{tabular}
		\end{ruledtabular}
	\end{table}
	
	\emph{Projection back to $\mathbb{T}^D$ and the BHP hierarchy.}---Since
	the relation graph has bounded edge length $O(1)$, any connected
	cluster $C$ of $m$ violated checks fits inside a box of linear extent
	$O(m)$.
	Choosing $\alpha > 0$ small enough that for every $m < \alpha L$ both
	$C$ (with its touching redundancy relations) and the $O(m)$-sized
	correction box constructed above fit well within half the torus linear
	size $L/2$, neither the cluster nor its correction wraps around
	$\mathbb{T}^D$.
	Projecting the $\Z^D$ correction back onto $\mathbb{T}^D$ therefore
	yields an exact local correction for $C$, establishing box
	correctability alongside local logical triviality.
	
	\begin{theorem}[Local properties and parameters of $\widetilde{\cC}^{(3,2,0)\text{-BHP}}$ codes]
		\label{thm:SM_product_box}
		Every code in $\widetilde{\cC}^{(3,2,0)\text{-BHP}}$---that is,
		any $(3,2,0)$-BHP code built from $r \ge 1$ copies of $(3,2,0)$-QBP
		and $m \ge 0$ additional classical factors, with all $3r + m$
		classical inputs $y$-graded and satisfying boundary-concentrated
		local exactness, in a strictly interior window $c_T = 2r + m \ge 4$,
		$2 \le \kappa \le c_T - 2$---satisfies both box correctability and
		local logical triviality (Definition~\ref{def:SM_box}) on
		$\mathbb{T}^D$, and therefore obeys the full-logical-space thermal
		stability of Theorem~\ref{thm:main_stability}.
		In particular, since $\cC^{\mathrm{1D}}$ satisfies both input
		conditions, every interior-window homological product
		$\BHPcode{r}{m}{\kappa}$ of $r \ge 1$ X-cube fork complexes and
		$m \ge 0$ 1D repetition codes belongs to
		$\widetilde{\cC}^{(3,2,0)\text{-BHP}}$; on an isotropic torus
		$\mathbb{T}^{3r+m}$, Lemma~\ref{lem:SM_xcube_hom} and the
		K\"unneth formula give the code dimension
		\begin{equation}
			k = [t^\kappa]\Bigl(\bigl((3L-2)+(6L-3)t+(3L-1)t^2\bigr)^r (1+t)^m\Bigr) = 3^r\binom{2r+m}{\kappa}L^r + O(L^{r-1}) \quad (r \ge 1),
			\label{eq:SM_hierarchy_k}
		\end{equation}
		where $[t^\kappa]$ denotes extraction of the coefficient of $t^\kappa$
		(see Table S6 for the minimal length-5 examples
		and their pure-HP counterpart).
	\end{theorem}


\end{document}